%% file: main.tex
\makeatletter
\IfFileExists{LICS/lipics-v2021.cls}{\def\input@path{{LICS/}}}{}
\makeatother
\documentclass[a4paper,UKenglish]{lipics-v2021}
\hideLIPIcs
\nolinenumbers
\usepackage{mathtools}
\newenvironment{resultitems}
  {\begin{enumerate}[(i)]\renewcommand{\theenumi}{(\roman{enumi})}}
  {\end{enumerate}}
\usepackage{tikz}
\usetikzlibrary{arrows.meta,decorations.pathreplacing}
\definecolor{sampleBlue}{HTML}{24678C}
\tikzset{sampling figure/.style={font=\small,line width=.65pt,>={Latex[length=1.8mm]}},
 sampling vertex/.style={circle,draw,minimum size=6.4mm,inner sep=1pt}}
\newcounter{question}

\IfFileExists{LICS/plainurl.bst}{\bibliographystyle{LICS/plainurl}}{\bibliographystyle{plainurl}}
\newcommand{\Q}{\mathbb{Q}}
\newcommand{\struct}[1]{\mathbf{#1}}
\newcommand{\Pol}{\operatorname{Pol}}

\newcommand{\lex}{\operatorname{lex}}
\newcommand{\CSP}{\mathrm{CSP}}
\newcommand{\PCSP}{\mathrm{PCSP}}
\newcommand{\Rmin}{R_{\min}}

\newcommand{\Rmx}{R_{\mathrm{mx}}}

\newcommand{\llop}{\mathrm{ll}}
\newcommand{\mi}{\mathrm{mi}}
\newcommand{\mx}{\mathrm{mx}}
\newcommand{\Dbasis}[1]{\struct{D}_{\mathrm{#1}}}
\newcommand{\Dmin}{\Dbasis{min}}
\newcommand{\Dll}{\Dbasis{ll}}
\newcommand{\Dmi}{\Dbasis{mi}}
\newcommand{\Doh}{\Dbasis{OH}}
\newcommand{\Dmx}{\Dbasis{mx}}

\newcommand{\Hs}{\struct H}
\newcommand{\Ztemplate}{\struct Z_2\leftarrow 2}

\newcommand{\Sle}{S_{\le}}

\newcommand{\oreg}{\smash{\vec E_G}}

\usepackage{float}

\title{Sampling as a Reduction between Constraint Satisfaction Problems}
\titlerunning{Sampling as a Reduction between CSPs}
\author{Jakub Rydval}{Institut f\"ur Diskrete Mathematik und Geometrie, FG Algebra, TU Wien, Vienna, Austria}{jakub.rydval@tuwien.ac.at}{}{This research was funded in whole or in part by the Austrian Science Fund (FWF) [10.55776/ESP1571225]. For open access purposes, the author has applied a CC BY public copyright license to any author accepted manuscript version arising from this submission.}
\author{Christoph Spiess}{Institut f\"ur Diskrete Mathematik und Geometrie, FG Algebra, TU Wien, Vienna, Austria}{christoph.spiess@tuwien.ac.at}{}{Christoph Spiess is a recipient of a DOC Fellowship of the Austrian Academy of Sciences at TU Wien. He also acknowledges funding from the European Union (ERC Synergy Grant POCOCOP, grant agreement no.~101071674). Views and opinions expressed are however those of the authors only and do not necessarily reflect those of the European Union or the granting authority. Neither the European Union nor the granting authority can be held responsible for them.}
\authorrunning{J. Rydval and C. Spiess}
\Copyright{Jakub Rydval and Christoph Spiess}
\EventLongTitle{42nd Annual Symposium on Logic in Computer Science}
\EventShortTitle{LICS 2027}
\EventAcronym{LICS}
\EventYear{2027}
\begin{document}
\maketitle
\begin{abstract}
Every tractable temporal constraint satisfaction problem (CSP) reduces to the
tractable CSP of Zhuk's three-element structure \(\Ztemplate\) by growing
gadgets. For each \(n\), we construct in polynomial time primitive positive
gadgets on tuples of fixed arity. They are complete for instances on at most
\(n\) variables and sound for all instances. We call such a reduction
\emph{efficient level pp-sampling}. Three elements are optimal among
templates with a weak near-unanimity polymorphism, even with bounded-width
Datalog preprocessing.
A temporal CSP reduces to Horn-SAT by efficient level pp-sampling
if and only if it is definable in fixed-point logic. For arbitrary
finite-signature CSPs, the corresponding criterion is the existence
of a polynomial Datalog family.
Cyclic polymorphisms rule out a reduction by growing gadgets from
\(\CSP(\Ztemplate)\) back to any tractable temporal CSP, even with
bounded-width Datalog preprocessing. The same obstruction gives a direct,
unconditional proof that every consistency reduction from \(3\)-colouring
to a finite-domain CSP implies the existence of a gadget reduction to that CSP.
\end{abstract}

\section{Introduction}\label{sec:intro}

For a relational structure \(\mathbf B\) of finite signature, the \emph{constraint satisfaction problem} \(\mathrm{CSP}(\mathbf B)\) asks whether a given finite structure \(\mathbf X\) of the same signature admits a homomorphism to \(\mathbf B\). We call \(\mathbf B\) a template for this problem and \(\mathbf X\) an instance. The elements of \(X\) are interpreted as variables and each tuple \(\bar x\in R^{\mathbf X}\) imposes a constraint \(R(\bar x)\). A homomorphism is an assignment \(h\colon X\to B\) satisfying \(h(\bar x)\in R^{\mathbf B}\) for every such constraint. We allow equality constraints and leave the corresponding binary relation implicit in template notation.

The \emph{algebraic approach to CSPs}~\cite{JCG97,Jeavons} studies the
operations on \(A\) that preserve the relations of \(\struct A\),
called its \emph{polymorphisms}. Applied coordinatewise, a polymorphism
combines solutions of an instance into another solution of the same
instance. Bulatov, Jeavons and Krokhin~\cite{BJK05}
identified a class of finite templates with NP-complete CSPs and
conjectured that all remaining cases are \emph{tractable},
i.e. in P. In modern terms, these remaining cases are precisely
the templates admitting a \emph{weak near-unanimity} (WNU)
polymorphism~\cite{MM08,Zhu20}, a polymorphism \(f\) of some
arity \(k\ge3\) such that
\(f(y,x,\ldots,x)=f(x,y,x,\ldots,x)=\cdots=f(x,\ldots,x,y)\)
for all \(x,y\). In 2017, Bulatov~\cite{Bul17} and Zhuk~\cite{Zhu20}
independently gave polynomial-time algorithms for these cases,
resolving the dichotomy conjecture of Feder and Vardi~\cite{FV98}.

The hardness condition has an equivalent formulation in terms of
\emph{pp-constructions}~\cite{BOP}. A \emph{pp-power} of \(\struct A\)
of dimension \(d\) is a structure \(\struct C\) on \(A^d\) whose
relations are defined by \emph{primitive positive} (pp) formulas
over \(\struct A\), that is, existentially quantified conjunctions
of atoms. We say that \(\struct A\) \emph{pp-constructs} \(\struct B\)
if some pp-power \(\struct C\) of \(\struct A\) satisfies
\(\struct B\to\struct C\to\struct B\), where an arrow denotes
the existence of a homomorphism.

Such a pp-construction gives a \emph{gadget reduction} from
\(\CSP(\struct B)\) to \(\CSP(\struct A)\). Represent each variable
\(x\) by a tuple \(\bar x\) of \(d\) variables over \(\struct A\) and replace
each constraint \(R(x_1,\ldots,x_r)\) by the pp-formula
\(\varphi_R(\bar x_1,\ldots,\bar x_r)\) defining \(R^{\struct C}\).
The two homomorphisms ensure that this replacement preserves
satisfiability in both directions. The finite templates satisfying
the hardness condition are precisely those that pp-construct
\(\struct K_3\), the complete loopless graph on three vertices.
For each such  \(\struct A\), the gadgets give
a reduction from \(3\)-colouring to \(\CSP(\struct A)\).

Every decision problem is polynomial-time Turing equivalent to a CSP
with an infinite template~\cite[Thm.~1]{BodirskyGrohe08}, so extending the dichotomy to infinite domains requires restrictions on the template. Let
\(\struct H\) be a countable finitely bounded homogeneous
structure, where homogeneity means that every isomorphism between finite induced substructures extends to an automorphism and finite boundedness means that a finite structure embeds into \(\struct H\) if and only if it avoids finitely many fixed induced substructures.
A \emph{first-order reduct} \(\struct B\) of \(\struct H\) has the same
domain and relations first-order definable in \(\struct H\) without
parameters. For such \(\struct B\), \(\CSP(\struct B)\) lies in
\(\mathrm{NP}\)~\cite[Props.~2.3.15--2.3.16]{Bodirsky-book}, and
Bodirsky and Pinsker conjectured that the finite-domain dichotomy
extends to this class~\cite[Conj.~1.2]{BPP21}. In modern terms, the
conjecture predicts a polynomial-time algorithm whenever \(\struct B\)
does not pp-construct \(\struct K_3\)~\cite[Conj.~1.2]{BMOOPW19}.
One approach to proving tractability is the \emph{orbit reduction}
of Bodirsky and Mottet~\cite[Thm.~3.1]{BM18}. For each sufficiently large fixed
\(k\), it reduces \(\CSP(\struct B)\) to a finite-domain CSP whose
template has as its elements the orbits of \(k\)-tuples under the
automorphisms of \(\struct H\).

Temporal CSPs show where this approach falls short. The \emph{temporal} templates are the first-order reducts of
\((\Q;<)\). Here the orbits of tuples are their order types.
Even for \((\Q;<)\) itself, the orbit CSP is NP-complete for every
\(k\ge3\)~\cite[p.~35]{Mot18}, although \(\CSP(\Q;<)\) simply tests
whether a directed graph is acyclic (after identifying variables constrained to be equal).

Bodirsky and K\'ara~\cite[Thm.~50]{BK10} classified the temporal CSPs.
Throughout this article, the \emph{tractable temporal templates} are those on the
polynomial-time side of their dichotomy, equivalently those that do
not pp-construct \(\struct K_3\)~\cite[Thm.~2.14]{BR}.
Mottet and Pinsker~\cite{MP24} used smooth approximations to
reprove the dichotomy for first-order expansions of \((\Q;<)\).
They showed that the algorithms of Bodirsky and K\'ara for the
tractable cases can be viewed as polynomial-time Turing
reductions to tractable Boolean CSPs.

Can we replace these Turing reductions by local gadget
reductions to tractable finite-domain CSPs? Finite samples give a first step. Any solution on
\(n\) variables can be relabelled in increasing order to take values in
\([n]\coloneqq\{1,\ldots,n\}\).
For each tractable temporal CSP, Mottet~\cite[Thm.~3]{Mot25}
showed that either local consistency or singleton affine integer
programming (singleton AIP) distinguishes instances solvable in
\([n]\) from those with no rational solution.
Zhuk~\cite[Thm.~1.3]{Zhu26} showed that constraint-singleton
arc consistency together with singleton AIP suffices for all of them. 
In both algorithms the finite domain grows with the number of variables.
We ask whether the dependence on the input size can be confined to
the gadgets.

We answer this question in a strong form by exhibiting a single three-element template with a tractable CSP that suffices for all tractable temporal CSPs (Theorem~\ref{main:temporal}). To this end, we introduce
a new form of growing-gadget reduction called \emph{pp-sampling}.

Why let the gadgets grow? No finite structure \(\struct A\) pp-constructs
\((\Q;<)\). Indeed, the maps \((\Q;<)\to\struct C\to(\Q;<)\) would
send every chain \(x_1<\cdots<x_n\) to \(n\) distinct tuples in a
fixed power \(A^d\). For instances on at most \(n\) variables,
however, it suffices to encode the chain \([n]\).

\emph{Basic pp-sampling.}
A basic pp-sampling of \(\struct B\) by \(\struct A\) relaxes
pp-constructions in two ways. At each size bound \(n\ge1\),
called the \emph{order}, we may choose a different pp-power
\(\struct C_n\) of \(\struct A\), and require only
\(\struct B|_F\to\struct C_n\) for every \(F\subseteq B\)
with \(|F|\le n\). Such a homomorphism, called an \emph{encoder},
ensures completeness at order \(n\), since every solution using
at most \(n\) values can be encoded in \(\struct C_n\).
For soundness at every size, we still require a homomorphism
\(\struct C_n\to\struct B\), called a \emph{decoder}, which
turns any solution of the gadgets into a solution of the original instance.

For example, the Horn-SAT template
\(\Hs=(\{0,1\};H,U_0,U_1)\), where \(H(a,b,c)\) means
\((a\land b)\Rightarrow c\) and \(U_i=\{i\}\), pp-samples
\((\Q;<)\) in the basic sense. At order \(n\), we use a pp-power
of dimension \(n+1\). The encoder sends the \(i\)-th smallest
element of \(F\) to \(\bar b_i=1^i0^{n+1-i}\).
For \(x<y\), require \(\bar x\) and \(\bar y\) to start with \(1\), end with \(0\), and be nonincreasing. Then \(x_j\Rightarrow y_{j+1}\)
for all \(0\le j<n\) holds exactly when \(\bar y\) has more ones
than \(\bar x\), where \(s\Rightarrow t\) abbreviates \(H(s,s,t)\). The decoder sends \(\bar x\) to
\(\sum_{j=0}^n x_j\) (Example~\ref{ex:horn-min-sampling} in
Appendix~\ref{app:horn-min}).

A pp-sampling is \emph{efficient} if a single algorithm constructs
the gadgets of order \(n\) in time polynomial in \(n\).
Every CSP in \(\mathrm{NP}\) reduces to \(3\)-colouring by
efficient basic pp-sampling (Theorem~\ref{thm:triangle-np}).
Yet basic pp-sampling cannot reduce every tractable temporal CSP
to the CSP of a finite template with a WNU polymorphism. For \(\CSP(\Q;\ne)\), completeness
at order three and soundness would require
\(\struct K_3\to\struct C_3\to(\Q;\ne)\).
No pp-power of a finite structure with a WNU polymorphism admits
these maps (Section~\ref{sec:optimal}). Here \(x\ne y\) is imposed
between the tuples representing \(x\) and \(y\). We next allow
this constraint to be imposed within a tuple containing both variables.

\emph{Level pp-sampling.}
The \emph{full power} \(\Gamma_k\struct X\) of \(\struct X\) has
domain \(X^k\) (Section~\ref{subsec:full-powers}). Its unary
relations record which relations of \(\struct X\) hold among the
entries of a tuple, and its binary relations specify which entries
of two tuples coincide. A level pp-sampling of \(\struct B\) by
\(\struct A\) fixes \(k\) and chooses, at each order \(n\), a
pp-power \(\struct C_n\) of \(\struct A\) in the signature of
\(\Gamma_k\struct B\). Applying the gadgets to \(\Gamma_k\struct X\) replaces each \(k\)-tuple by a tuple of variables whose length may depend
on \(n\). For soundness, we require \(\Gamma_k\struct X\to\struct C_n\)
to imply \(\struct X\to\struct B\) for every finite \(\struct X\).
For completeness, we require the converse whenever \(|X|\le n\).

For example, \(\Hs\) pp-samples \((\Q;\ne)\) at level three
using the same three-dimensional pp-power \(\struct C_n\) of
\(\Hs\) at every order. Each triple \((x,y,z)\) is represented
by \((e_{xy},e_{yz},e_{xz})\in\{0,1\}^3\), where \(e_{xy}=1\)
indicates that \(x\) and \(y\) receive the same value.
We identify all copies of \(e_{xy}\) and impose
\(e_{xy}=e_{yx}\) and \(e_{xx}=1\). On each triple we impose
\(H(e_{xy},e_{yz},e_{xz})\) to ensure transitivity.
The unary relations impose \(e_{xy}=1\) for each constraint
\(x=y\) and \(e_{xy}=0\) for each constraint \(x\ne y\).
The resulting equivalence classes can be assigned distinct rationals.

\emph{Datalog pp-sampling.}
For each fixed finite sample, local consistency can be implemented
in Datalog~\cite{FV98,BD13}. A Datalog program closes the constraints
of an instance under finitely many rules
\(A_1\land\cdots\land A_m\Rightarrow A_0\), where the \(A_i\)
are relational atoms. In a Datalog pp-sampling of \(\struct B\)
by \(\struct A\), we replace \(\Gamma_k\struct X\) in the definition
of level pp-sampling by a structure \(\mathcal I_n(\struct X)\)  on \(X^{d_n}\) whose relations are defined by a Datalog program. The program may vary
with \(n\), but \(d_n\), the predicate arities and the number of
variables per rule must be bounded independently of \(n\).
The sampling is \emph{efficient} if a single algorithm constructs
the program and gadgets of order \(n\) in time polynomial in \(n\).

Every pp-construction gives a basic pp-sampling with the same gadgets
at every order. Every basic pp-sampling in turn gives a level
pp-sampling. Since a fixed Datalog program defines the full power
\(\Gamma_k\) at each fixed level \(k\), every level pp-sampling also
gives a Datalog pp-sampling (Section~\ref{subsec:full-powers}). The orbit reduction is a level pp-sampling in which each
\(k\)-tuple receives a single variable ranging over the
orbits of \(k\)-tuples~\cite[Thm.~3.1, footnote~2]{BM18}.

\phantomsection\label{def:zhuk}
\emph{Zhuk's three-element structure.}
We show that every tractable temporal CSP reduces by efficient level
pp-sampling to \(\CSP(\Ztemplate)\). Zhuk's structure
\(\Ztemplate\)~\cite[Sect.~4.3]{Zhu26} has domain \(\{0,1,2\}\),
a unary relation \(U=\{0,1\}\), a ternary relation \(J(x,y,z)\)
defined by \(z=2\Rightarrow x=y\), and four parity relations.
For \(\ell\in\{3,4\}\) and \(b\in\mathbb Z_2\), \(E_b^{(\ell)}\)
consists of the Boolean \(\ell\)-tuples of parity \(b\) together
with \((2,\ldots,2)\). The structure has a ternary WNU polymorphism~\cite{Zhu26}; see~Proposition~\ref{prop:mx-three-element-sampling}\ref{item:prop:mx-three-element-sampling:iii}.

\begin{theorem}\label{main:temporal}
For every tractable temporal template \(\struct B\),
\begin{resultitems}
\item\label{item:main:temporal:finite}
\(\CSP(\struct B)\) reduces to \(\CSP(\Ztemplate)\) by efficient
level pp-sampling.
\item\label{item:main:temporal:reverse}
\(\CSP(\Ztemplate)\) has no reduction to \(\CSP(\struct B)\) by
Datalog pp-sampling.
\end{resultitems}
\end{theorem}

The proof of~\ref{item:main:temporal:finite} splits into two cases.
Temporal CSPs definable in fixed-point logic (FP) reduce to Horn-SAT
(Theorem~\ref{main:horn}). All other tractable temporal CSPs reduce to
\(\CSP(\Dmx)\), where \(\Dmx=(\Q;\Rmx)\) and \(\Rmx(x,y,z)\) holds
if the minimum is attained in exactly two positions~\cite[Thms.~1.3 and~2.14, Lem.~4.2]{BR}.
Both problems reduce to \(\CSP(\Ztemplate)\), the first by fixed
gadgets and the second by growing gadgets at level four
(Proposition~\ref{prop:mx-three-element-sampling}).

How many tractable temporal templates are needed to cover all
tractable temporal CSPs? The minimum drops from four for pp-constructions
to two for basic or level pp-sampling. With Datalog preprocessing,
\(\Dmx\) alone suffices (Theorem~\ref{thm:temporal-cover}).

Can the preprocessing itself decide the instance? For Horn-SAT it can.
A fixed Datalog program performs unit propagation and imposes an
unsatisfiable constraint on rejection. Thus Horn-SAT reduces to
\(\CSP(\Dmx)\) by efficient Datalog pp-sampling, although \(\Dmx\)
does not pp-sample \(\Hs\) at any level
(Theorem~\ref{thm:mx-horn-separation}).
There is a limit to what preprocessing can achieve. Every efficient
Datalog pp-sampling induces an \(\mathrm{FP}^{*}\)-reduction
(Theorem~\ref{thm:fpstar-reduction}). Thus any CSP that reduces in
this way to a problem definable in fixed-point logic with counting
(FPC) is itself definable in FPC. In particular, solvability of linear
equations modulo two is inexpressible in FPC~\cite{ABD09}, so it
cannot reduce in this way to Horn-SAT.

\emph{Can two elements suffice in place of Zhuk's three?}
Our reduction from \(\CSP(\Dmx)\) to \(\CSP(\Ztemplate)\) follows
the free-set algorithm of Bodirsky and K\'ara~\cite[Thm.~42]{BK10},
which assigns increasing values to successive sets of variables.
In each round the gadget gives each variable \(u\) a tuple indexed
by \(X\). If the tuple is Boolean, its \(1\)'s specify a set
containing \(u\) whose variables can receive the next value together.
For each remaining constraint \(\Rmx(x,y,z)\), zero or two of the
entries at \(x,y,z\) must be chosen. If \(u\) cannot receive the
next value, its tuple consists entirely of \(2\)'s.
One might hope that Datalog preprocessing makes this
third value unnecessary. Restricting the  parity relations
of \(\Ztemplate\) to \(\{0,1\}\) then suggests the Boolean template
\(\struct Z_2=(\{0,1\};E_0,E_1)\), where \(E_b(x,y,z)\) means
\(x+y+z=b\) modulo two. However, the following theorem rules out all Boolean
templates in Schaefer's tractable classes~\cite{Sch78}.

\begin{theorem}\label{thm:boolean-consistency}
If \(\struct A\) has at most two elements and a WNU polymorphism,
then \(\CSP(\Dmx)\) does not reduce to \(\CSP(\struct A)\) by
Datalog pp-sampling.
\end{theorem}

For \(\CSP(\Dmx)\), the Turing reduction can find each successive
free set by querying \(\CSP(\struct Z_2)\). Thus two elements suffice
for the oracle. For Datalog pp-sampling, three elements are optimal
among templates with a WNU polymorphism, even without an efficiency
requirement. The decisive case is
\(\CSP(\struct Z_2)\), to which every Boolean CSP in Schaefer's
tractable classes admits a consistency reduction~\cite[Fig.~1(b) and Cor.~3.13]{DO24}.

A Datalog pp-sampling reduction from \(\CSP(\Dmx)\) to
\(\CSP(\struct Z_2)\) would give a single width \(k\) at which
\(\mathbb Z_2\)-affine consistency distinguishes, for every \(m\),
instances of \(\CSP(\Dmx)\) solvable in \([m]\) from those with no
rational solution.
Indeed, \(k\) depends only on the common bounds on the rule variables
and the arities of the tuples and relations used in preprocessing.
We show that the least width is exactly \(m+2\)
(Theorem~\ref{thm:mx-affine-width}).

\emph{Reductions to Horn-SAT.}
Which CSPs reduce to Horn-SAT by efficient level pp-sampling?
A Boolean variable can record whether a Datalog program derives an
atom, and a Horn implication can express a rule deriving it.
Conversely, Datalog can perform unit propagation on the Horn gadgets.
Since the gadgets may depend on \(n\), so may the programs.

A \emph{polynomial Datalog family} for \(\CSP(\struct B)\) is a
family \((P_n)_{n\ge1}\) of Datalog programs with a common bound on predicate
arities and the number of variables per rule. A single algorithm
constructs \(P_n\) in time polynomial in \(n\). Each \(P_n\) accepts
every satisfiable instance on at most \(n\) variables and rejects
every unsatisfiable instance, regardless of size.

\begin{theorem}\label{main:horn}
For every finite-signature structure \(\struct B\), \(\CSP(\struct B)\)
reduces to Horn-SAT by efficient level pp-sampling if and only if it
admits a polynomial Datalog family. For temporal \(\struct B\), these
conditions are equivalent to definability of \(\CSP(\struct B)\) in FP.
\end{theorem}

We next compare \(\CSP(\Dmx)\) and \(\CSP(\struct Z_2)\), both of
which reduce to \(\CSP(\Ztemplate)\). Theorem~\ref{thm:boolean-consistency}
rules out a Datalog pp-sampling reduction from \(\CSP(\Dmx)\) to
\(\CSP(\struct Z_2)\). For the opposite direction, we use a general
obstruction. For each prime \(p\), let \(\struct Z_p\) denote the template for
linear equations modulo \(p\). A polymorphism is \emph{cyclic}
if it is invariant under cyclic permutation of its arguments.
If \(\struct A\) has a cyclic \(p\)-ary polymorphism, then
\(\CSP(\struct Z_p)\) does not reduce to
\(\CSP(\struct A)\) by Datalog pp-sampling
(Theorem~\ref{thm:cyclic-affine-obstruction}). Since \(\Dmx\) has
a commutative binary polymorphism~\cite[Sect.~2.7 and Lem.~4.2]{BR},
the case \(p=2\) rules out a reduction from \(\CSP(\struct Z_2)\)
to \(\CSP(\Dmx)\).

This also explains Theorem~\ref{main:temporal}\ref{item:main:temporal:reverse}.
Restricting Zhuk's ternary parity relations to \(\{0,1\}\) gives a
reduction from \(\CSP(\struct Z_2)\) to \(\CSP(\Ztemplate)\).
A reduction back to any tractable temporal CSP would therefore take
\(\CSP(\struct Z_2)\) all the way to \(\CSP(\Dmx)\).

\emph{Reductions from \(3\)-colouring.}
For finite-domain CSPs, Dalmau and Opr\v{s}al remarked that no direct
proof was known that a consistency reduction from \(3\)-colouring
implies a gadget reduction~\cite[paragraph following Conjecture~1]{DO24}.
Assuming \(\mathrm P\ne\mathrm{NP}\), a consistency reduction to
\(\CSP(\struct A)\) would put this CSP outside \(\mathrm P\), so the
finite-domain dichotomy would force \(\struct A\) to pp-construct
\(\struct K_3\). The cyclic obstruction gives an unconditional proof.

\begin{theorem}\label{main:three-colouring}
For a finite structure \(\struct A\), the following are equivalent.
\begin{resultitems}
\item\label{item:three-colouring:consistency}
There is a consistency reduction from \(3\)-colouring to \(\CSP(\struct A)\).
\item\label{item:three-colouring:gadget}
There is a gadget reduction from \(3\)-colouring to \(\CSP(\struct A)\).
\item\label{item:three-colouring:construction}
The structure \(\struct A\) pp-constructs \(\struct K_3\).
\end{resultitems}
\end{theorem}

For \ref{item:three-colouring:consistency}\(\Rightarrow\)\ref{item:three-colouring:construction}
we apply the cyclic obstruction at a prime larger than the size of the
core of \(\struct A\). The rank logic dichotomy announced by Peng and
Wu~\cite[Thm.~1.2]{PW26rank} also gives this implication via the
argument of Lichter and Pago~\cite[proof of Lem.~19]{LP25}.
Our direct proof of the obstruction (Theorem~\ref{thm:cyclic-affine-obstruction})
also covers promise CSPs with an infinite right-hand template,
as needed for Theorem~\ref{main:temporal}\ref{item:main:temporal:reverse}.

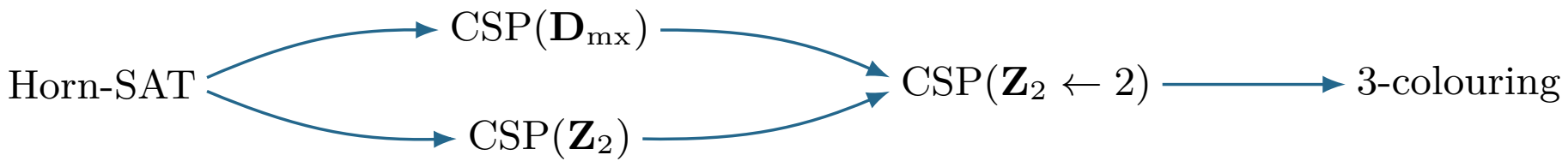
\begin{figure}[H]
\centering
\begin{tikzpicture}[sampling figure,inner sep=2pt]
  \node (horn) at (0,0) {Horn-SAT};
  \node (temporal) at (3.45,.42) {\(\CSP(\Dmx)\)};
  \node (boolean) at (3.45,-.42) {\(\CSP(\struct Z_2)\)};
  \node (zhuk) at (7.12,0) {\(\CSP(\Ztemplate)\)};
  \node (triangle) at (10.45,0) {\(3\)-colouring};
  \draw[->,sampleBlue] ([yshift=1.5pt]horn.east) to[bend left=12] (temporal.west);
  \draw[->,sampleBlue] (temporal.east) to[bend left=12] ([yshift=1.5pt]zhuk.west);
  \draw[->,sampleBlue] ([yshift=-1.5pt]horn.east) to[bend right=12] (boolean.west);
  \draw[->,sampleBlue] (boolean.east) to[bend right=12] ([yshift=-1.5pt]zhuk.west);
  \draw[->,sampleBlue] (zhuk.east) -- (triangle.west);
\end{tikzpicture}
\caption{Arrows denote strict reductions by efficient Datalog
pp-sampling. Temporal CSPs in FP share a degree with Horn-SAT.
All other tractable temporal CSPs share the degree of \(\CSP(\Dmx)\).
The two middle CSPs remain incomparable even without efficiency
(Appendix~\ref{app:temporal-degrees}).}
\label{fig:degrees}
\end{figure}

Figure~\ref{fig:degrees} groups CSPs into \emph{degrees} under efficient
Datalog pp-sampling. Two CSPs have the same degree if each reduces to
the other. The incomparability of \(\CSP(\Dmx)\) and
\(\CSP(\struct Z_2)\) makes all four arrows in the diamond strict.
Reversing the last arrow would force \(\Ztemplate\) to pp-construct
\(\struct K_3\) by Proposition~\ref{prop:finite-consistency-fixed}\ref{item:fixed:finite}
and Theorem~\ref{main:three-colouring}, contrary to its WNU polymorphism.

\subparagraph*{Relation to earlier work.}
Bodirsky, Macpherson and Thapper~\cite[Def.~2.1]{BMT13} introduced
sampling algorithms for infinite-domain CSPs. For each \(n\), these
compute a finite substructure of \(\struct B\) to which an instance
on \(n\) variables maps if and only if it maps to \(\struct B\).
In particular, every temporal template admits an efficient sampling
algorithm. Mottet~\cite{Mot25} used these samples to obtain uniform
polynomial-time algorithms for all tractable temporal CSPs.
Zhuk~\cite{Zhu26} strengthened this result using generalised palette
polymorphisms.

For templates in the scope of the Bodirsky--Pinsker conjecture
with no constant endomorphism, Pinsker, Rydval, Sch{\"o}bi and
Spiess~\cite[Thm.~10(7)]{PRSS25} give a reduction via a fixed Datalog interpretation
 to a finite promise CSP that may depend on \(n\). It distinguishes
instances solvable with at most \(n\) values from all unsatisfiable
instances. In Theorem~\ref{main:temporal}\ref{item:main:temporal:finite},
the finite template \(\Ztemplate\) is fixed and only the gadgets depend on \(n\).

Dalmau and Opr\v{s}al~\cite[Prop.~4.9]{DO24} separated equations over
distinct prime fields under consistency reductions, a special case of
Theorem~\ref{thm:cyclic-affine-obstruction}. Lichter and
Pago~\cite[Thm.~18 and Lem.~19]{LP25} refuted their conjecture that
every finite-domain CSP either admits such a reduction from
\(3\)-colouring or is solved by \(\mathbb Z\)-affine \(k\)-consistency
for some \(k\). Since their template has a Maltsev polymorphism%
~\cite[Lem.~10]{LP25}, Theorem~\ref{main:three-colouring}
recovers their Lemma~19. Barto, Hadek and Zhuk~\cite[Thm.~6.14]{BHZ26}
characterise consistency reductions defined via saturated
powers in terms of polymorphism minions.

Peng and Wu's announced classification of prime spectra for rank
logic~\cite[Thm.~1]{PW26spectra} also yields the case of
Theorem~\ref{thm:cyclic-affine-obstruction} where \(\struct A\) is finite.

\section{Reductions based on sampling}\label{sec:sampling}

\subsection{Structures, polymorphisms, and gadgets}\label{subsec:pp-background}

We use finite relational signatures with symbols of positive arity.
Templates have nonempty domains. Instances are finite structures
of the same signature and may be empty. Write \(B\) for the domain of
\(\struct B\) and \(\struct B|_F\) for its substructure induced on
\(F\subseteq B\). Structures admitting homomorphisms in both
directions are \emph{homomorphically equivalent}. A finite structure
is a \emph{core} if every endomorphism is bijective. Every finite
structure is homomorphically equivalent to a core, unique up to isomorphism.

The implicit equality symbol \(\mathrm{Eq}\) denotes the diagonal binary relation in every
template and an arbitrary binary relation in an instance \(\struct X\).
We write \(x=y\) for the constraint \((x,y)\in\mathrm{Eq}^{\struct X}\). Allowing these constraints gives
unrestricted transitivity of level pp-sampling
(Proposition~\ref{prop:sampling-transitivity}).
We also allow an explicit false constraint \(\bot\), preserved by
all reductions. An instance containing \(\bot\) admits no
homomorphism to a template. This permits rejection even over
\((\Q;=)\), where every ordinary instance is satisfiable.

A \emph{promise template} is a pair \((\struct A,\struct B)\)
of structures of the same signature with \(\struct A\to\struct B\). The problem
\(\PCSP(\struct A,\struct B)\) accepts \(\struct X\) if
\(\struct X\to\struct A\) and rejects it if \(\struct X\not\to\struct B\).
We call \(\struct A\) and \(\struct B\) the left and right templates.
In particular, \(\PCSP(\struct B,\struct B)=\CSP(\struct B)\).

An \(r\)-ary \emph{polymorphism} of \((\struct A,\struct B)\) is a homomorphism
\(f\colon\struct A^r\to\struct B\), with relations in the power
interpreted coordinatewise. All such operations form the
\emph{minion} \(\Pol(\struct A,\struct B)\), closed under taking
\emph{minors} by permuting or identifying arguments or adding dummy ones.
Write \(\Pol(\struct B)=\Pol(\struct B,\struct B)\).
A \emph{minion homomorphism}
\(\xi\colon\Pol(\struct A,\struct B)\to\Pol(\struct A',\struct B')\)
preserves arities and commutes with minors. It therefore preserves
\emph{height-one identities}
\(f(x_{i_1},\ldots,x_{i_r})\approx g(x_{j_1},\ldots,x_{j_s})\),
including the WNU identities. It is \emph{uniformly continuous}
if for each finite \(F\subseteq A'\) there is a finite \(E\subseteq A\)
such that, in every arity \(r\), agreement on \(E^r\) implies
agreement of the images on \(F^r\).

A primitive positive (pp) formula is an existentially quantified
conjunction of relational atoms and equalities, possibly including
\(\bot\). A \(d\)-dimensional \emph{pp-power} \(\struct C\) of
\(\struct A\) in signature \(\tau\) has domain \(A^d\), where \(d\ge1\).
Each \(r\)-ary \(R\in\tau\) is defined by a pp-formula
\(\varphi_R(\bar x_1,\ldots,\bar x_r)\) over \(\struct A\)
on \(r\) blocks of \(d\) free variables~\cite[Def.~3.6]{BOP}.
For \(\mathrm{Eq}\) we always use
\(\varphi_{\mathrm{Eq}}(\bar x,\bar y)\coloneqq\bigwedge_{j=1}^d x_j=y_j\)
and leave this formula implicit when specifying pp-powers.

For a finite \(\tau\)-instance \(\struct X\), form \(\struct X_{\struct C}\)
by replacing each variable with a \emph{variable gadget} of \(d\)
coordinate variables and each \(R\)-constraint with the \emph{constraint
gadget} \(\varphi_R\) on the corresponding tuples.
We retain equalities as constraints. Each constraint gadget has its own existential variables. Hence
\begin{equation}\label{eq:gadget}
 \struct X_{\struct C}\to\struct A\quad\Longleftrightarrow\quad
 \struct X\to\struct C.
\end{equation}
For a promise template \((\struct B_1,\struct B_2)\), an
\emph{encoder} \(e\colon\struct B_1\to\struct C\) and a
\emph{decoder} \(h\colon\struct C\to\struct B_2\) give a gadget
reduction from \(\PCSP(\struct B_1,\struct B_2)\) to
\(\CSP(\struct A)\)~\cite{BBKO}. For \(\struct B_1=\struct B_2=\struct B\)
we say that \(\struct A\) \emph{pp-constructs} \(\struct B\)~\cite{BOP}.

These maps induce a uniformly continuous minion homomorphism
\(\Pol(\struct A)\to\Pol(\struct B_1,\struct B_2)\) sending each
\(r\)-ary \(f\) to \(h\circ f^{(d)}\circ e^r\), where \(f^{(d)}\)
acts coordinatewise. Given finite \(F\subseteq B_1\), take \(E\)
to consist of all entries of the tuples \(e(b)\) for \(b\in F\).

Suppose \(\struct B\) is finite and \(\struct A\) is either finite
or countably infinite and \(\omega\)-categorical. Then \(\struct A\)
pp-constructs \(\struct B\) exactly when there is a uniformly continuous
minion homomorphism \(\Pol(\struct A)\to\Pol(\struct B)\)~\cite[Thms.~1.3 and~1.8]{BOP}.
Uniform continuity is automatic for finite \(\struct A\).

For infinite \(\struct B\) this condition need not suffice.
The polymorphisms of \(\Hs\) are the nonempty conjunctions.
Sending \((x_1,\dots,x_n) \mapsto  \bigwedge_{i\in S}x_i\) to \((x_1,\dots,x_n) \mapsto \min_{i\in S}x_i\) gives a
uniformly continuous minion homomorphism into \(\Pol(\Q;<)\),
although no finite \(\struct A\) pp-constructs \((\Q;<)\).

\subsection{Three pp-sampling reductions}\label{subsec:full-powers}
For an instance \(\struct X\), fix a \emph{tuple width} \(k\ge2\)
at least as large as every relation arity of \(\struct X\).
The \emph{full power} \(\Gamma_k\struct X\) has domain
\(X^k\)~\cite[Def.~17 of the full version]{Mot25}. Each \(r\)-ary symbol \(R\),
including \(\mathrm{Eq}\), and each map \(i:[r]\to[k]\)
give a unary relation \(R_i\). For each \(1\le t\le k\),
two maps \(i,j:[t]\to[k]\) give a binary \emph{overlap relation}
\(\mathrm{eq}_{i,j}\). These are defined by
\[
 R_i(\bar x)\ \Longleftrightarrow\
 R^{\struct X}(x_{i(1)},\ldots,x_{i(r)}),\qquad
 \mathrm{eq}_{i,j}(\bar x,\bar y)\ \Longleftrightarrow\
 \bigwedge\nolimits_{\ell=1}^t x_{i(\ell)}=y_{j(\ell)}.
\]
The relation \(\mathrm{Eq}_i\) records an equality constraint
between possibly distinct variables, whereas \(\mathrm{eq}_{i,j}\)
requires matched entries to be the same variable.

A \emph{Datalog} program consists of finitely many rules
\(A_1\land\cdots\land A_m\Rightarrow A_0\), where \(m\ge0\).
Each \(A_i\) is a relational atom \(P(u_1,\ldots,u_r)\),
where \(P\) is an \(r\)-ary predicate and the \(u_j\) are
variables of the rule. All variables, including those occurring
only in the head \(A_0\), range over \(X\). Initially, the relations of
\(\struct X\) are given and all additional predicates are empty.
For every assignment of the rule variables satisfying
\(A_1,\ldots,A_m\), we add the tuple specified by \(A_0\)
to its relation. Repeating this until no relation
grows gives the \emph{closure} of \(\struct X\) under the rules.
A distinguished nullary predicate, the \emph{goal}, may be used
to indicate rejection. The program rejects exactly when it
derives the goal.

A \emph{Datalog transducer} \(\mathcal I\) of dimension \(d\ge1\)
is a Datalog program with a designated \(rd\)-ary predicate \(P_R\)
for each \(r\)-ary relation symbol \(R\) of its output signature.
On an instance \(\struct X\), it produces a structure
\(\mathcal I(\struct X)\) on \(X^d\). We split each tuple derived for \(P_R\) into \(r\) consecutive
blocks of length \(d\). The resulting \(r\)-tuples form
\(R^{\mathcal I(\struct X)}\). If the program derives its goal,
the output also contains \(\bot\). We use the term \emph{transducer} to distinguish this construction
on  \(X^d\) from Datalog interpretations in the
sense of Dalmau and Opr\v{s}al~\cite[Def.~3.1]{DO24}, which allow
multiple output sorts with definable domains.

\begin{definition}\label{def:local}\label{def:tuple-sampling}
\label{def:consistency-sampling}
We say that \(\struct A\) \emph{pp-samples} \(\struct B\) if there
is a family \((\mathcal I_n,\struct C_n)_{n\ge1}\) of one of the
three kinds below. Each \(\mathcal I_n\) preprocesses
\(\CSP(\struct B)\)-instances, and \(\struct C_n\) is a pp-power
of \(\struct A\) in the output signature of \(\mathcal I_n\).
For every \(n\ge1\) and every instance \(\struct X\) we require
\begin{align}
 |X|\le n\ \text{and}\ \struct X\to\struct B
     &\ \Longrightarrow\ \mathcal I_n(\struct X)\to\struct C_n,
       \tag{completeness up to size \(n\)}\label{eq:small-completeness}\\
 \mathcal I_n(\struct X)\to\struct C_n
     &\ \Longrightarrow\ \struct X\to\struct B.
       \tag{soundness at every size}\label{eq:all-soundness}
\end{align}
\begin{resultitems}
\item\label{item:samples:basic} \emph{Basic.}
Take \(\mathcal I_n\) to be the identity and require a decoder
\(\struct C_n\to\struct B\).
\item\label{item:samples:full} \emph{Level \(k\).}
Take \(\mathcal I_n=\Gamma_k\) for a fixed \(k\).
\item\label{item:samples:cons} \emph{Datalog.}
Take \(\mathcal I_n\) to be a Datalog transducer whose dimension
\(d_n\), predicate arities and number of variables per rule are
bounded independently of \(n\).
\end{resultitems}

A pp-sampling is \emph{efficient} if a single algorithm, given \(n\),
outputs in time polynomial in \(n\) the preprocessing description,
the dimension of \(\struct C_n\) and its defining pp-formulas,
listing all coordinates explicitly. It is \emph{fixed} if this
description is independent of \(n\).
\end{definition}

Each \(\mathcal I_n\) preserves homomorphisms, in the Datalog case
by induction on derivations. Hence completeness is equivalent to
\(\mathcal I_n(\struct B|_F)\to\struct C_n\) for all \(F\subseteq B\)
with \(|F|\le n\). Indeed, apply completeness to \(\struct B|_F\)
with the constraints \(b=b\) for all \(b\in F\). Conversely, any
solution on at most \(n\) variables factors through such a substructure.
In the basic case these maps are the encoders from the introduction.
The decoder is defined on all of \(\struct C_n\).

A basic pp-sampling gives a level pp-sampling by replacing
\(\struct C_n\) with \(\Gamma_k\struct C_n\). Overlaps identify
all copies of the tuple representing a variable, and the unary
relations impose the original gadgets. A fixed Datalog transducer
computes \(\Gamma_k\), so every level pp-sampling is a Datalog pp-sampling.

An efficient pp-sampling of \(\struct B\) by \(\struct A\)
gives a polynomial-time reduction from \(\CSP(\struct B)\)
to \(\CSP(\struct A)\). Given an instance \(\struct X\),
take \(n=\max(1,|X|)\) and output
\((\mathcal I_n(\struct X))_{\struct C_n}\).
The bounds on predicate arities and rule variables give
polynomially many tuples per predicate and assignments per rule.
We can therefore construct the gadgets in polynomial time
without enumerating \(\struct C_n\).
Correctness follows from \eqref{eq:gadget} and the two
implications above.

\begin{proposition} \label{prop:sampling-transitivity}
Basic, level and Datalog pp-sampling are each transitive.
Composition preserves efficiency and fixed descriptions.
\end{proposition}
In particular, composing with a pp-construction in either order
preserves the kind of pp-sampling. Appendix~\ref{app:comp} proves
Proposition~\ref{prop:sampling-transitivity}, and Appendix~\ref{app:level-composition} explains
the role of equalities.

\subparagraph*{Horn-SAT and polynomial Datalog families.}
In the level pp-sampling of \((\Q;\ne)\) from the introduction,
\(H(e_{xy},e_{yz},e_{xz})\) expresses the Datalog rule for transitivity
of equality. We extend this construction to arbitrary rules.
Afrati, Cosmadakis and Yannakakis~\cite{ACY95} used polynomial-size
monotone circuits to represent Datalog evaluation at each input size.
Here the Horn gadgets for a given size bound must also remain sound
on larger instances.

\begin{proof}[Proof sketch of Theorem~\ref{main:horn}]
The program \(P_n\) accepts \(\struct X\) exactly when there is
a truth assignment to the atoms \(P(\bar x)\) over \(X\) satisfying
all constraints of \(\struct X\) and all rules of \(P_n\) while
making the goal false. Indeed, every such assignment makes all
derived atoms true. Conversely, if \(P_n\) accepts, assigning true precisely
to the derived atoms gives such an assignment.

``$\Leftarrow$''
Fix \(k\ge2\) bounding all predicate arities and the number of
variables per rule across the family. Each tuple \(\bar x\in X^k\)
receives a Boolean variable for each atom
\(P(x_{i(1)},\ldots,x_{i(r)})\), where \(P\) is an \(r\)-ary
predicate and \(i:[r]\to[k]\). The overlap relations ensure
that copies of the same atom receive the same truth value.
Each unary constraint \(R_i(\bar x)\) forces the corresponding
variable to be true. Every tuple \(\bar x\) is related to itself
by \(\mathrm{eq}_{\mathrm{id},\mathrm{id}}\). The gadget for this relation forces the goal predicate
to be false and imposes all Horn implications obtained by
substituting entries of \(\bar x\) for the variables of each rule. For rules with more than two premises, we use auxiliary variables. Since each rule uses
at most \(k\) variables, every substitution is covered.
The gadget is therefore satisfiable exactly when the program
does not derive the goal. Each predicate contributes at most
\(k^k\) coordinates, and the construction takes polynomial time.

``$\Rightarrow$'' For the other direction, simulate forward chaining on \((\Gamma_k\struct X)_{\struct C_n}\).
Use one Datalog predicate for each coordinate and one for each
witness position in each pp-formula. Each records that the
corresponding variable is forced to \(1\). Its arguments are
the one or two \(k\)-tuples indexing that variable. Include in each
rule body the atom of \(\struct X\) or the coordinate equalities
that trigger the gadget. Propagate \(1\) from \(U_1\) through
\(H\) and in both directions along equalities. Reject on
\(\bot\) or if a variable constrained by \(U_0\) is forced to
\(1\). Otherwise setting all remaining variables to \(0\)
gives a solution. The rules use at most \(2k\) variables and
can be listed in time polynomial in \(n\).

Up to order reversal, the nonconstant temporal FP cases
reduce to three bases~\cite[Thm.~1.3, Lemmas~3.4, 3.9 and~3.21]{BR}.
We reduce these to \emph{Ord--Horn}~\cite[Sect.~6]{BR} by efficient basic pp-sampling
(Appendix~\ref{app:temporal}). Applying the first part of this
proof to the fixed Datalog program for
Ord--Horn  gives the reduction to Horn-SAT.
For templates with a constant polymorphism it suffices to detect
\(\bot\) or a constraint whose relation is empty in the template. Conversely,
Theorem~\ref{thm:fpstar-reduction} transfers FPC definability
from Horn-SAT, and FPC coincides with FP on temporal
CSPs~\cite[Thm.~1.3]{BR}
(Appendix~\ref{app:horn-datalog}).\end{proof}

\subsection{Consistency reductions}\label{subsec:consistency-algebra}
Fix finite nonempty sets \(F\subseteq B\) and \(E\subseteq A\).
We recall the \(k\)-consistency construction of Dalmau and
Opr\v{s}al~\cite[Def.~3.10]{DO24} for reducing
\(\PCSP(\struct B|_F,\struct B)\) to
\(\PCSP(\struct A|_E,\struct A)\).
Given an instance \(\struct X\) and \(k\ge1\), the construction
uses partial assignments to \(\struct B|_F\) on at most \(k\)
variables to build an instance \(\struct Y_k(\struct X)\)
from powers of \(\struct A|_E\).

For each \(U\subseteq X\) with \(|U|\le k\), start with the list
of all homomorphisms \(\struct X|_U\to\struct B|_F\).
For every \(V\subseteq U\), delete assignments on \(U\) whose
restriction is absent from the list for \(V\), and assignments
on \(V\) with no extension in the list for \(U\).
Repeat until no list changes. If any list becomes empty, set
\(\struct Y_k(\struct X)\coloneqq\bot\).
Otherwise, let \(S_U\) be the surviving assignments on \(U\).
Restriction gives surjections
\(\rho_{U,V}\colon S_U\to S_V\) for all \(V\subseteq U\).
Define
\[
  \struct Y_k(\struct X)\coloneqq
  \left(\bigsqcup\nolimits_{|U|\le k}
  (\struct A|_E)^{S_U}\right)\big/\!{\sim},
  \qquad y\sim y\circ\rho_{U,V}
  \quad(V\subseteq U,\ y\in E^{S_V}),
\]
where the indicated pairs generate \(\sim\).
If \(h\colon\struct X\to\struct B|_F\), then \(h|_U\in S_U\)
for every \(U\). The map \([y]\mapsto y(h|_U)\) for
\(y\in E^{S_U}\) is a well-defined homomorphism
\(\struct Y_k(\struct X)\to\struct A|_E\), since
\(\rho_{U,V}(h|_U)=h|_V\).

The construction gives a \emph{consistency reduction} if,
for some fixed \(k\) and every instance \(\struct X\),
\(\struct Y_k(\struct X)\to\struct A\) implies
\(\struct X\to\struct B\).
When all lists are nonempty, \(\struct Y_k(\struct X)\to\struct A\)
is equivalent to the existence of homomorphisms
\(f_U\colon(\struct A|_E)^{S_U}\to\struct A\) satisfying
\(f_U(y\circ\rho_{U,V})=f_V(y)\) for every \(V\subseteq U\)
and \(y\in E^{S_V}\).
We use this criterion in the proof of
Theorem~\ref{thm:cyclic-affine-obstruction}.  

\begin{proposition}\label{prop:finite-consistency-fixed}\label{prop:finite-target-modulo}
\leavevmode
\begin{resultitems}
\item\label{item:fixed:description}
If \(\struct B\) is finite, any level or Datalog pp-sampling
of \(\struct B\) works at every order with the description
chosen at order \(|B|\).
\item\label{item:fixed:finite} If \(\struct A,\struct B\) are finite,
\(\struct A\) Datalog pp-samples \(\struct B\) if and only if there is
a consistency reduction from \(\CSP(\struct B)\) to
\(\CSP(\struct A)\).
\item\label{item:fixed:promise} If \(\struct B\) is finite and \(\struct A\)
Datalog pp-samples \(\struct B\), then for some finite nonempty
\(E\subseteq A\) there is a consistency reduction from
\(\CSP(\struct B)\) to \(\PCSP(\struct A|_E,\struct A)\).
\end{resultitems}
\end{proposition}

For~\ref{item:fixed:description}, take \(n=|B|\) and \(F=B\)
in the characterisation of completeness above. The same
description then works at every order, since soundness holds
at every size. For the remaining parts,
Appendix~\ref{app:consistency-preprocessing} shows how to replace
the multiple sorts and definable domains of Dalmau and
Opr\v{s}al~\cite[Def.~3.1]{DO24} by a single tuple domain
and a pp-power.

\section{From temporal CSPs to Zhuk's structure}\label{sec:target}
Up to order reversal, every tractable temporal template
without a constant polymorphism is preserved by one of
\(\min,\mi,\llop,\mx\)~\cite[Thm.~50]{BK10}.
Every temporal relation preserved by one of these operations
has a pp-definition in the corresponding finite relational basis
\(\Dmin\), \(\Dmi\), \(\Dll\), or
\(\Dmx\)~\cite[Lemmas~3.4, 3.9, 3.21 and~4.2]{BR}
(Appendix~\ref{app:temporal}).

\subsection{Finding the next minimum}

We recall the free-set algorithm of Bodirsky and K\'ara~\cite[Thm.~42]{BK10}
for \(\CSP(\Dmx)\). The parity equations used to find the next minimum
class will also appear in our sampling construction.
In every solution of a nonempty \(\Dmx\)-instance, the variables attaining
the global minimum occupy zero or two positions in each constraint,
counting repetitions. Call any nonempty set with this property a
\emph{free set}.

To find one, introduce a variable \(s_v\in\mathbb Z_2\) for each \(v\in X\).
Impose \(s_a+s_b+s_c=0\) for each constraint
\(\Rmx(a,b,c)\)~\cite[Prop.~4.12]{BR} and \(s_x+s_y=0\) for each
equality \(x=y\). The free sets are exactly the supports of the
nonzero solutions.
Reject if \(\bot\) occurs. While variables remain, run rounds
numbered \(i=0,1,\ldots\). If the parity equations for the remaining instance have only the zero solution, reject. Otherwise choose a
free set \(F\), assign \(i\) to every variable in \(F\), and remove \(F\)
and every constraint it meets. Every removed constraint has exactly
two argument positions in \(F\). Every solution restricts to the residual instance. Conversely,
a solution of the residual instance extends by assigning all
variables of \(F\) a common value below every remaining value.
Thus each round preserves satisfiability. On \(n\) variables
there are at most \(n\) successful rounds.

\begin{proposition}\label{prop:mx-three-element-sampling}
The structure \(\Ztemplate\) has the following properties. 
\begin{resultitems}
\item\label{item:prop:mx-three-element-sampling:i}
\(\Ztemplate\) efficiently pp-samples \(\Dmx\) at level four.
\item\label{item:prop:mx-three-element-sampling:ii}
\(\Ztemplate\) pp-constructs Horn-SAT in dimension one.\item\label{item:prop:mx-three-element-sampling:iii}
\(\Ztemplate\) has a ternary WNU polymorphism.
\end{resultitems}
\end{proposition}

\begin{proof}
\emph{\ref{item:prop:mx-three-element-sampling:i}.}
Fix $n\ge 1$. For every instance $\struct X$ of $\CSP(\Dmx)$ we apply the same
pp-gadgets over $\Ztemplate$ to $\Gamma_4\struct X$. A solution of the resulting
instance $\struct Y$ will tell us how to choose successive free sets in
$\struct X$.

\emph{Pending variables and free-set witnesses.}
For each $j\in[n]$, introduce a matrix $(w^j_{uv})_{u,v\in X}$
of variables of $\struct Y$ (Figure~\ref{fig:mx-row-index}).
Given a solution of $\struct Y$, we use the matrices in order
to construct a rational solution of $\struct X$.

The diagonal entry $p^j_u \coloneqq w^j_{uu}$ specifies the status of $u$
after we process matrix $j$. It is $1$ if $u$ has received a
value and $2$ if $u$ is still \emph{pending}. We set $p^0_u \coloneqq 2$,
require $p^n_u=1$, and forbid a change from $1$ back to $2$.

The variables whose entries change from $2$ to $1$ need not
form a free set. To choose successive free sets, we use the
rows of matrix $j$. If $p^j_u=2$, row $u$ consists of $2$'s.
Otherwise it is Boolean and records a \emph{witness}
\(W^j_u\coloneqq\{v\in X\mid w^j_{uv}=1\}\). This set contains
\(u\) and consists only of variables \(v\) with \(p^j_v=1\). It must
meet each constraint still present at the start of round \(j\) in
zero or two positions, counting repetitions.

Choose an unassigned $u$ with $p^j_u=1$ and discard from
$W^j_u$ any variables already assigned. None occurs in a
remaining constraint, so the resulting set still meets each
such constraint in zero or two positions. The set is nonempty because it still contains $u$, so it is a free set in the remaining instance. Assign all variables in this free set the next value in the
sequence $0,1,2,\ldots$ and remove every constraint the set
meets. Repeat until every $u$ with $p^j_u=1$ has received
a value.

Consider the constraint $\Rmx(x_a,x_b,x_c)$ highlighted in
Figure~\ref{fig:mx-row-index}. Among these three variables,
row $x_a$ of the first matrix selects $x_a,x_b$, and row $x_c$
selects $x_b,x_c$. If we use row $x_a$ first, we assign $0$
to all members of its witness, including $x_a$ and $x_b$,
and remove the displayed constraint. If we use row $x_c$ next,
we skip $x_b$ and assign $1$ to the still unassigned members
of its witness, including $x_c$. Thus the same matrix gives us
two successive free sets.

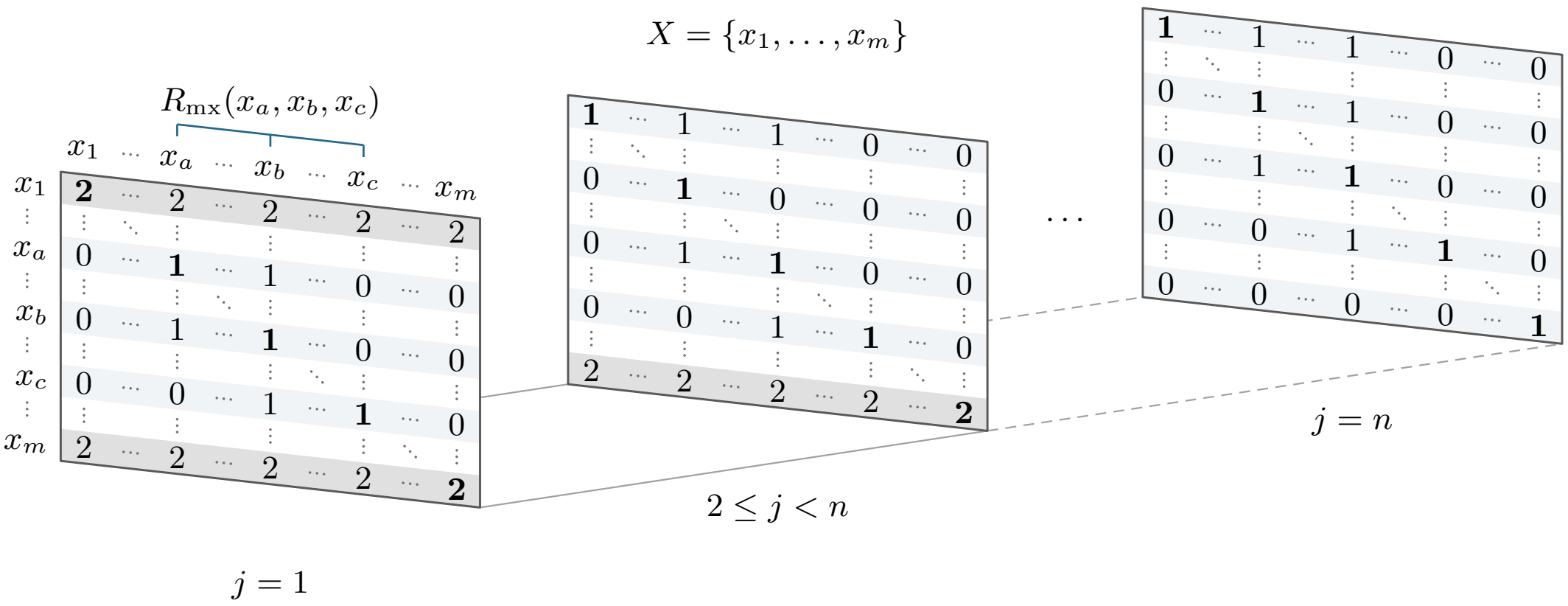
\begin{figure}[htbp]
\centering
\resizebox{\linewidth}{!}{\begin{tikzpicture}[font=\small,line join=round,
    mx plane/.style={x={(.45cm,-.05cm)},y={(0cm,-.31cm)}}]
  % Alternate the five displayed indices with four gaps on both axes.
  % Each omitted variable leaves the pending set in round n with a singleton witness.
  \newcommand{\mxdots}[2]{%
    \foreach \step in {-1,0,1}
      \fill[black!55] ({#1*\step},{#2*\step}) circle[radius=.36pt];}
  \tikzset{mx across/.pic={\mxdots{.15}{0}},
           mx down/.pic={\mxdots{0}{.20}},
           mx diagonal/.pic={\mxdots{.12}{.15}}}
  \coordinate (mxOne) at (0,0);
  \coordinate (mxTwo) at (4.90,.74);
  \coordinate (mxLast) at (10.45,1.58);
  \foreach \slice in {mxOne,mxTwo,mxLast}{
    \begin{scope}[shift={(\slice)},mx plane]
      \coordinate (\slice-top) at (0,9);
      \coordinate (\slice-bottom) at (9,9);
    \end{scope}
  }
  \foreach \edge in {top,bottom}{
    \draw[black!37,line width=.45pt] (mxOne-\edge) -- (mxTwo-\edge);
    \draw[black!37,line width=.45pt,densely dashed] (mxTwo-\edge) -- (mxLast-\edge);
  }

  \newcommand{\mxslice}[3]{%
    \begin{scope}[shift={(#1)},mx plane]
      \fill[white] (0,0) -- (9,0) -- (9,9) -- (0,9) -- cycle;
      \foreach \entries [count=\row from 0] in {#3}{
        \foreach \entry [count=\col from 0] in \entries{
          \ifnum\col=0\relax
            \ifnum\entry=2\relax \def\mxRowColour{black!12}%
            \else \def\mxRowColour{sampleBlue!7}\fi
            \fill[\mxRowColour] (0,2*\row) -- ++(9,0) -- ++(0,1) -- ++(-9,0) -- cycle;
          \fi
          \ifnum\col=\row\relax
            \node[inner sep=0pt] at (2*\col+.5,2*\row+.5) {\(\mathbf{\entry}\)};
          \else
            \node[inner sep=0pt] at (2*\col+.5,2*\row+.5) {\(\entry\)};
          \fi
        }
      }
      \foreach \gap in {1.5,3.5,5.5,7.5}{
        \foreach \shown in {.5,2.5,4.5,6.5,8.5}{
          \pic at (\gap,\shown) {mx across};
          \pic at (\shown,\gap) {mx down};
        }
        \pic at (\gap,\gap) {mx diagonal};
      }
      \draw[black!65,line width=.60pt] (0,0) -- (9,0) -- (9,9) -- (0,9) -- cycle;
      \node[inner sep=0pt] at (4.5,12.15) {\(#2\)};
    \end{scope}
  }
  \mxslice{mxOne}{j=1}{{2,2,2,2,2},{0,1,1,0,0},{0,1,1,0,0},{0,0,1,1,0},{2,2,2,2,2}}
  \mxslice{mxTwo}{2\le j<n}{{1,1,1,0,0},{0,1,0,0,0},{0,1,1,0,0},{0,0,1,1,0},{2,2,2,2,2}}
  \mxslice{mxLast}{j=n}{{1,1,1,0,0},{0,1,1,0,0},{0,1,1,0,0},{0,0,1,1,0},{0,0,0,0,1}}
  \begin{scope}[shift={(mxOne)},mx plane]
    \foreach \idx [count=\pos from 0] in {1,a,b,c,m}{
      \node[inner sep=0pt] at (2*\pos+.5,-.78) {\(x_{\idx}\)};
      \node[anchor=east,inner sep=0pt] at (-.25,2*\pos+.5) {\(x_{\idx}\)};
    }
    \foreach \gap in {1.5,3.5,5.5,7.5}{
      \pic at (\gap,-.78) {mx across};
      \pic at (-.72,\gap) {mx down};
    }
    \draw[sampleBlue,line width=.55pt] (2.5,-1.88) -- (6.5,-1.88);
    \foreach \argcol in {2.5,4.5,6.5}
      \draw[sampleBlue,line width=.55pt] (\argcol,-1.88) -- (\argcol,-1.51);
    \node[inner sep=0pt] at (4.5,-2.88) {\(\Rmx(x_a,x_b,x_c)\)};
  \end{scope}
  \node[inner sep=0pt] at (6.92,1.31) {\(X=\{x_1,\ldots,x_m\}\)};
  \node[inner sep=0pt] at (9.70,-.47) {\(\cdots\)};
\end{tikzpicture}}
\caption{Five rows and columns of the witness matrices (\(n\ge3\)).
In a Boolean row, the \(1\)'s mark the variables in its witness.
For example, row \(x_a\) of the first matrix selects \(x_a,x_b\) from
the highlighted triple. A diagonal \(2\) means that the variable is still pending.}
\label{fig:mx-row-index}
\end{figure}

\emph{Constraints over $\Ztemplate$.}
The formulas $E_1^{(3)}(x,x,x)$ and $E_0^{(3)}(x,x,x)$ define
$M \coloneqq \{1,2\}$ and $N \coloneqq \{0,2\}$, respectively. Since
$M\cap U=\{1\}$ and $M\cap N=\{2\}$, we may use $1$ and $2$
as constants.
For each $v\in X$, set $p^0_v=2$, require $p^n_v=1$, and impose
$M(p^j_v)\land J(p^{j-1}_v,2,p^j_v)$ for every $j\in[n]$.
The $J$-atom rules out a transition from $1$ back to $2$.
For each entry $w \coloneqq w^j_{uv}$, impose
$ 
  E_1^{(3)}(w,w,p^j_u)
  \land \exists t\,\bigl(N(t)\land J(w,t,p^j_v)\bigr).
$
The first atom makes row $u$ Boolean when $p^j_u=1$ and forces every entry to be
$2$ when $p^j_u=2$. If $v$ is pending, the second conjunct forces $w\in N$, so no
free-set witness contains $v$. The row index $u$ belongs to its own witness since
$w^j_{uu}=p^j_u=1$ in every Boolean row. For each equality constraint
$a=b$ of $\struct X$, equate the diagonal entries of $a,b$ and their entries in
every row, in every round.

To check $\Rmx(a,b,c)$ in row $u$ of matrix $j$, write
$\bar p \coloneqq (p^{j-1}_a,p^{j-1}_b,p^{j-1}_c)$ and
$\bar w \coloneqq (w^j_{ua},w^j_{ub},w^j_{uc})$.
Denoting the components of these triples by $p_i$ and $w_i$,
respectively, impose
\begin{equation}\label{eq:mx-row-check}
  P(\bar p,\bar w) \coloneqq
  \exists z_0,\ldots,z_3\,
  \Bigl(E_0^{(4)}(w_1,w_2,w_3,z_0)
  \land \bigwedge\nolimits_{i=1}^3 J(z_{i-1},z_i,p_i)
  \land N(z_3)\Bigr).
\end{equation}
In a Boolean row, $z_0$ is the parity of $w_1,w_2,w_3$.
If $a,b,c$ were all pending before we began processing matrix $j$,
then $p_1=p_2=p_3=2$. The $J$-atoms force $z_0=\cdots=z_3$,
so $N(z_3)$ forces $z_0=0$. If some $p_i=1$, the corresponding $J$-atom no longer requires
$z_{i-1}=z_i$. We may therefore set $z_k=z_0$ for $k<i$ and
$z_k=2$ for $k\ge i$, allowing either parity. If $p^j_u=2$, the entire row consists of $2$'s and we may set all four $z_k$ to $2$.

\emph{Completeness.}
Let $|X|\le n$ and let $h\colon\struct X\to\Dmx$. By numbering its distinct
values in increasing order from $1$, we may assume that $h(X)\subseteq[n]$.
Set $p^j_v=2$ if $h(v)>j$, and $p^j_v=1$ otherwise. For each
Boolean row take $W^j_u=\{v\in X\mid h(v)=h(u)\}$. This respects the equality
constraints, and no variable is pending after round $n$.

On a constraint whose values are all at least $j$, a witness with
$h(u)<j$ selects no position. A witness with $h(u)=j$ selects either
no position or both occurrences of the minimum. Thus~\eqref{eq:mx-row-check}
holds in every row and round.

\emph{Soundness.}
Process the matrices as above. In round \(j\), whenever we choose an
unassigned \(u\) with \(p^j_u=1\), let \(F\) be the unassigned part of
\(W^j_u\). In particular, \(u\in F\). Every variable in a remaining \(\Rmx\)-constraint is
still unassigned, so it was pending at the start of round $j$.
By~\eqref{eq:mx-row-check}, $W^j_u$ meets that constraint in zero or two
positions, and $F$ meets it in the same positions. Thus $F$ is a free set. Each
removed $\Rmx$-constraint has two positions receiving the current value and a
third receiving a larger value later. For an explicit constraint $a=b$, columns $a,b$ agree in every row,
so the two variables enter the same set $F$ and receive the same value. By the end of round $n$ every
variable has received a value, regardless of $|X|$.

\emph{Realization on four-tuples.}
Checking the free-set witness of \(u\) on \(\Rmx(a,b,c)\) involves the four
variables \(u,a,b,c\). To each \((u,a,b,c)\in X^4\) we assign
\[
 \bigl(\underbrace{p^j_u,p^j_a,p^j_b,p^j_c}_{\text{ diagonal entries}},
       \underbrace{w^j_{ua},w^j_{ub},w^j_{uc}}_{\text{ entries of row }u}\bigr)_{j=1}^{n}
 \ \in\ \{0,1,2\}^{7n}.
\]
The same diagonal or row entry can occur in many tuples.
Overlap relations ensure that all copies agree in every homomorphism
\(\Gamma_4\struct X\to\struct C_n\). For example,
matching the first two positions of \((u,u,b,c)\) to the first
position of another tuple identifies \(w^j_{uu}\) with \(p^j_u\).

The conditions on each diagonal sequence \((p^j_v)_j\) and each
individual \(w^j_{uv}\) hold independently of the constraints of \(\struct X\).
Each involves only coordinates assigned to a single four-tuple.
We impose them through the full overlap
\(\mathrm{eq}_{\mathrm{id},\mathrm{id}}\), which relates each
tuple exactly to itself. Every diagonal and row entry occurs
in some four-tuple. The unary relation \(R_{\mathrm{mx},(2,3,4)}\)
holds at \((u,a,b,c)\) exactly when \(\Rmx(a,b,c)\) is a constraint
of \(\struct X\). As its formula we take
\(\bigwedge_{j}P(p^{j-1}_a,p^{j-1}_b,p^{j-1}_c,w^j_{ua},w^j_{ub},w^j_{uc})\),
using the coordinates assigned to \((u,a,b,c)\) and the
constant \(2\) for \(p^0\). Thus each \(\Rmx\)-constraint is imposed
in every row \(u\). The unary relation \(\mathrm{Eq}_{(2,3)}\)
imposes \(p^j_a=p^j_b\) and \(w^j_{ua}=w^j_{ub}\) for all \(j\)
whenever \(a=b\) is a constraint of \(\struct X\), even if \(a,b\)
are distinct variables. An explicit \(\bot\) passes through as usual.
All remaining unary relations get the empty conjunction.
These formulas define a pp-power \(\struct C_n\) of
\(\Ztemplate\) with \(\Gamma_4\struct X\to\struct C_n\) exactly when
\(\struct Y\to\Ztemplate\). They have \(O(n)\) atoms and can be
constructed in time polynomial in \(n\).

\emph{\ref{item:prop:mx-three-element-sampling:ii}.}
Encode Boolean $0,1$ by $1,2$, respectively. Both encoded
singletons are pp-definable as above. For the Horn relation,
restrict $x,y,z$ to $M$ and impose
$\exists t\,(J(2,t,x)\land J(t,z,y))$.
If $x=y=2$, the two atoms force $2=t=z$.
If $x=1$, we may take $t=z$, and if $y=1$, we may take $t=2$.
Thus the formula expresses $(x=2\land y=2)\Rightarrow z=2$
on $M$.
The encoding gives a homomorphism from $\Hs$ to this
one-dimensional pp-power of $\Ztemplate$. Its inverse on $M$
extends to a homomorphism back to $\Hs$ by sending $0$ to either
Boolean value, since $0$ occurs in no tuple of the encoded
relations.

\emph{\ref{item:prop:mx-three-element-sampling:iii}.}
Zhuk~\cite[Sect.~4.3, Claim~4.4]{Zhu26} identifies \(\Pol(\Ztemplate)\)
as one of Jankovec's minimal Taylor clones on three elements~\cite{Jan22}.
It is generated by a ternary operation $f$ that acts 
as addition modulo~\(2\) on \(\{0,1\}\) and as minimum on \(\{0,2\}\) and
  \(\{1,2\}\). Each of these restrictions is symmetric, and the WNU
identities involve only two elements, so $f$ is a WNU.
\end{proof}
\begin{proof}[Proof of Theorem~\ref{main:temporal}\ref{item:main:temporal:finite}]
Let \(\struct B\) be a tractable temporal template.
If \(\CSP(\struct B)\) is definable in fixed-point logic, Horn-SAT efficiently pp-samples
\(\struct B\) at some level by Theorem~\ref{main:horn}, and \(\Ztemplate\) pp-constructs
Horn-SAT by Proposition~\ref{prop:mx-three-element-sampling}\ref{item:prop:mx-three-element-sampling:ii}.
Otherwise, up to order reversal, every basic relation of \(\struct B\)
has a pp-definition in \(\Dmx\)~\cite[Thms.~1.3 and~2.14, Lem.~4.2]{BR}.
Thus \(\Dmx\) pp-constructs \(\struct B\), and \(\Ztemplate\) efficiently
pp-samples \(\Dmx\) at level four by
Proposition~\ref{prop:mx-three-element-sampling}\ref{item:prop:mx-three-element-sampling:i}.
Proposition~\ref{prop:sampling-transitivity} now gives an efficient level
pp-sampling of \(\struct B\) by \(\Ztemplate\) in both cases.
\end{proof}

\subsection{Optimal temporal covers}
For a given notion of reduction, a set of tractable temporal
templates is a \emph{cover} if every tractable temporal CSP
reduces to the CSP of one of its members.
The proof of the following theorem is in Appendix~\ref{app:temporal-covers}.
\begin{theorem}\label{thm:temporal-cover}
The minimum sizes of a cover are as follows.
\begin{resultitems}
\item\label{item:cover:four} Four structures are needed for pp-constructions:  \(\Dmin,\Dmi,\Dll,\Dmx\).
\item\label{item:cover:two} Two structures suffice for basic pp-sampling
and for level pp-sampling: \(\Dll\) and \(\Dmx\).
\item\label{item:cover:one} One structure suffices for Datalog
pp-sampling: \(\Dmx\).
\end{resultitems}
The upper bounds are efficient and the lower bounds hold without
an efficiency hypothesis.
\end{theorem} 
\begin{proof}[Proof sketch]
For pp-constructions the four bases are pairwise incomparable.
The three bases with CSPs in FP cannot pp-construct \(\Dmx\), since
\(\CSP(\Dmx)\) lies outside FPC~\cite[Thm.~4.23]{BR} and pp-constructions
preserve FPC definability (Theorem~\ref{thm:fpstar-reduction}).
Each of them pp-constructs \(\Hs\), which \(\Dmx\) cannot do
(Theorem~\ref{thm:mx-horn-separation}).

Among the three FP bases, identities of polymorphisms exclude three
directions. In the other three, uniformly continuous minion homomorphisms
exist. Here the key is that a pp-construction encodes every rational
by a tuple of fixed length. On any finite set of such tuples,
Ramsey's theorem lets us choose the decoder so that the comparison
of two decoded values depends only on the joint order type of the
two tuples. For tuples of the same order type, subdividing the segment
between them into short steps shows that the common order type and
the coordinatewise comparisons
suffice.  Indeed, on a sufficiently short step, distinct entries remain separated even across consecutive tuples.
Appendix~\ref{app:four-bases} uses this observation
to show, for instance, that encoding \(\Dmin\) over \(\Dmi\) or \(\Dll\)
requires a different order type for each rational. A fixed tuple
length allows only finitely many order types.

For basic pp-sampling, \(\Dll\) covers the FP cases via Ord--Horn,
and \(\Dmx\) pp-constructs the rest. Suppose one tractable temporal
template \(\struct A\) covered both bases by level pp-sampling.
If \(\CSP(\struct A)\) is in FP, then \(\CSP(\Dmx)\) reduces via
\(\CSP(\struct A)\) to Horn-SAT by Theorem~\ref{main:horn},
contradicting Theorem~\ref{thm:boolean-consistency}.
Otherwise \(\Dmx\) pp-constructs \(\struct A\), so Horn-SAT reduces
via \(\CSP(\Dll)\) and \(\CSP(\struct A)\) to \(\CSP(\Dmx)\) by
level pp-sampling, contradicting Theorem~\ref{thm:mx-horn-separation}.
With Datalog preprocessing, the programs of Theorem~\ref{main:horn}
can handle the FP cases by imposing \(\bot\) on rejection, so \(\Dmx\) suffices.
\end{proof}

\section{Limits of pp-sampling for temporal CSPs and Horn-SAT}\label{sec:optimal}
\subsection{Basic pp-sampling preserves height-one identities locally}

\begin{proposition}\label{prop:basic-local-minion}
If \(\struct A\) pp-samples \(\struct B\) in the basic sense, then for every
finite nonempty \(F\subseteq B\) there is a uniformly continuous minion
homomorphism \(\Pol(\struct A)\to\Pol(\struct B|_F,\struct B)\).
The converse holds if \(\struct A\) is finite or countably infinite and
\(\omega\)-categorical.
\end{proposition}
The proof of Proposition~\ref{prop:basic-local-minion} is in Appendix~\ref{app:basic-local-minion}.

Proposition~\ref{prop:basic-local-minion} explains why basic pp-sampling
cannot replace level pp-sampling in Theorem~\ref{main:temporal}\ref{item:main:temporal:finite}.
A finite structure with a WNU polymorphism has cyclic polymorphisms of
every sufficiently large prime arity \(p\)~\cite{BK12,BOP}.
If it pp-sampled \((\Q;\ne)\) in the basic sense,
Proposition~\ref{prop:basic-local-minion} would give a cyclic homomorphism
\((\{0,1,2\};\ne)^p\to(\Q;\ne)\). A proper three-colouring of a
\(p\)-cycle gives a tuple that differs from its cyclic shift in every
coordinate. A cyclic operation takes the same value on both tuples,
hence does not preserve \(\ne\). Yet after identifying
variables required to be equal, \(\CSP(\Q;\ne)\) only checks
for \(\bot\) or a constraint \(x\ne x\).

For \(\Dmx\), Mottet~\cite[Prop.~36]{Mot25} rules out a cyclic homomorphism
\((\Dmx|_{\{0,1,2\}})^p\to\Dmx\) for every prime \(p\equiv1\pmod 4\).
Since there are arbitrarily large such primes, no finite structure with a
WNU polymorphism pp-samples \(\Dmx\) in the basic sense either.

\subsection{The Boolean lower bound for temporal parity}\label{subsec:affine-consistency}
The reduction from $\CSP(\Dmx)$ to $\CSP(\Ztemplate)$ in the proof of
Theorem~\ref{main:temporal}\ref{item:main:temporal:finite} uses parity
equations to check the Boolean rows of the witness matrices.
This raises the decisive case of Theorem~\ref{thm:boolean-consistency}.
Does $\CSP(\Dmx)$ reduce to $\CSP(\struct Z_2)$ by Datalog pp-sampling?

To rule out such a reduction, we consider
$\PCSP(\Dmx|_{[m]},\Dmx)$ for $m\ge1$. The task is to distinguish
instances with a solution in $[m]$ from those with no rational
solution. We show that the reduction would allow the test defined
below to solve this problem at the same width for every $m$.
For each \(m\), however, the least width is \(m+2\).

%\subparagraph*{The affine consistency test.}
Fix $m,k\ge1$. The $\mathbb Z_2$-affine $k$-consistency relaxation
of Dalmau and Opr\v{s}al~\cite[Def.~4.7]{DO24} produces a system
of linear equations modulo two. We say that an instance passes
the \emph{$\mathbb Z_2$-affine consistency test at width $k$}
if this system has a solution.

First enforce $k$-consistency with respect to $\Dmx|_{[m]}$
as in Section~\ref{subsec:consistency-algebra}. For each set $U$
of at most $k$  variables, let $S_U$ consist of the remaining
partial assignments on $U$. The equations ask us to select an odd
number of assignments from each $S_U$. For every $T\subseteq U$,
an assignment on $T$ must be selected exactly when an odd number
of selected assignments on $U$ extend it.
Writing $\lambda_U(f)\in\mathbb Z_2$ for the indicator that $f$
is selected, we obtain
\begin{equation}\label{eq:mx-affine-weights}
  \sum\nolimits_{f\in S_U}\lambda_U(f)=1,\qquad
  \sum\nolimits_{\substack{f\in S_U\\ f|_T=g}}\lambda_U(f)=\lambda_T(g)
  \quad(T\subseteq U,\ g\in S_T).
\end{equation}
If any $S_U$ is empty, the first equation already fails.
By~\cite[Lem.~4.8]{DO24}, an instance \(\struct X\) passes exactly
when \(\struct Y_k(\struct X)\to\struct Z_2\), where the construction
uses \(\Dmx|_{[m]}\) and \(\struct Z_2\).

A solution $h$ in $[m]$ passes the test at every width by selecting
just $h|_U$ for each $U$. We therefore define the
\emph{$\mathbb Z_2$-affine consistency width} of
$\PCSP(\Dmx|_{[m]},\Dmx)$ as the least $k$ for which the test
rejects every instance with no rational solution.
 
\begin{example}
    Take $m=2$ and impose $\Rmx$ on each of the four three-element
subsets of $\{a,b,c,d\}$. Suppose there was a rational solution.
For each variable $v$, let $s_v$ indicate whether $v$ attains
the global minimum. The sum of the indicators on each triple
must be even. Comparing any two triples shows that the indicators
of the two omitted variables agree. Thus all four indicators are
equal, and even parity on a triple forces them all to be zero.
This contradicts the existence of a minimum.
Yet the test accepts at width three. On each triple, select all
three assignments that give one variable the value $2$ and the
other two the value $1$. On each pair, their restrictions are
$(1,1)$, $(1,2)$ and $(2,1)$, each occurring once, so select
all three. On each singleton, the value $1$ occurs twice and
$2$ once, so select only the assignment with value $2$.
All these assignments survive $3$-consistency, and the selections
satisfy~\eqref{eq:mx-affine-weights}. At width four, the list
for $\{a,b,c,d\}$ is empty, so the test rejects.
\end{example}

For \(m=2\), the example shows that width three is insufficient,
and the following theorem shows that width four suffices.
No fixed level of the Sherali--Adams hierarchy solves this promise
problem even for \(m=2\)~\cite[Prop.~37]{Mot25}.
Both tests require consistent marginals on overlapping sets of variables,
as in the hierarchies studied by Ciardo and \v{Z}ivn\'y~\cite{CZ23}.
Sherali--Adams uses probability distributions, while our weights lie
in \(\mathbb Z_2\).

\begin{theorem}\label{thm:mx-affine-width}
The \(\mathbb Z_2\)-affine consistency width of \(\PCSP(\Dmx|_{[m]},\Dmx)\) is \(m+2\).
\end{theorem}
\begin{proof}
\emph{Lower bound.}
Put \(k \coloneqq m+1\). We construct an instance with no rational solution
that passes the test at width \(k\). As in the FPC lower bound of
Bodirsky and Rydval~\cite[Thm.~4.23]{BR}, we use a \(3\)-uniform
hypergraph \(G \coloneqq (V,E)\) of Gurevich and Shelah~\cite[Thm.~3.1]{GS96} with
the following properties.
\begin{resultitems}
\item Every nonempty \(S\subseteq V\) meets some edge in an odd
number of vertices.
\item\label{item:hypergraph:edge-bound} Every nonempty \(S\subseteq V\) with \(|S|\le 6k\) spans fewer than \(|S|/2\) edges.
\end{resultitems}
Impose \(\Rmx\) on each edge. The first property rules out a
rational solution, since the set of vertices attaining the
minimum would meet every edge in zero or two vertices.

We use the second property of the hypergraph to construct local
solutions. For each $U\subseteq V$ with $|U|\le k$, we construct a quotient
$L_U$ of the $|U|$-dimensional space $(\mathbb Z_2)^U$ such that
$\dim L_U\le m$. We represent each vertex $u\in U$ by the image
of its unit vector $e_u$ in $L_U$.

We require that each image be nonzero and that the three images on every edge contained in \(U\) sum to zero. We also require each inclusion
$T\subseteq U$ to induce a linear embedding $L_T\to L_U$ that
preserves the vectors representing the vertices of $T$.

To compare the coordinate spaces for different sets $U$, we
regard each $(\mathbb Z_2)^U$ as a subspace of $(\mathbb Z_2)^V$
by extending vectors by zero outside $U$. The incidence vector
of an edge $\{a,b,c\}$ is $e_a+e_b+e_c$. If the edge lies in
$U$, this vector must map to zero in $L_U$.

Let \(N_U\) consist of all vectors supported on \(U\) that are sums
modulo two of the incidence vectors of at most \(k\) edges of \(G\).
The edges themselves may leave \(U\) (Figure~\ref{fig:mx-edge-sum} in Appendix~\ref{app:affine-edges}).
We have
$N_T=N_U\cap(\mathbb Z_2)^T$ whenever $T\subseteq U$.
To see that $N_U$ is a subspace, consider $s$ distinct edges
with $1\le s\le 2k$ whose union has $t$ vertices.
Since $t\le 3s\le 6k$, property~\ref{item:hypergraph:edge-bound}
gives $t>2s$. Counting each vertex once leaves $3s-t<s$ further
occurrences. Thus more than $s$ vertices occur exactly once, so
the sum of the incidence vectors has more than $s$ nonzero coordinates. Now let $x,y\in N_U$. Cancelling repeated edges in pairs in the
sum $x+y$ leaves $s\le 2k$ distinct edges. If $s>0$, then
$s<|\operatorname{supp}(x+y)|\le |U|\le k$.
Hence $x+y\in N_U$. Since the empty sum gives $0\in N_U$,
this proves that $N_U$ is a subspace over $\mathbb Z_2$. 
The same count shows that no unit vector lies in $N_U$.

Take \(L_U \coloneqq (\mathbb Z_2)^U/N_U\) and represent each vertex by
the image of its unit vector. These images are nonzero and sum
to zero on every edge in \(U\). The required embeddings follow
from \(N_T=N_U\cap(\mathbb Z_2)^T\).
We need one adjustment to ensure \(\dim L_U\le m\).
The only exception is when \(|U|=m+1\) and \(N_U=\{0\}\).
In this case, quotient further by the span of the all-ones vector
on \(U\). Its full support ensures that all vertex vectors remain
nonzero and that the quotient is injective on
\((\mathbb Z_2)^T\) for every proper subset \(T\subsetneq U\).

\emph{From vectors to local solutions.}
Embed each \(L_U\) in \(W \coloneqq (\mathbb Z_2)^m\). A \emph{complete flag}
in \(W\) is a chain
$ 
  0=W_0\subsetneq W_1\subsetneq\cdots\subsetneq W_m=W, 
$ 
where $\dim W_i=i$.
Each flag gives an assignment on \(U\). Give a vertex label
\(m+1-i\) if its vector lies in \(W_i\setminus W_{i-1}\).

On any edge in \(U\), let \(i\) be the largest index that occurs.
In \(W_i/W_{i-1}\cong\mathbb Z_2\), the three vertex vectors
sum to zero and at least one is nonzero. Hence exactly two are
nonzero in the quotient. These two vertices receive the minimum
label, so the assignment satisfies \(\Rmx\).

For \(m=2\), a flag is determined by the choice of \(W_1\),
one of the three one-dimensional subspaces of \(W\).
The nonzero vector in \(W_1\) gets label \(2\) and the other
two nonzero vectors get label \(1\). On an edge, this gives exactly the
three assignments of the preceding example.

For \(T\subseteq U\), we have two embeddings of \(L_T\) in \(W\),
one directly and one through \(L_U\). An automorphism of \(W\)
takes one embedding to the other and permutes the complete
flags. Thus each assignment on \(T\) occurs equally often whether
we label \(T\) directly or label \(U\) and restrict to \(T\).
In particular, the assignments obtained from flags survive
\(k\)-consistency.

Let \(\lambda_U(f)\) be the number of flags inducing \(f\), taken
modulo two. The equality of multiplicities gives the restriction
equations in~\eqref{eq:mx-affine-weights}. There are $2^m-1$ choices for $W_1$, one per nonzero vector of $W$.
The completions correspond to complete flags in
$W/W_1$. By induction on $m$, the number of flags is odd, so the
weights sum to \(1\) in \(\mathbb Z_2\). At smaller widths restrict the family
to the smaller sets, giving weight zero to any additional survivors.

\emph{Upper bound.}
Suppose an instance with no rational solution passes the test
at width \(m+2\). The test rejects an explicit \(\bot\) immediately.
Choose an unsatisfiable induced subinstance with as few variables as
possible. For each set \(U\) of at most \(m+2\) of its variables,
retain the original \(S_U\) and weights \(\lambda_U\). The assignments in
\(S_U\) still satisfy all constraints on \(U\), and the equations
in~\eqref{eq:mx-affine-weights} on the retained sets are unchanged.

The homogeneous parity equations of the subinstance, together with
its equalities, have only the zero solution.
Otherwise the support of a nonzero solution would be a free set.
Removing it would leave a satisfiable instance by minimality,
and we could extend a solution by giving the free set a new
least value.

We prove by induction on \(i=1,\ldots,m\) that the total weight of
assignments giving \(v\) the label \(i\) is zero even after prescribing
labels on any set \(T\) of at most \(m-i\) variables, possibly including
\(v\). Fix such a set \(T\) and a prescription \(\alpha\colon T\to[m]\).
For each vertex \(v\), let \(q_v\) be the total weight modulo two of
assignments in \(S_{T\cup\{v\}}\) extending \(\alpha\) and giving \(v\)
label \(i\). Incompatible prescriptions give weight zero
(see Appendix~\ref{app:affine-marginals} for the marginal identity).

For a constraint \(\Rmx(a,b,c)\) of the minimal subinstance, put
\(S\coloneqq T\cup\{a,b,c\}\). Since \(|S|\le m+2\), the restriction
equations express each $q_v$, for $v\in\{a,b,c\}$, as the total
weight of extensions of $\alpha$ to $S$ that give $v$ label $i$.
Thus in $q_a+q_b+q_c$ we count each extension's weight once
for each position of $(a,b,c)$ labelled $i$.
The minimum occurs twice, so only extensions with maximum \(i\)
contribute to the sum.

For \(i=1\) there are no such extensions. For \(i>1\), group them
by the position of the maximum and the value \(r<i\) of the minimum.
Consider the extensions \(h\) with labels \((i,r,r)\) on \((a,b,c)\).
Since \(h(a)=i\) and \(h(b)=r<i\) force \(h(c)=r\), the restriction equations
give this group the same total weight as the extensions of
\(\alpha\) to \(T\cup\{a,b\}\) with \(h(a)=i\) and \(h(b)=r\).
This weight is zero by the induction hypothesis for \(b\) and
label \(r\). Indeed, adding \(h(a)=i\) to \(\alpha\) prescribes labels
on at most \(|T|+1\le m-r\) variables.

The same argument applies to each position of the maximum,
so \(q_a+q_b+q_c=0\). Likewise, an equality \(a=b\) gives
\(q_a=q_b\). Thus \(q\) solves the homogeneous system, whose only
solution is zero. This completes the induction.

Taking \(T=\varnothing\), we find that all \(m\) singleton weights
at each vertex vanish, whereas~\eqref{eq:mx-affine-weights}
requires them to sum to one.
\end{proof}

\begin{proof}[Proof of Theorem~\ref{thm:boolean-consistency}]
Let \(\struct A\) have at most two elements and a WNU polymorphism.
If necessary, adjoin an isolated element to obtain a Boolean
template with the same CSP. By Dalmau and
Opr\v{s}al~\cite[Fig.~1(b) and Cor.~3.13]{DO24},
\(\CSP(\struct A)\) admits a consistency reduction to
\(\CSP(\struct Z_2)\). Hence \(\struct Z_2\) Datalog pp-samples
\(\struct A\) by Proposition~\ref{prop:finite-consistency-fixed}\ref{item:fixed:finite}.
By transitivity, it suffices to show that \(\struct Z_2\) cannot
Datalog pp-sample \(\Dmx\).

Suppose it does, via \((\mathcal I_m,\struct C_m)_{m\ge1}\).
Choose \(k\) bounding the number of variables of an instance in
any one rule, output tuple or output constraint of \(\mathcal I_m\). The bounds
in the definition of Datalog pp-sampling allow us to choose \(k\)
independently of \(m\).

Fix \(m\ge1\). By completeness at order \(m\), there is a homomorphism
\(h\colon\mathcal I_m(\Dmx|_{[m]})\to\struct C_m\).
Let \(\struct X\) be any instance that passes the \(\mathbb Z_2\)-affine
consistency test at width \(k\) with respect to \(\Dmx|_{[m]}\). For each \(U\subseteq X\) with \(|U|\le k\), let \(S_U\)
consist of the partial solutions \(\struct X|_U\to\Dmx|_{[m]}\)
that survive \(k\)-consistency. Since \(\struct X\) passes the test, we can choose weights \(\lambda_U\colon S_U\to\mathbb Z_2\)
satisfying~\eqref{eq:mx-affine-weights}.
We use \(h\) and these weights to construct a homomorphism
\(g\colon\mathcal I_m(\struct X)\to\struct C_m\).
For an element \(\bar x\) of \(\mathcal I_m(\struct X)\), let \(U\)
be the set of entries of \(\bar x\) and put
$ 
  g(\bar x) \coloneqq \sum_{f\in S_U}\lambda_U(f)\,h(f(\bar x)),
$ 
where \(f\) acts coordinatewise and the sum is taken coordinatewise
modulo two. By the restriction equations, we get the same value
using any larger set of at most \(k\) variables.

Suppose \(R(\bar x_1,\ldots,\bar x_r)\) holds in \(\mathcal I_m(\struct X)\).
Let \(U\) consist of all variables occurring in these tuples. Since
\(|U|\le k\), we can compute every \(g(\bar x_i)\) using \(\lambda_U\).
We claim that for every \(f\in S_U\),
\(R(f(\bar x_1),\ldots,f(\bar x_r))\) holds in
\(\mathcal I_m(\Dmx|_{[m]})\).
We prove this by induction on the derivation. Input constraints
are preserved since \(f\) is a partial homomorphism.
For a rule application, let \(V\) contain all variables used,
including those occurring only in the premises. Since
\(|V|\le k\), we can extend \(f\) to some \(f'\in S_V\).
Its restriction to the variables of each premise survives,
so by induction all premises hold under the same assignment
\(f'\). Applying the rule gives the desired conclusion
(Appendix~\ref{app:affine-transfer}).
The argument also applies to a nullary goal, starting with
the empty assignment. Thus rejection on \(\struct X\) would
contradict completeness on \(\Dmx|_{[m]}\).
Applying \(h\) gives a tuple in \(R^{\struct C_m}\) for each \(f\). Since this relation is affine and the weights sum to one, the
weighted sum \((g(\bar x_1),\ldots,g(\bar x_r))\) also belongs to
\(R^{\struct C_m}\). Thus \(g\) is a homomorphism.

By soundness at order \(m\), \(\struct X\to\Dmx\) regardless of
the size of \(\struct X\). Hence the test solves
\(\PCSP(\Dmx|_{[m]},\Dmx)\) at width \(k\) for every \(m\).
This contradicts Theorem~\ref{thm:mx-affine-width}, which
gives the least width as \(m+2\).
\end{proof}

\subsection{Level pp-sampling of Horn-SAT}\label{sec:optimal_horn_sat}

A reduction of Horn-SAT by level pp-sampling to either \(\CSP(\Dmx)\)
or an affine CSP would give polynomial-size monotone span programs
for Horn unsatisfiability. A lower bound of Pitassi and Robere rules
out both reductions.

%\emph{Monotone span programs.}
A \emph{monotone span program}~\cite{KW93} over a field \(K\) consists
of a matrix over \(K\) and a target vector \(t\). Each row is labelled
by an input bit and is available when that bit is \(1\). The program
accepts if \(t\) lies in the span of the available rows. Its size is
the total number of rows.
We encode CSP instances on \([n]\) by one bit per possible constraint,
indicating whether it is present. Since adding constraints preserves
both acceptance by the span program and unsatisfiability of the instance, we use monotone span programs
to decide unsatisfiability.

\begin{theorem}\label{thm:horn-span-lower}
Over every field, monotone span programs for unsatisfiability of
Horn-SAT instances on \([n]\) require \(n^{\Omega(\log n)}\) rows.
\end{theorem}
\begin{proof}
Pitassi and Robere~\cite[Thm.~7.1]{PR18span} prove this bound for
directed \(s\)--\(t\) reachability in layered graphs, extending
an earlier bound over \(\mathbb R\)~\cite[Thm.~1.1]{RPRC16}.

We encode a layered graph by a Horn instance that is unsatisfiable
exactly when \(s\) reaches \(t\). With one variable \(x_v\) per vertex,
impose \(U_1(x_s)\), \(U_0(x_t)\) and, for each edge \(u\to v\),
the implication \(H(x_u,x_u,x_v)\). A path from \(s\) to \(t\)
forces \(x_t=1\), a contradiction. Otherwise, assigning \(1\)
precisely to the vertices reachable from \(s\) satisfies the instance.

To transfer the lower bound, we turn any monotone span program for
Horn unsatisfiability into one for reachability without adding rows.
For each possible edge \(u\to v\), relabel the rows for
\(H(x_u,x_u,x_v)\) by the corresponding edge bit.
The rows for \(U_1(x_s)\) and \(U_0(x_t)\) are always available,
so we work modulo their span. Discard the rows for constraints
that never occur. Hence the same lower bound
holds for Horn unsatisfiability.
\end{proof}

%\emph{Affine targets.}
An \emph{affine structure over a finite field \(K\)} has finite
signature and domain \(K^d\) for some \(d\). Each relation is defined
by a possibly inconsistent system of linear equations over \(K\). A gadget over such a structure gives a system \(Ax=b\).
It is inconsistent exactly when the rows of \((A\mid b)\) span
\((0,\ldots,0,1)\).
To obtain a monotone span program, we need one matrix for all
instances on \([n]\). For each \(\bar x\in[n]^k\) and unary symbol
\(R_i\) of the full power, include the equations for the gadget of
\(R_i(\bar x)\). Label each row by the input bit for
\(R(x_{i(1)},\ldots,x_{i(r)})\). The rows for overlaps are always
available, since the tuples alone determine which entries coincide.
The available rows thus span \((0,\ldots,0,1)\) exactly when
\(\struct X\) is unsatisfiable. There are \(n^k\) tuples and
\(n^{2k}\) pairs of tuples. Since \(k\) is fixed, polynomial-size
gadget descriptions give a monotone span program over \(K\)
with polynomially many rows (Appendix~\ref{app:affine-span}).

\begin{corollary}\label{cor:affine-horn-order}
No affine structure over a finite field pp-samples \(\Hs\) at any
level. The same holds for \((\Q;<)\) if the gadget descriptions
have polynomial size.
\end{corollary}
\begin{proof}
Since \(\Hs\) has two elements, the pp-power at order two works at
every order (Proposition~\ref{prop:finite-consistency-fixed}\ref{item:fixed:description}).
Thus any level pp-sampling would give polynomial-size monotone span
programs for Horn unsatisfiability, contradicting
Theorem~\ref{thm:horn-span-lower}.
For \((\Q;<)\), impose \(x_u<x_v\) for each edge \(u\to v\) of a
layered graph and add \(x_t<x_s\). Since the graph is acyclic,
the instance is unsatisfiable exactly when \(s\) reaches \(t\).
Thus a monotone span program for unsatisfiability over \((\Q;<)\)
would decide layered \(s\)--\(t\) reachability with no additional rows.
The lower bound of \(n^{\Omega(\log n)}\) for reachability
therefore rules out polynomial-size gadget descriptions.
\end{proof}

%\emph{Temporal parity as a target.}
For \(\Dmx\), we use the parity equations of the free-set algorithm.
When \(\Dmx\) pp-samples a finite template \(\struct B\) at some level,
we can bound the number of rational values needed to solve the
gadgets independently of the size of the \(\struct B\)-instance.

\begin{proposition}\label{prop:mx-finite-span}
If \(\Dmx\) pp-samples a finite structure \(\struct B\) at some level,
then unsatisfiability of \(\struct B\)-instances on \([n]\) has
polynomial-size monotone span programs over \(\mathbb Z_2\).
\end{proposition}
\begin{proof}[Proof sketch]
Fix a pp-sampling at level \(k\). By Proposition~\ref{prop:finite-consistency-fixed}\ref{item:fixed:description},
we can use the pp-power \(\struct C_{|B|}\) at every order. For an instance \(\struct X\),
put \(G(\struct X) \coloneqq (\Gamma_k\struct X)_{\struct C_{|B|}}\).
By completeness, \(G(\struct B)\) has a rational solution.
Fix one and let \(q\) be the number of distinct values it uses.

Every homomorphism \(\struct X\to\struct B\) induces a homomorphism
\(G(\struct X)\to G(\struct B)\). Composing with the fixed solution
gives a solution of \(G(\struct X)\) using at most \(q\) values.
If \(\struct X\not\to\struct B\), soundness gives that \(G(\struct X)\)
has no rational solution.
To distinguish these cases, a polynomial-size monotone span program over
\(\mathbb Z_2\) implements \(q\) rounds, each deleting every variable
that belongs to some current free set (Appendix~\ref{app:mx-span}).
\end{proof}

\begin{theorem}\label{thm:mx-horn-separation}
\(\Dmx\) does not pp-sample \(\Hs\) at any level.
\end{theorem}
\begin{proof}
Such a sampling would give polynomial-size monotone span programs
over \(\mathbb Z_2\) for Horn unsatisfiability by
Proposition~\ref{prop:mx-finite-span}, contradicting
Theorem~\ref{thm:horn-span-lower}.
\end{proof}

%\emph{What Datalog preprocessing adds.}
Even between two-element cores, a consistency reduction
need not give a level pp-sampling. Consider \(\Hs\) and
\(\struct U \coloneqq (\{0,1\};U_0,U_1)\). Both are cores since both singletons
are named. A fixed Datalog program detects Horn unsatisfiability by
propagating truth along implications and in both directions along
equalities. On rejection, it imposes
\(U_0(x)\) and \(U_1(x)\) on the same variable. Otherwise it imposes
no constraints. This gives a consistency reduction
from \(\CSP(\Hs)\) to \(\CSP(\struct U)\) by
Proposition~\ref{prop:finite-consistency-fixed}\ref{item:fixed:finite}.
Yet \(\struct U\) is affine, so it cannot pp-sample \(\Hs\) at any
level by Corollary~\ref{cor:affine-horn-order}.
For \(\CSP(\Q;<)\), Datalog computes the equivalence relation
generated by the equality constraints and detects directed cycles
of \(<\)-constraints on the resulting classes by transitive closure.
With the explicit false constraint \(\bot\), both Horn-SAT and
\(\CSP(\Q;<)\) thus reduce by Datalog pp-sampling to any nonempty
template, including \(\Dmx\).
The separation for \(\Dmx\) also shows why uniform continuity matters in Proposition~\ref{prop:basic-local-minion}.

\begin{proposition}\label{prop:mx-minion}
There is a minion homomorphism \(\Pol(\Dmx)\to\Pol(\Hs)\),
but no such homomorphism is uniformly continuous.
\end{proposition}
\begin{proof}[Proof sketch]
We can select a nonempty set of
arguments of each \(f\in\Pol(\Dmx)\) compatibly with taking minors (Appendix~\ref{app:mx-minion}).
Mapping \(f\) to the Boolean conjunction of the selected arguments
gives a minion homomorphism to \(\Pol(\Hs)\).

A uniformly continuous minion homomorphism would imply that
\(\Dmx\) pp-constructs \(\Hs\)~\cite[Thm.~1.8]{BOP} and hence
pp-samples \(\Hs\) at some level. This contradicts
Theorem~\ref{thm:mx-horn-separation}.
\end{proof}

In fact, no such minion homomorphism can preserve composition of operations, as every \emph{clone} homomorphism must.
Indeed, it automatically preserves projections, since these are
minors of the identity, the only unary polymorphism of \(\Hs\).
Preservation of composition would then
imply uniform continuity~\cite[Thm.~1 in Sect.~6 and subsequent remark]{KP26}.

\section{Cyclic polymorphisms and reductions from linear equations
modulo~\texorpdfstring{\(p\)}{p}}\label{subsec:cyclic-obstruction}

To prove Theorem~\ref{main:temporal}\ref{item:main:temporal:reverse},
we must rule out Datalog pp-sampling reductions from \(\CSP(\Ztemplate)\)
to tractable temporal CSPs. Since \(\CSP(\struct Z_2)\) gadget-reduces
to \(\CSP(\Ztemplate)\), it suffices to rule out such reductions from
\(\CSP(\struct Z_2)\). We prove an obstruction for equations modulo
any prime \(p\). The case \(p=2\) gives the temporal result.
For Theorem~\ref{main:three-colouring} we choose \(p\) larger than
the size of the core of \(\struct A\).

Let \(\struct Z_p\) have domain \(\mathbb Z_p\) and the ternary
relations \(a_1x_1+a_2x_2+a_3x_3=b\), where
\(a_i\in\{1,-1\}\) and \(b\in\mathbb Z_p\), with duplicates
identified. For \(p=2\) these are \(E_0\) and \(E_1\) from
Section~\ref{sec:intro}. The relations express addition and all
constants, and hence any fixed affine equation by introducing
variables for partial sums.

\begin{theorem}\label{thm:cyclic-affine-obstruction}
Suppose that \(\struct A\) has a cyclic polymorphism of prime arity \(p\).
\begin{resultitems}
\item\label{item:cyclic:promise}
For every finite nonempty \(E\subseteq A\), there is no
consistency reduction from \(\CSP(\struct Z_p)\) to
\(\PCSP(\struct A|_E,\struct A)\).
\item\label{item:cyclic:sampling}
The structure \(\struct A\) does not Datalog pp-sample \(\struct Z_p\).
\end{resultitems}
\end{theorem}

Every polymorphism of \(\struct Z_p\) is linear because it preserves
addition, and its coefficients sum to \(1\) because it preserves
the constant \(1\). Cyclicity in arity \(p\) would make all
coefficients equal to some \(a\), forcing \(pa=1\) in \(\mathbb Z_p\).
For a prime \(q\ne p\), averaging \(p\) arguments by
\(p^{-1}(x_1+\cdots+x_p)\) gives a cyclic polymorphism of
\(\struct Z_q\). The theorem therefore rules out a consistency
reduction from \(\CSP(\struct Z_p)\) to \(\CSP(\struct Z_q)\).

Dalmau and Opr\v{s}al~\cite[Prop.~4.9]{DO24} proved this case by
showing that, for fixed sets \(V\subseteq U\) of variables,
all surviving partial solutions on \(V\) have equally many surviving
extensions to \(U\). For arbitrary cyclic polymorphisms, we use
Tseitin vertex equations~\cite[Sect.~4]{BG17} to index partial
solutions on each \(U\) by the same space of graph circulations.
Changing the reference solution translates these indices. Iterating
a cyclic polymorphism gives an operation that is invariant under all
such translations and hence yields maps that agree on overlaps.

\begin{lemma}\label{lem:flow-cosets}
For every prime \(p\) and \(k\ge1\) there are a finite no-instance
\(\struct X\) of \(\CSP(\struct Z_p)\), a subspace
\(H\le\mathbb Z_p^X\), and a nonempty set \(A_U\) of partial solutions
for each nonempty \(U\subseteq X\) of size at most \(k\), with the
following properties.
\begin{resultitems}
\item\label{item:flow-cosets:coset}
For every \(a_U\in A_U\), we have
\(A_U=a_U+H|_U=\{a_U+h|_U:h\in H\}\).
\item\label{item:flow-cosets:restriction}
For every nonempty \(V\subseteq U\), the restriction \(a\mapsto a|_V\)
maps \(A_U\) onto \(A_V\).
\end{resultitems}
\end{lemma}

\begin{proof}
Let \(G \coloneqq (V_G,E_G)\) be a connected \(3\)-regular graph such that
deleting at most \(k\) edges leaves a component with more than
\(|V_G|/2\) vertices (Appendix~\ref{app:flow-cosets}). Orient its
edges and denote the resulting set by \(\oreg\). For
\(z\in\mathbb Z_p^{\oreg}\), define the net inflow at \(w \in V_G\) by
\[(\partial z)(w)\coloneqq
\sum\nolimits_{(u,w)\in\oreg}z(u,w)-\sum\nolimits_{(w,v)\in\oreg}z(w,v).\]

Choose \(b\in\mathbb Z_p^{V_G}\) with
\(\sum_{w\in V_G}b(w)=1\).
The system \(\partial z=b\) is a \(\struct Z_p\)-instance on the
edge set \(X \coloneqq \oreg\), since each vertex has degree three. Summing its
equations gives \(0=1\), as each edge occurs once with each sign.
Let \(H \coloneqq \ker\partial\), i.e., all vertices have net inflow $0$.
%
%.% (the space of circulations).

To obtain partial solutions, allow one vertex \(v\) to violate its
equation by one unit. The modified system is
\(\partial z=b-e_v\), where \(e_v\) is the unit
vector at \(v\). Fix a spanning tree rooted at \(v\) and set \(z_v\)
to zero off the tree. Work from the leaves towards \(v\). Each
equation at \(w\ne v\) determines the flow on the edge to its parent.
The net inflows \(\partial z_v\) and prescribed values \(b-e_v\)
both sum to zero and agree at every \(w\ne v\), so they agree at \(v\). Since \(H=\ker\partial\), the solution set is \(z_v+H\).

For \(U\subseteq E_G\) with \(|U|\le k\), let \(C_U\) be the
component of \(G\setminus U\) with more than \(|V_G|/2\) vertices.
Choose \(v\in C_U\) and put \(A_U\coloneqq z_v|_U+H|_U\).
The equations involving only edges in \(U\) are precisely those at
vertices isolated in \(G\setminus U\). Since \(|C_U|\ge 2\), each
such vertex is distinct from \(v\). Thus every assignment in \(A_U\)
satisfies these equations, as \(\partial(z_v+h)=b-e_v\)
for every \(h\in H\).

The coset \(A_U\) is independent of the choice of \(v\in C_U\).
For \(w\in C_U\), choose a path from \(v\) to \(w\) in \(C_U\).
Set \(q\) to \(1\) on edges traversed in their orientation,
to \(-1\) on edges traversed against it, and to zero elsewhere.
Then \(\partial q=e_w-e_v\), so \(z_v-q\)
solves the system with prescribed inflows \(b-e_w\).
Since the path avoids \(U\), this solution agrees with \(z_v\)
on \(U\) and hence gives the same coset.
If \(V\subseteq U\), restoring the edges in \(U\setminus V\) keeps \(C_U\)
connected. Since \(C_U\) contains more than half the vertices, \(C_U\subseteq C_V\).
We may therefore use the same defect \(v\in C_U\) for both sets. Restricting
\(z_v|_U+h|_U\) to \(V\) gives \(z_v|_V+h|_V\),
and as \(h\) ranges over \(H\) these restrictions exhaust \(A_V\).
This proves \ref{item:flow-cosets:restriction}.
\end{proof}
\begin{proof}[Proof of Theorem~\ref{thm:cyclic-affine-obstruction}]
\emph{\ref{item:cyclic:promise}.}
Fix \(E\) and \(k\), and take \(\struct X,H,A_U\) from
Lemma~\ref{lem:flow-cosets}. We show that
\(\struct Y_k(\struct X)\to\struct A\) although
\(\struct X\not\to\struct Z_p\).
Put \(A_\varnothing\coloneqq\{\varnothing\}\). Let \(S_U\) be the
assignments on \(U\) that survive \(k\)-consistency for $|U|\leq k$. Then
\(A_U\subseteq S_U\) for every \(U\). Indeed, the sets \(A_U\)
are closed under restriction, and every member of \(A_V\), $V\subseteq U$, extends
to a member of \(A_U\).

By Section~\ref{subsec:consistency-algebra}, to show
\(\struct Y_k(\struct X)\to\struct A\) it suffices to construct homomorphisms
\(f_U\colon\allowbreak(\struct A|_E)^{S_U}\to\struct A\) that agree under
restriction. We use only the coordinates in \(A_U\). Choosing \(a_U\in A_U\)
indexes these coordinates, with repetitions, by \(h\mapsto a_U+h|_U\)
for \(h\in H\). Changing \(a_U\) translates the indices, so we need a
polymorphism invariant under all translations of \(H\).
 
Choose a basis identifying \(H\) with \(\mathbb Z_p^d\), where \(d\coloneqq\dim_{\mathbb Z_p} H\).
From a \(p\)-ary cyclic polymorphism \(c\),
we inductively construct a polymorphism \(t_d\colon\struct A^H\to\struct A\)
invariant under translations of \(H\), meaning that
\(t_d((x_{h+g})_{h\in H})=t_d(\bar x)\)
for every \(g\in H\) and \(\bar x=(x_h)_{h\in H}\in A^H\).
Set \(t_0 \coloneqq \mathrm{id}\). For \(d\ge1\), group \(\bar x\) into
rows indexed by \(j\in\mathbb Z_p\), writing
\(\bar x_j \coloneqq (x_{(j,u)})_{u\in\mathbb Z_p^{d-1}}\), and put
\(
  t_d(\bar x) \coloneqq c\bigl(t_{d-1}(\bar x_0),\ldots,t_{d-1}(\bar x_{p-1})\bigr).
\)
Translation by \((a,b) \in \mathbb Z_p \times  \mathbb Z_p^{d-1} \)   sends \((j,u)\) to \((j+a,u+b)\).
Within each row, shifting \(u\) by \(b\) preserves the row value
by translation-invariance of \(t_{d-1}\). Shifting \(j\) by \(a\)
then rotates the \(p\) row values, so cyclicity of \(c\) preserves
the final value.

Choose \(a_U\in A_U\). For \(y\colon S_U\to E\), define
$ 
  f_U(y) \coloneqq t_d\bigl((y(a_U+h|_U))_{h\in H}\bigr).
$
This is a minor of \(t_d\) restricted to \(E\), hence a
homomorphism \((\struct A|_E)^{S_U}\to\struct A\).
Replacing \(a_U\) by \(a_U+h_0|_U\) translates the indices by
\(h_0\), so \(f_U\) is independent of this choice.

For \(V\subseteq U\), let \(\rho\colon S_U\to S_V\) be restriction.
By Lemma~\ref{lem:flow-cosets}\ref{item:flow-cosets:restriction},
we may take \(a_V=a_U|_V\). Then
\(\rho(a_U+h|_U)=a_V+h|_V\) for every \(h\in H\), so
\(f_U(y\circ\rho)=f_V(y)\) for every \(y\colon S_V\to E\).
Thus the maps \(f_U\) agree under restriction and induce
\(\struct Y_k(\struct X)\to\struct A\). Since \(\struct X\not\to\struct Z_p\),
soundness fails at width \(k\).

\emph{\ref{item:cyclic:sampling}.}
Since \(\struct Z_p\) is finite, a Datalog pp-sampling of
\(\struct Z_p\) by \(\struct A\) would give a
consistency reduction to \(\PCSP(\struct A|_E,\struct A)\) for
some finite nonempty \(E\subseteq A\)
(Proposition~\ref{prop:finite-consistency-fixed}\ref{item:fixed:promise}).
Part~\ref{item:cyclic:promise} excludes this reduction.
\end{proof}

\subsection{Tractable temporal CSPs do not sample Zhuk's structure}\label{subsec:reverse-temporal}
\begin{proof}[Proof of Theorem~\ref{main:temporal}\ref{item:main:temporal:reverse}]
Restricting the ternary parity relations of \(\Ztemplate\) to \(U\)
gives a gadget reduction from \(\CSP(\struct Z_2)\) to \(\CSP(\Ztemplate)\).
If \(\CSP(\Ztemplate)\) reduced by Datalog pp-sampling to a tractable
temporal CSP, Theorem~\ref{thm:temporal-cover}\ref{item:cover:one} and
Proposition~\ref{prop:sampling-transitivity} would therefore give a Datalog
pp-sampling reduction from \(\CSP(\struct Z_2)\) to \(\CSP(\Dmx)\).
This contradicts Theorem~\ref{thm:cyclic-affine-obstruction}\ref{item:cyclic:sampling}
at \(p=2\), since \(\mx\) is commutative~\cite[Lem.~4.2]{BR}.
\end{proof}

\subsection{Reductions from 3-colouring to finite-domain CSPs}
\label{subsec:finite-three-colouring}

A finite structure \(\struct A\) admits a WNU polymorphism if and only if it
does not pp-construct \(\struct K_3\)~\cite{BOP,MM08}. In this case
\(\struct A\) has a cyclic polymorphism of every prime arity greater than
the size of its core, by the cyclic term theorem~\cite[Thm.~4.1]{BK12}.
Applying Theorem~\ref{thm:cyclic-affine-obstruction} at each such prime
gives the following corollary (proved in Appendix~\ref{app:finite-cyclic}).
For the last assertion, observe that each \(\struct Z_p\) has the
\((p+1)\)-ary sum as a WNU polymorphism and that Gaussian
elimination solves its CSP.

\begin{corollary}\label{cor:finite-consistency-universality}
\leavevmode
\begin{resultitems}
\item\label{item:finite-univ:prime}
Let \(\struct A\) be a finite structure with a core of size \(m\).
If \(\struct A\) does not pp-construct \(\struct K_3\), then for
every prime \(p>m\) there is no consistency reduction
from \(\CSP(\struct Z_p)\) to \(\CSP(\struct A)\).
\item\label{item:finite-univ:wnu}
No finite structure with a WNU polymorphism Datalog pp-samples
every \(\struct Z_p\). In particular, none Datalog pp-samples all
finite structures with a WNU polymorphism, or all finite structures
with polynomial-time solvable CSPs.
\end{resultitems}
\end{corollary}
\phantomsection\label{proof:three-colouring}
\begin{proof}[Proof of Theorem~\ref{main:three-colouring}]
\emph{\ref{item:three-colouring:construction}\(\Rightarrow\)\ref{item:three-colouring:gadget}.}
A pp-construction of \(\struct K_3\) gives a gadget reduction from
\(3\)-colouring to \(\CSP(\struct A)\)
(Section~\ref{subsec:pp-background}).

\emph{\ref{item:three-colouring:gadget}\(\Rightarrow\)\ref{item:three-colouring:consistency}.}
Between finite-domain CSPs, every gadget reduction gives a
consistency reduction~\cite[Thm.~3.9 and Cor.~3.13]{DO24}.

\emph{\ref{item:three-colouring:consistency}\(\Rightarrow\)\ref{item:three-colouring:construction}.}
Suppose that \(3\)-colouring has a consistency reduction
to \(\CSP(\struct A)\). Choose a prime \(p\) larger than the size
of the core of \(\struct A\). Since \(\struct K_3\) pp-constructs
every finite structure~\cite[Cor.~6.4.4]{Bodirsky-book},
\(\CSP(\struct Z_p)\) gadget-reduces to \(3\)-colouring.
Composing with
the assumed reduction would give a consistency reduction from
\(\CSP(\struct Z_p)\) to \(\CSP(\struct A)\). By
Corollary~\ref{cor:finite-consistency-universality}\ref{item:finite-univ:prime}
this is possible only if \(\struct A\) pp-constructs \(\struct K_3\).
\end{proof}

\section{Fixed-point reductions and universal pp-samplers}
\label{sec:horn}\label{subsec:logic-background}

Fixed-point logic (FP) extends first-order logic by simultaneous
inflationary fixed points. Given fresh relation symbols
\(\bar R \coloneqq (R_1,\ldots,R_m)\) and formulas \(\varphi_i(\bar x_i,\bar R)\),
set \(R_i^0 \coloneqq \varnothing\) and update all relations simultaneously by
\(R_i^{s+1} \coloneqq R_i^s\cup\{\bar a:\varphi_i(\bar a,\bar R^s)\}\).
On finite structures the relations stabilize and can then serve as
predicates in FP formulas. The Datalog closure of
Section~\ref{subsec:full-powers} is one example. On a structure
\(\struct X\) of size \(n\), \(\mathrm{FP}^{*}\) adds the ordered
number sort \((\{0,\ldots,n\};<)\). FPC further allows
counting~\cite{EF99,Gro17}.

An \emph{\(\mathrm{FP}^{*}\) transducer} \(T\) uses fixed
\(\mathrm{FP}^{*}\) formulas on fixed-length tuples from \(X\) and
its number sort to define an output structure \(T(\struct X)\) and
its ordered number sort \(\{0,\ldots,|T(\struct X)|\}\). It gives an
\emph{\(\mathrm{FP}^{*}\)-reduction} from \(\mathcal P\) to
\(\mathcal Q\) if \(\struct X\in\mathcal P\iff T(\struct X)\in\mathcal Q\)
for every \(\struct X\). FPC transducers and reductions use FPC formulas.

In an efficient Datalog pp-sampling, the rules and gadgets may
depend on the order \(n\). The following theorem shows that a single
\(\mathrm{FP}^{*}\) transducer can apply the order-\(|X|\) rules
and gadgets to each nonempty instance \(\struct X\).

\begin{theorem}\label{thm:fpstar-reduction}
Suppose that \(\struct A\) efficiently Datalog pp-samples \(\struct B\).
\begin{resultitems}
\item\label{item:logic:transducer}
There is an \(\mathrm{FP}^{*}\)-reduction from \(\CSP(\struct B)\)
to \(\CSP(\struct A)\).
\item\label{item:logic:transfer}
For each \(L\in\{\mathrm{FP}^{*},\mathrm{FPC}\}\), if
\(\CSP(\struct A)\) is definable in \(L\), then so is
\(\CSP(\struct B)\).
\end{resultitems}
\end{theorem}
\begin{proof}[Proof sketch]
For nonempty \(\struct X\), set \(n\coloneqq |X|\). The order-\(n\) program and gadgets are computable in
polynomial time from \(n\) alone. By Immerman--Vardi~\cite{Imm86,Var82}, FP
defines their descriptions on tuples of the ordered number sort. One fixed point
%indexed by predicate and argument tuple 
runs the program on \(\struct X\) and
determines which gadget constraints to impose. In the output instance
\(\struct Y\) of \(\CSP(\struct A)\), reserve witnesses for every
possible tuple, leaving unused witnesses isolated. Thus we can compute \(|Y|\) in polynomial time from \(n\) alone. The first \(|Y|+1\) tuples in lexicographic
order in a fixed power of the number sort represent the number sort
of \(\struct Y\). Each vertex of \(\struct Y\) has a unique tuple
representation, so FPC can count vertices by counting their representing
tuples~\cite[Lem.~2.4 and Thm.~2.7]{GrOt93}. See Appendix~\ref{app:fpstar-reduction}.
\end{proof}

Finally, we show that the CSPs reducible to \(3\)-colouring
by efficient basic pp-sampling are precisely those in
\(\mathrm{NP}\). 
% The classical NP-completeness proof for \(3\)-colouring by
% quantifier-free projections uses numerical predicates such as
% successor~\cite[Prop.~4.7 and footnote~2]{Imm24}
% (see also Dahlhaus~\cite{Dah84} for the setting without these predicates).
% Here the input is unordered, and the gadgets depend only on the size bound \(n\).

\begin{theorem}\label{thm:triangle-np}
For every finite-signature structure \(\struct B\), \(\struct K_3\)
efficiently pp-samples \(\struct B\) in the basic
sense if and only if \(\CSP(\struct B)\) belongs to \(\mathrm{NP}\).
\end{theorem}

\begin{proof}[Proof sketch]
Suppose \(\CSP(\struct B)\in\mathrm{NP}\). At order \(n\),
take the disjoint union of all satisfiable instances on \([n]\)
in which \(\mathrm{Eq}\) is equality. Every satisfiable instance
on at most \(n\) variables maps into this union, and choosing
a solution for each instance gives a homomorphism to \(\struct B\).

Each vertex of the union is a pair \((\struct X,i)\) consisting
of such an instance and a vertex \(i\in[n]\) of that instance.
We represent \(\struct X\) by a \(0\)-\(1\) tuple indicating
which constraints occur in it and \(i\) by the \(i\)-th unit
vector. Membership in each relation is in \(\mathrm{NP}\), since
it suffices to check that the vertices specify a common
satisfiable instance containing the given constraint.
By Cook--Levin~\cite{Cook71,Lev73}, this gives polynomial-size
pp-definitions over the \(3\)-SAT template, which \(\struct K_3\)
pp-constructs (Appendix~\ref{app:triangle-np}).

Conversely, efficient basic pp-sampling by \(\struct K_3\)
gives a polynomial-time reduction to \(3\)-colouring, so
\(\CSP(\struct B)\in\mathrm{NP}\).
\end{proof}

\section{A possible route towards the Bodirsky--Pinsker conjecture}
Let \(\struct B\) be a finite-signature first-order reduct of a countable
finitely bounded homogeneous structure. By Theorem~\ref{thm:triangle-np},
\(\struct K_3\) efficiently pp-samples every such \(\struct B\) in the
basic sense.

\medskip\noindent\textbf{Open Question.}\enspace
\emph{If \(\struct B\) does not pp-construct \(\struct K_3\),
does some finite structure \(\struct A\) with a WNU polymorphism
efficiently Datalog pp-sample \(\struct B\)?}
\medskip 

The reverse implication holds even without efficiency. Otherwise
\(\struct A\) would Datalog pp-sample \(\struct K_3\) by transitivity.
Proposition~\ref{prop:finite-consistency-fixed}\ref{item:fixed:finite}
and Theorem~\ref{main:three-colouring} would then force \(\struct A\)
to pp-construct \(\struct K_3\), contradicting its WNU polymorphism.

A positive answer would prove the Bodirsky--Pinsker conjecture
by the finite-domain dichotomy~\cite{Bul17,Zhu20}. Efficient level
pp-sampling already suffices for tractable temporal templates
(Theorem~\ref{main:temporal}\ref{item:main:temporal:finite}) and
when the orbit reduction~\cite[Thm.~3.1]{BM18} yields a template
with a WNU polymorphism. If \(\struct B\) does not pp-construct \(\struct K_3\) and
\(\CSP(\struct B)\) is known to be tractable, can we always
avoid Datalog preprocessing?

\section*{Use of generative AI}
The authors used GPT Codex (OpenAI) and Claude Opus
(Anthropic) to assist with drafting and revising mathematical exposition and proofs, preparing figures, and editing \LaTeX{}.
\phantomsection\label{last:main}
\clearpage
\IfFileExists{LICS/references.bib}{\bibliography{LICS/references}}{\bibliography{references}}
\clearpage
\appendix
\section*{Appendix}
\input{appendix}
\end{document}

%% file: appendix.tex
Appendix~\ref{app:flow-cosets} constructs the cubic graphs used
in the cyclic obstruction.
Appendix~\ref{app:comp} proves transitivity
(Proposition~\ref{prop:sampling-transitivity}) and relates
pp-sampling to minion homomorphisms
(Appendix~\ref{app:basic-local-minion}) and consistency reductions
(Appendices~\ref{app:consistency-preprocessing}
and~\ref{app:finite-cyclic}). It also contains the proofs concerning
\(3\)-colouring, Horn-SAT and fixed-point reductions
(Appendices~\ref{app:triangle-np}, \ref{app:horn-datalog}
and~\ref{app:fpstar-reduction}).

Appendix~\ref{app:temporal} gives the temporal gadgets and proves
Theorem~\ref{thm:temporal-cover}.
Appendix~\ref{app:span-programs} derives monotone span programs
from level pp-samplings, and Appendix~\ref{app:affine-width}
illustrates the lower and upper bounds on affine consistency width.

\section{Cubic graphs for the circulation construction}\label{app:flow-cosets}
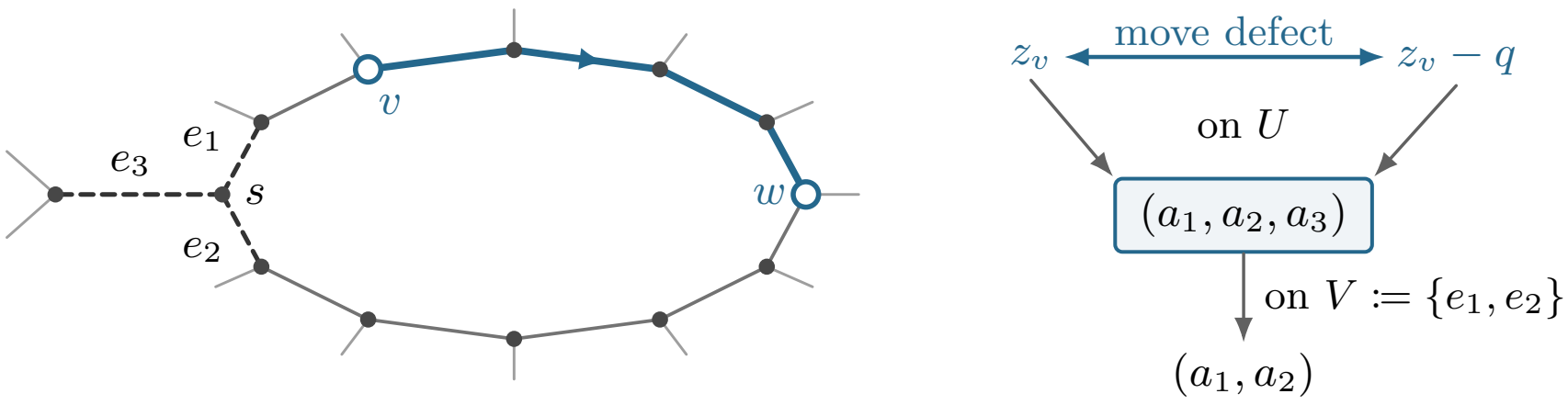
\begin{figure}[H]
\centering
\begin{tikzpicture}[sampling figure,line cap=round,line join=round,
    flow edge/.style={draw=black!55,line width=.7pt},
    observed edge/.style={draw=black!80,line width=.95pt,
      dash pattern=on 2.6pt off 1.8pt}]
  % One of the thirteen replacement cycles for k=3; each vertex has one
  % further edge to a different cycle. Three observed edges meet at s.
  \foreach \i in {0,...,11}{
    \coordinate (c\i) at ({2.10*cos(30*\i)},{1.04*sin(30*\i)});
    \ifnum\i=6\relax\else
      \draw[black!38,line width=.55pt] (c\i) --
        ({2.48*cos(30*\i)},{1.33*sin(30*\i)});
    \fi
  }
  \draw[flow edge] (c7)--(c8)--(c9)--(c10)--(c11)--(c0)--
    (c1)--(c2)--(c3)--(c4)--(c5);
  \coordinate (outside) at (-3.30,0);
  \draw[black!38,line width=.55pt]
    (-3.65,.31)--(outside)--(-3.65,-.31);
  \draw[observed edge] (c6)--(c5) (c6)--(c7) (c6)--(outside);
  \draw[sampleBlue,line width=1.45pt] (c4)--(c3)--(c2)--(c1)--(c0);
  \path (c3)--coordinate[pos=.62] (flowtip) (c2);
  \draw[sampleBlue,line width=1.2pt,-{Latex[length=1.8mm,width=1.6mm]}]
    (c3)--(flowtip);
  \foreach \i in {0,...,11}
    \fill[black!72] (c\i) circle[radius=1.65pt];
  \fill[black!72] (outside) circle[radius=1.65pt];
  \foreach \i in {0,4}
    \draw[draw=sampleBlue,fill=white,line width=1.05pt]
      (c\i) circle[radius=2.6pt];
  \node[anchor=west,inner sep=0pt] at (-1.95,0) {\(s\)};
  \node[sampleBlue,inner sep=0pt] at (-.89,.65) {\(v\)};
  \node[sampleBlue,inner sep=0pt] at (1.84,0) {\(w\)};
  \node[inner sep=0pt] at (-2.24,.40) {\(e_1\)};
  \node[inner sep=0pt] at (-2.24,-.40) {\(e_2\)};
  \node[inner sep=0pt] at (-2.76,.22) {\(e_3\)};

  \begin{scope}[shift={(5.25,0)}]
    \node[inner sep=2pt,sampleBlue] (zv) at (-1.53,.99)
        {\(z_v\)};
    \node[inner sep=2pt,sampleBlue] (zw) at (1.53,.99)
        {\(z_v-q\)};
    \draw[<->,sampleBlue,line width=.85pt] (zv.east)--
      node[above=2pt,font=\footnotesize,inner sep=0pt] {move defect}
      (zw.west);
    \node[draw=sampleBlue,fill=sampleBlue!7,line width=.75pt,
      rounded corners=1.5pt,inner xsep=5pt,inner ysep=3pt] (common)
      at (0,-.15) {\((a_1,a_2,a_3)\)};
    \draw[->,black!62] (zv.south)--(common.north west);
    \draw[->,black!62] (zw.south)--(common.north east);
    \node[font=\footnotesize,inner sep=0pt] at (0,.51) {on \(U\)};
    \node[inner sep=1.8pt] (smaller) at (0,-1.30) {\((a_1,a_2)\)};
    \draw[->,black!62] (common.south)--(smaller.north);
    \node[anchor=west,font=\footnotesize,inner sep=0pt]
      at (.14,-.75) {on \(V \coloneqq \{e_1,e_2\}\)};
  \end{scope}
\end{tikzpicture}
\caption{Moving the defect on one of the \(12\)-cycles for \(k=3\).
The three dashed edges \(U\coloneqq\{e_1,e_2,e_3\}\) isolate \(s\) when
deleted. Subtracting the unit flow \(q\) along the blue path
moves the defect from \(v\) to \(w\) without changing any of the
three edge values. Restoring \(e_3\) reconnects \(s\) and leaves the common restriction
\((a_1,a_2)\) on \(V\coloneqq\{e_1,e_2\}\).}
\label{fig:flow-defect}
\end{figure}

In Lemma~\ref{lem:flow-cosets} we satisfy all the vertex equations
except one. If we fix the values on at most \(k\) edges \(U\), we
can still move the defect along any path avoiding \(U\)
(Figure~\ref{fig:flow-defect}). We want a connected cubic graph \(G\)
in which \(G\setminus U\) always has a component \(C_U\) containing
more than half the vertices. This component is unique, and restoring
edges gives \(C_U\subseteq C_V\) for \(V\subseteq U\). We can then use
the same defect vertex for \(U\) and \(V\). Degree three makes the
vertex equations ternary.

\begin{figure}[htbp]
\centering
\begin{tikzpicture}[sampling figure,line cap=round,line join=round,
    original edge/.style={draw=black!53,line width=.58pt},
    replacement cycle/.style={draw=sampleBlue,line width=.90pt,
      fill=sampleBlue!5}]
  % The centres form the same regular nonagon in both panels.
  \coordinate (right-origin) at (7.70,0);
  \foreach \i in {0,...,8}{
    \pgfmathsetmacro{\radialangle}{90+40*\i}
    \coordinate (old-\i) at (\radialangle:2.86);
    \path (right-origin) ++(\radialangle:2.86) coordinate (centre-\i);
    % Corner d at i represents (i,i+d), with vertex indices modulo 9.
    % Reflection in the radial line at i interchanges d and 9-d.
    \foreach \d in {1,...,8}
      \path (centre-\i) ++({\radialangle+45*(\d-.5)}:.31)
        coordinate (corner-\i-\d);
  }
  % Steps 1 through 4 traverse every unordered pair exactly once.
  \foreach \i in {0,...,8}
    \foreach \d in {1,...,4}{
      \pgfmathtruncatemacro{\j}{mod(\i+\d,9)}
      \pgfmathtruncatemacro{\backstep}{9-\d}
      \draw[original edge] (old-\i)--(old-\j);
      \draw[original edge] (corner-\i-\d)--(corner-\j-\backstep);
    }
  \foreach \i in {0,...,8}{
    \fill[sampleBlue!75!black] (old-\i) circle[radius=2.30pt];
    \path[replacement cycle] (corner-\i-1)
      \foreach \d in {2,...,8}{--(corner-\i-\d)} --cycle;
    \foreach \d in {1,...,8}
      \fill[sampleBlue!75!black] (corner-\i-\d) circle[radius=1.33pt];
  }
  \draw[->,black!70,line width=.8pt] (3.20,0)--(4.18,0);
  \node[inner sep=0pt] at (0,-3.32) {\(\struct K_9\)};
  \node[inner sep=0pt] at (7.70,-3.32) {\(\struct G\)};
\end{tikzpicture}
\caption{For \(k=2\), each vertex of \(\struct K_9\) becomes a blue \(8\)-cycle
with one edge to each other cycle.}
\label{fig:flow-cubic-k2}
\end{figure}
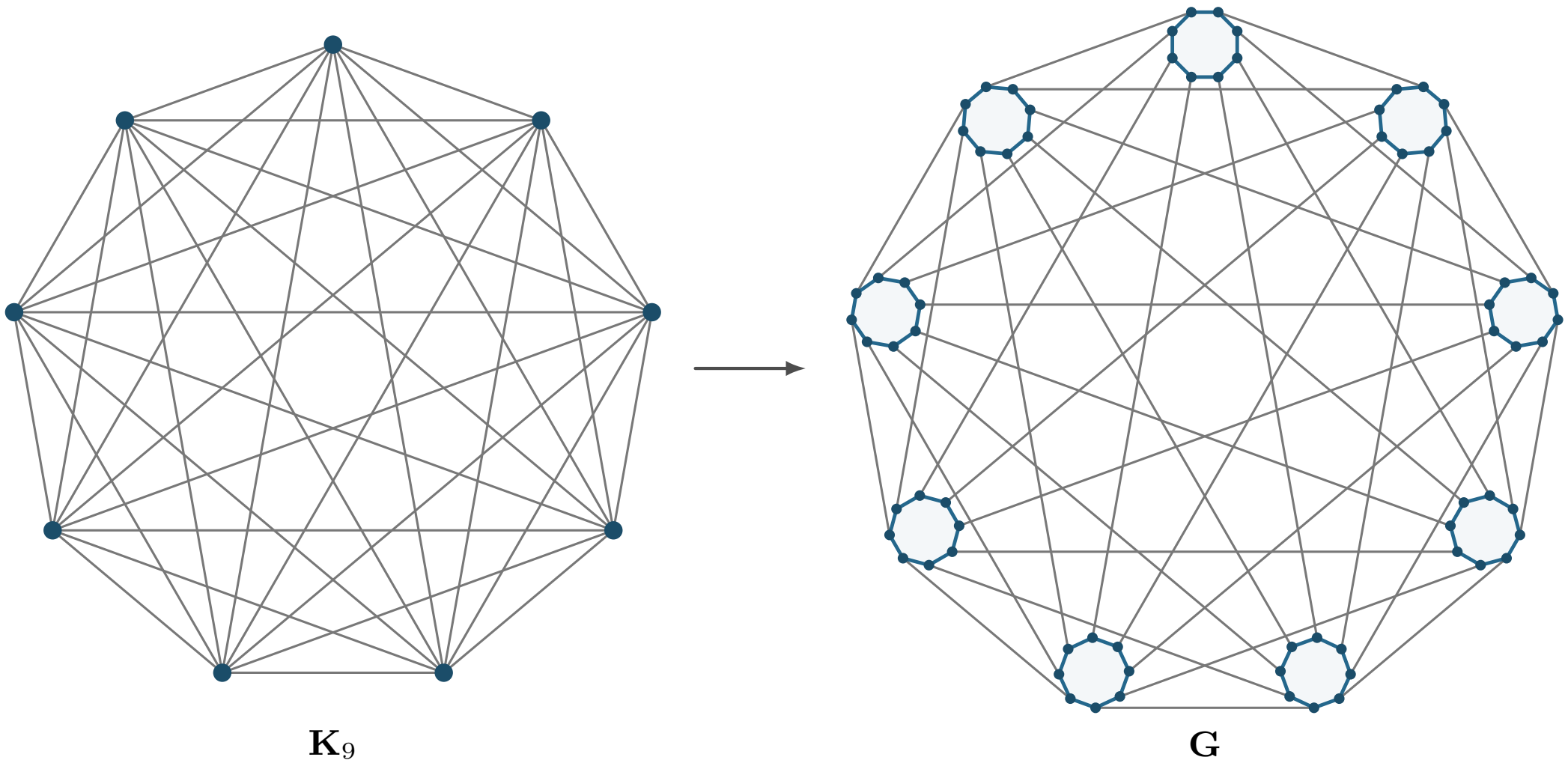

Start with \(\struct K_{4k+1}\). Replace each vertex \(x\) by a cycle
whose \(4k\) vertices are the pairs \((x,y)\) with \(y\ne x\), in any
cyclic order. For each original edge \(\{x,y\}\), join \((x,y)\) to
\((y,x)\). The graph is connected, and every vertex has two neighbours
on its own cycle and one on another cycle (Figure~\ref{fig:flow-cubic-k2}).

Let \(s\) be the number of cycles that lose no internal edge.
Since at most \(k\) edges are deleted, \(s\ge3k+1\).
In the subgraph induced by these cycles, contracting each cycle
gives a complete graph on \(s\) vertices with at most \(k\)
edges missing. Every nontrivial cut of the complete graph contains
at least \(s-1>k\) edges, so the intact cycles lie in one component.
They contain at least \((3k+1)/(4k+1)>3/4\) of all vertices.

For earlier uses of Tseitin instances to obstruct local consistency,
see~\cite[Sect.~4]{BG17} and~\cite[extended version, Lemmas~4.7--4.8]{LP25}.

\section{Composition and fixed-width reasoning}\label{app:comp}
Suppose we reduce \(\CSP(\struct C)\) to \(\CSP(\struct B)\) and then
to \(\CSP(\struct A)\). How large an order do we need for the second
sampling? For level and Datalog pp-sampling, how do we keep the width
independent of this order?

\begin{proof}[Proof of Proposition~\ref{prop:sampling-transitivity}]
\emph{Basic pp-sampling.}
Use the pp-power \(\Sigma_n(\struct B)\) for the first reduction.
For an instance on \(n\) variables, let \(N\ge1\) bound the total
number of coordinates in the variable gadgets and witnesses for
all possible constraints. Use \(\Delta_N(\struct A)\) for the second reduction.
In the formulas of \(\Sigma_n\), replace each variable, including each
witness, by a tuple of coordinates for \(\Delta_N\). Substitute the
formula of \(\Delta_N\) for each relational atom with fresh witnesses,
and interpret equality coordinatewise.

For \(F\subseteq C\) with \(|F|\le n\), the encoder for \(\struct C|_F\)
and the witnesses for its constraints use at most \(N\) elements of \(B\).
A single encoder for this set into \(\Delta_N(\struct A)\) preserves
all the instantiated atoms of \(\Sigma_n\). To decode, apply
\(\Delta_N(\struct A)\to\struct B\) to each inner tuple. This recovers
tuples over \(B\) satisfying the formulas of \(\Sigma_n\), so we can apply the
decoder \(\Sigma_n(\struct B)\to\struct C\).
For efficient samplings we can compute \(N\) and list the substituted
formulas in polynomial time, since the original signature is fixed.
Fixed descriptions give a fixed composite.

\emph{Datalog and level pp-sampling.}
With Datalog we can compute which variables the first gadget identifies
(Theorem~\ref{thm:consistency-transitivity}). At a fixed level we can
instead pass the equalities themselves to the second gadget
(Theorem~\ref{thm:tuple-transitivity}). The proofs in
Appendices~\ref{app:consistency-preprocessing} and~\ref{app:level-composition}
give the width and efficiency bounds.
\end{proof}

\subsection{Basic pp-sampling and local minion homomorphisms}\label{app:basic-local-minion}
\begin{proof}[Proof of Proposition~\ref{prop:basic-local-minion}]
Fix a finite nonempty \(F\subseteq B\). At order \(|F|\) choose an
encoder \(e\colon\struct B|_F\to\struct C\) and a decoder
\(h\colon\struct C\to\struct B\), where \(\struct C\) is a
\(d\)-dimensional pp-power of \(\struct A\).
As in Section~\ref{subsec:pp-background}, the map
\(f\mapsto h\circ f^{(d)}\circ e^r\) on \(r\)-ary polymorphisms
commutes with minors and takes values in \(\Pol(\struct B|_F,\struct B)\).
For uniform continuity the same finite set \(E\) works in every arity.
Take all entries of the tuples \(e(a)\) for \(a\in F\). The image of
\(f\) only depends on \(f|_{E^r}\).

Conversely, we need \emph{one} pp-power at order \(n\), even though
the minion homomorphism may depend on \(F\). Since the signature is
finite, only finitely many isomorphism types occur among the induced
substructures of \(\struct B\) of size at most \(n\). Choose one copy
of each in \(\struct B\) and let \(F\) be the union of their domains.
Under the hypothesis on \(\struct A\), Mottet's
result~\cite[Prop.~19]{Mot25} applied to the map for this \(F\) gives
a pp-power \(\struct C_n\) of \(\struct A\) with
\(\struct B|_F\to\struct C_n\to\struct B\). Every required encoder
factors through the chosen copy of its isomorphism type, and the same
decoder works for all of them.
\end{proof}

\subsection{Basic pp-sampling by \texorpdfstring{\(\struct K_3\)}{K3}}\label{app:triangle-np}
\begin{proof}[Proof of Theorem~\ref{thm:triangle-np}]
If \(\struct K_3\) efficiently pp-samples \(\struct B\) in the basic sense,
the gadget reduction at order \(n \coloneqq \max(1,|X|)\) sends each instance
\(\struct X\) in polynomial time to an equisatisfiable \(3\)-colouring
instance. Hence \(\CSP(\struct B)\in\mathrm{NP}\).

Conversely, suppose \(\CSP(\struct B)\in\mathrm{NP}\) and fix \(n\ge1\).
Imagine taking a disjoint union of all satisfiable instances
on \([n]\) with equality interpreted by the diagonal. We can
decode each copy using one of its solutions, but there may be
exponentially many copies. We use Cook--Levin to certify that
a tuple represents a vertex of such a copy without enumerating them.

\emph{Certifying a copy.}
Let \(\tau\) be the signature of \(\struct B\). The set
\[
 I_n \coloneqq \{(R,\bar\imath)\mid R\in\tau,
                      \bar\imath\in[n]^{\operatorname{arity}(R)}\}
\]
indexes a Boolean table. A table \(b\in\{0,1\}^{I_n}\) describes
the structure \(\struct M_b\) on \([n]\) in which \(R(\bar\imath)\) holds
exactly when \(b(R,\bar\imath)=1\). Apply the Cook--Levin
construction~\cite{Cook71} to a fixed nondeterministic polynomial-time
machine deciding \(\CSP(\struct B)\) on inputs \((1^n,b)\), leaving the
bits of \(b\) free. In time polynomial in \(n\) we obtain a \(3\)-CNF
formula \(\chi_n(b,w)\) such that
\[
  \exists w\,\chi_n(b,w) \quad\Longleftrightarrow\quad \struct M_b\to\struct B.
\]
The clauses check that \(w\) describes a computation that starts with
the given table, follows the transition rules, and ends in an accepting state.

\emph{Reading a table entry.}
Work first over 3-CNF, represented by the Boolean structure \(\struct S\) with all signed clause
relations of arity at most three. A tuple \((s,b)\) has \(n+|I_n|\)
coordinates. The table \(b\) specifies the instance \(\struct M_b\), and
the selector \(s\in\{0,1\}^n\) specifies a vertex \(i\) of \(\struct M_b\)
by having its sole \(1\) at position \(i\). For \(\mathrm{Eq}\) we simply equate the tuples
coordinatewise. For each \(r\)-ary \(R\ne\mathrm{Eq}\), the gadget
on tuples \((s_1,b_1),\ldots,(s_r,b_r)\) imposes three conditions.
\begin{resultitems}
\item Each selector contains exactly one \(1\), and all tables agree with \(b_1\).
\item There is an assignment to \(w\) satisfying \(\chi_n(b_1,w)\).
\item For every \(\bar\imath=(i_1,\ldots,i_r)\in[n]^r\), if
\(s_1(i_1)=\cdots=s_r(i_r)=1\), then \(b_1(R,\bar\imath)=1\).
\end{resultitems}
For example, if a binary constraint has selectors naming \(2\) and \(3\),
the last condition forces only the entry \(b_1(R,(2,3))\) to be \(1\).

These tests give a pp-formula over \(\struct S\). For each selector use
one disjunction to require at least one \(1\) and pairwise exclusions to
forbid two. Compare the tables by coordinate equalities and existentially
quantify the computation bits \(w\). Each lookup implication is a single
clause. Split any clause longer than three into a chain of ternary clauses
with fresh existential variables. Since \(\tau\) is fixed, both the table
length \(|I_n|\) and the number \(n^r\) of lookup clauses are polynomial
in \(n\). Thus the dimension and defining formulas of the resulting
pp-power \(\struct C_n\) can be written down in polynomial time.

\emph{Encoding a small instance.}
Given a satisfiable instance on at most \(n\) variables, label its
equality classes by distinct elements of \([n]\) and pad the quotient
with isolated vertices. The resulting table \(b\) passes the Cook--Levin
test. Send every variable in the class labelled \(i\) to \((e_i,b)\),
where \(e_i\) selects \(i\). Equated variables receive identical tuples,
and every lookup succeeds. This gives the encoder on each
\(\struct B|_F\) with \(|F|\le n\). Only the proof needs a labelling. The reduction works
on unordered instances.

\emph{Decoding at every size.}
For each accepted \(b\), choose \(h_b\colon\struct M_b\to\struct B\)
and send \((e_i,b)\) to \(h_b(i)\). Each tuple of a relation
\(R\ne\mathrm{Eq}\) lies in a single certified copy, so one \(h_b\)
verifies the whole tuple. Send all remaining elements of \(\struct C_n\) anywhere in \(B\).
Every map preserves the diagonal, so this defines a decoder
\(\struct C_n\to\struct B\). An explicit \(\bot\) is preserved.

Finally, \(\struct K_3\) pp-constructs every finite structure,
in particular \(\struct S\)~\cite[Cor.~6.4.4]{Bodirsky-book}.
Composing this fixed pp-construction with the efficient basic pp-sampling
above gives the required sampling by \(\struct K_3\)
(Proposition~\ref{prop:sampling-transitivity}).
\end{proof}

\subsection{Datalog preprocessing and finite templates}\label{app:consistency-preprocessing}

\begin{proof}[Proof of Proposition~\ref{prop:finite-consistency-fixed}]
\emph{\ref{item:fixed:description} One order suffices.}
Take \(\struct B\) itself as an instance, with the constraint \(b=b\)
for each \(b\in B\). Put \(m\coloneqq |B|\). The identity solves this instance,
so completeness at order \(m\) gives
\(g\colon\mathcal I_m(\struct B)\to\struct C_m\).
Now take any finite yes-instance \(\struct X\) and choose a homomorphism
\(h\colon\struct X\to\struct B\). Both tuple preprocessing and Datalog
transducers preserve homomorphisms, so we obtain the composite
\[
  \mathcal I_m(\struct X)\xrightarrow{\mathcal I_m(h)}
  \mathcal I_m(\struct B)\xrightarrow{g}\struct C_m .
\]
This proves completeness at every order. Soundness for the same
description already holds at every size by~\eqref{eq:all-soundness}.

\emph{\ref{item:fixed:finite} When both templates are finite.}
Dalmau and Opr\v{s}al characterize consistency reducibility by a Datalog
interpretation followed by a finite gadget
replacement~\cite[Thm.~3.12 and Cor.~3.13]{DO24}.
Part~\ref{item:fixed:description} and~\eqref{eq:gadget} turn a Datalog
pp-sampling into such a reduction. Conversely, given an interpretation
\(\mathcal J\) and gadget replacement \(\gamma\) witnessing the reduction,
Lemma~\ref{lem:consistency-pp-power-normalization} below replaces the
output sorts of \(\mathcal J\) by a single tuple domain. It gives a
transducer \(\mathcal I\) and a pp-power \(\struct C\) of \(\struct A\)
such that
\[
  \mathcal I(\struct X)\to\struct C
  \quad\Longleftrightarrow\quad \gamma(\mathcal J(\struct X))\to\struct A
  \quad\Longleftrightarrow\quad \struct X\to\struct B
\]
for nonempty \(\struct X\). For the empty instance without \(\bot\),
use \(\varnothing\to\struct B\) and \(\mathcal I(\struct B)\to\struct C\)
as in part~\ref{item:fixed:description}. An explicit \(\bot\) is preserved.

\emph{\ref{item:fixed:promise} When \(\struct A\) may be infinite.}
One solution on \(\struct B\) will supply the finite set \(E\) for
\(\PCSP(\struct A|_E,\struct A)\) and the map needed for soundness.
Write \(G(\struct X)\) for the gadget at order \(|B|\), keeping
equalities as atoms. Completeness gives \(g\colon G(\struct B)\to\struct A\),
with diagonal equality on \(\struct B\). Choose a finite nonempty
\(E\subseteq A\) containing all values of \(g\), including witnesses.

Choose \(k\) bounding the number of variables of \(\struct X\) in
any one rule, output tuple or output constraint. Compute the lists
\(S_U\) of partial solutions in \(\struct B\) and form
\(\struct Y_k(\struct X)\) from powers of \(\struct A|_E\) as in
Section~\ref{subsec:consistency-algebra}. For \(h\colon\struct X\to\struct B\),
evaluation at \(h|_U\) gives \(\struct Y_k(\struct X)\to\struct A|_E\).
An empty list causes rejection. Otherwise we prove soundness by
constructing \(G(\struct X)\to\struct Y_k(\struct X)\) as in~\cite[App.~B.3]{DO24}.

\emph{Transferring derived atoms.}
Suppose the program derives \(P(\bar x)\) on \(\struct X\), and let
\(U\) be the set of entries of \(\bar x\). For each \(f\in S_U\)
the program derives \(P(f(\bar x))\) on \(\struct B\). Indeed, by
surjectivity of restriction, extend \(f\) to a surviving assignment
on the at most \(k\) variables of the last rule application. This
extension preserves the constraints on its domain, including explicit
equalities. By induction on derivation height, its restriction to
each derived premise preserves that premise. The same rule gives
the image of the head.

\emph{Mapping gadget variables to functions.}
Let \(z\) be a variable of \(G(\struct X)\) and \(U\) the set of
entries from \(X\) indexing it. For \(f\in S_U\), write \(z^f\) for the corresponding
variable of \(G(\struct B)\). A coordinate at \(\bar x\) becomes the
same coordinate at \(f(\bar x)\). A witness becomes the witness in
the same position of the image constraint, which exists by the preceding
argument. Map \(z\) to the class in \(\struct Y_k(\struct X)\) of the function
\[
   y_z\colon S_U\to E,\qquad f\longmapsto g(z^f).
\]
For a gadget atom, let \(V\) consist of all entries from \(X\) in
the constraint generating it. We can represent every argument \(z\) in the
\emph{same} power \((\struct A|_E)^{S_V}\) by
\(y_z\circ\rho_{V,U}\). At each \(f\in S_V\) the resulting values
satisfy the atom because \(g\) satisfies its image in \(G(\struct B)\).
This also identifies equated variables and rules out an occurrence
of \(\bot\). Thus any solution \(\struct Y_k(\struct X)\to\struct A\) gives
\(G(\struct X)\to\struct A\), and soundness at order \(m\) gives
\(\struct X\to\struct B\).
\end{proof}

\emph{Representing several sorts on a single tuple domain.}
In a Dalmau--Opr\v{s}al interpretation an output element is a pair
\((t,\bar x)\), where \(t\) is a sort and \(\bar x\) belongs to a
Datalog-definable set \(D_t\subseteq X^{a_t}\). The tuple may be
empty~\cite[Defs.~2.1 and~3.1]{DO24}. To test a relation, the program
reads the concatenation of its argument tuples in the prescribed sorts.

For example, suppose two unary sorts both contain \(x\) and our
transducer uses \(X^2\). The tuple \((x,y)\) represents two different
elements, one in each sort. We give each sort separate coordinates
at \((x,y)\). Within each sort these coordinates must
agree for all choices of the unused entry \(y\).

\begin{lemma}\label{lem:consistency-pp-power-normalization}
Let \(\mathcal J\) be a Dalmau--Opr\v{s}al Datalog interpretation with
single-sorted input and finitely many output sorts, and let \(\gamma\) be
a gadget replacement with single-sorted output.
\begin{resultitems}
\item\label{item:normalization:power}
There exist a Datalog transducer \(\mathcal{I}\) of dimension \(d\) and a
single choice \(\Delta\) of dimension and defining pp-formulas such that,
for every finite nonempty structure \(\struct X\) and every nonempty
\(\struct A\) in the gadget signature,
\[
 \mathcal{I}(\struct X)\to\Delta(\struct A)
 \quad\Longleftrightarrow\quad
 \gamma \mathcal{J}(\struct X)\to\struct A.
\]
\item\label{item:normalization:gadget}
Conversely, every such pair \((\mathcal{I},\Delta)\) can be expressed as a
Dalmau--Opr\v{s}al Datalog interpretation followed by a finite gadget replacement.
\item\label{item:normalization:bounds}
For families with common bounds on tuple lengths, rule widths, and predicate
and output relation arities, both conversions preserve efficiency and fixed
descriptions, allowing a fixed increase in width.
\end{resultitems}
\end{lemma}
\begin{proof}\label{app:consistency-normalization}
\emph{\ref{item:normalization:power} From sorts to coordinates.}
Choose \(d\ge1\) at least as large as every \(a_t\). Represent
\((t,\bar x)\) at every extension of \(\bar x\) to length \(d\).
At each \(d\)-tuple use one coordinate \((t,v)\) for every sort \(t\)
and every vertex \(v\) of its variable gadget \(\struct G_t\).
If there are no such pairs, add a dummy coordinate.

The transducer uses three kinds of constraints. A unary relation
records whether the prefix of length \(a_t\) belongs to \(D_t\).
Its pp-formula imposes the relations of \(\struct G_t\) on the
coordinates for \(t\). A binary relation links any two extensions
of the same selected prefix. Its formula equates the corresponding
coordinates for \(t\).

Finally, for each constraint of \(\mathcal J(\struct X)\), the
transducer outputs a constraint for every choice of extensions of
its arguments. Its formula introduces an existential variable for
each vertex of the constraint gadget and imposes all its constraints.
To attach an argument of sort \(t\), it equates each coordinate
\((t,v)\) with the variable for the image of \(v\) under the attachment
map. All three constructions use only the programs of \(\mathcal J\),
prefix projections and equality.

A solution of \(\gamma\mathcal J(\struct X)\) supplies values for the
coordinates at every extension by copying the assignment on each
variable gadget. Coordinates of unselected prefixes are free.
Conversely, the binary constraints ensure agreement across extensions.
Since \(X\ne\varnothing\), even the empty prefix has an extension.
Read one copy per selected prefix and one set of witnesses per constraint
to obtain a solution of \(\gamma\mathcal J(\struct X)\).
Both constructions preserve explicit \(\bot\).

\emph{\ref{item:normalization:gadget} From coordinates to sorts.}
Take \(X^d\) as one sort. Its
variable gadget consists of the coordinate vertices, and its constraint
gadgets are the defining formulas of \(\Delta\), as in~\eqref{eq:gadget}.

\emph{\ref{item:normalization:bounds} Size and width.}
One value of \(d\) works at every order. A relation of arity \(r\)
has at most \(s^r\) choices of argument sorts if there are \(s\)
sorts. The arity bound makes this polynomial in \(s\). Each new rule
involves a bounded number of tuples, and each pp-formula lists the
constraints and attachments of one gadget. Thus both conversions take polynomial
time and send fixed descriptions to fixed descriptions.
\end{proof}

To compose two reductions, we must run the second Datalog program on
the first gadget using only tuples from the original instance.

\begin{lemma}\label{lem:uniform-datalog-composition}
Consider two transformations, each given by a bounded-width
Dalmau--Opr\v{s}al Datalog interpretation with finitely many output sorts followed
by a finite gadget replacement.
\begin{resultitems}
\item\label{item:datalog-composition:form}
Their composite has the same form up to homomorphic equivalence on every instance.
\item\label{item:datalog-composition:bounds}
With common bounds on rule widths, tuple lengths and relation arities,
the composite has bounded width. Its description is constructible in
time polynomial in the lengths of the two given descriptions.
\end{resultitems}
\end{lemma}
\begin{proof}
\emph{\ref{item:datalog-composition:form} Naming the intermediate vertices.}
Following~\cite[Thms.~3.7 and~3.9, App.~B.1--B.2]{DO24}, name each
vertex by its position in a variable or constraint gadget and the
tuple indexing that copy. Two names denote the same vertex after
gluing precisely when a chain of gluing equalities connects them.
Datalog computes this connectivity relation. Close each relation
under substitution of equivalent names. Projection onto the quotient
is now a homomorphism, and
choosing any representative of each class gives a homomorphism back.

We can therefore run the second interpretation on names. For each
variable of a rule, choose its sort and gadget position. Record
these choices in the predicate symbols and replace the variable by
the tuple indexing the copy. Include the domain tests ensuring
that the copies exist. The last gadget replacement remains unchanged.

\emph{\ref{item:datalog-composition:bounds} Counting the rules.}
With \(s\) positions, including their sorts, a rule on \(k\)
variables gives at most \(s^k\) rules. We keep auxiliary predicates
with their definitions, so repeated uses do not duplicate them.
Replacing variables by tuples increases the width by at most a factor
equal to the maximum tuple length. Thus the width and the exponent
in the polynomial bound stay fixed as \(s\) grows.
\end{proof}

\begin{theorem}\label{thm:consistency-transitivity}
Datalog pp-sampling is transitive. Composition preserves efficiency
and fixed samplings, allowing a change of the common width bound.
\end{theorem}
\begin{proof}
Let \(G_n\) reduce \(\CSP(\struct C)\) to \(\CSP(\struct B)\) at order
\(n\), and \(F_N\) reduce \(\CSP(\struct B)\) to \(\CSP(\struct A)\)
at order \(N\). Choose \(N\ge1\) bounding \(|G_n(\struct X)|\) for
all \(|X|\le n\). It suffices to count all possible output tuples
and the witnesses for all possible constraints. With efficient descriptions
this gives a polynomial bound computable in polynomial time.

For \(|X|\le n\), completeness gives the implications
\[
  \struct X\to\struct C
  \quad\Longrightarrow\quad G_n(\struct X)\to\struct B
  \quad\Longrightarrow\quad F_N(G_n(\struct X))\to\struct A .
\]
Soundness gives both reverse implications for \emph{every} \(\struct X\).
Lemma~\ref{lem:uniform-datalog-composition} composes the interpretations
and gadgets, and Lemma~\ref{lem:consistency-pp-power-normalization}
puts the result on a single tuple domain. Both steps preserve efficiency.
For fixed descriptions the choice of orders has no effect.
\end{proof}

For temporal templates we can turn the transfer of derived atoms in
Proposition~\ref{prop:finite-consistency-fixed}\ref{item:fixed:promise}
into an algorithm, even when the programs \(P_n\) are not given.

\begin{lemma}\label{lem:uniform-family}
Suppose \(\CSP(\struct B)\) has a family of Datalog programs of common
width satisfying the completeness and soundness conditions of
Theorem~\ref{main:horn}, without an efficiency requirement. If \(\struct B\)
is temporal, it admits a polynomial Datalog family.
\end{lemma}
\begin{proof}
Let \((P_n)_{n\ge1}\) be the given family and choose \(k\) bounding
its rule widths and predicate arities, including the input arities.
Replace \(P_n\) by the width-\(k\) consistency test against
\(\struct T_n\coloneqq\struct B|_{[n]}\), with equality interpreted
by the diagonal. The order types of the tuples determine the relation
tables of \(\struct T_n\), so we can list them in polynomial time.

If \(|X|\le n\) and \(\struct X\to\struct B\), number the distinct
values of a solution in increasing order from \(1\). This gives a
solution in \(\struct T_n\), all of whose restrictions survive.
Conversely, suppose the test accepts \(\struct X\). Any derivation
of the goal by \(P_n\) on \(\struct X\) would transfer to
\(\struct T_n\) by the rule induction above. This is the existential
\(k\)-pebble game argument~\cite{KV95,BD13}. But \(P_n\) accepts
\(\struct T_n\) by completeness. Hence it accepts \(\struct X\), and
soundness gives \(\struct X\to\struct B\) regardless of its size.

To implement the test, let \(D_{\bar a}(\bar x)\) mean that the candidate
\(\bar x\mapsto\bar a\) has been deleted, where \(\bar a\in[n]^\ell\)
and \(0\le\ell\le k\). Initially delete candidates that disagree on
repeated entries or violate a constraint of \(\struct X\), including
an equality. Propagate
deletions from each subtuple to its extensions. In the other direction
use, in each coordinate order, the rule
\[
       \left(\bigwedge\nolimits_{b\in[n]}D_{(\bar a,b)}(\bar x,y)\right) \Rightarrow D_{\bar a}(\bar x) 
       \qquad(\ell<k).
\]
Thus a single \(y\) with no surviving image rules out
\(\bar x\mapsto\bar a\). Iterating the rules for one extra coordinate
enforces restriction and extension for all inclusions. Derive the
goal if a list is empty or \(\struct X\) contains \(\bot\).
Although the displayed rule has \(n\) premises, the choices of \(b\)
occur in predicate names. Only \(\bar x,y\) are variables. For fixed
\(k\) the resulting program can be listed in polynomial time.
\end{proof}

\subsection{Composing level pp-samplings}\label{app:level-composition}

Datalog can compute the equivalence relation generated by all gluing
equalities. A full power need only record the equalities themselves.
For example, we pass \(P(u),u=v,v=w\) to the second sampling as three
constraints on three distinct variables. We need not determine
whether \(u\) and \(w\) belong to the same equality class.

To describe both stages on \(\struct X\), name each gadget variable
by an index and a tuple of variables of \(\struct X\). For example, \((j,\bar x)\)
names coordinate \(j\) at \(\bar x\). An instruction specifies an atom
on such names and the condition under which to impose it.

\begin{lemma}\label{lem:local-atom-compilation}
Consider a gadget on a nonempty instance \(\struct X\), and let \(w\ge2\)
be at least the maximum arity of a relation of \(\struct X\). Assume the following.
\begin{resultitems}
\item\label{item:lem:local-atom-compilation:i}
A name consists of an index for the variable before instantiation
and an ordered tuple of between one and \(w\) parameters from \(X\).
\item\label{item:lem:local-atom-compilation:ii}
Each instruction specifies an atom, possibly an equality or
\(\bot\), and a condition for adding it. Together they use at most
\(w\) parameters from \(X\). The condition is a conjunction of
parameter equalities and at most one constraint of \(\struct X\).
\end{resultitems}
One can choose a dimension and pp-formulas that realize the gadget on
\(\Gamma_w\struct X\). At fixed \(w\), these can be computed in time
polynomial in the number of variable indices and instructions.
\end{lemma}
\begin{proof}
\emph{Where is a variable stored?}
Include the tuple length in the index. For an index \(j\) of length
\(\ell\), give each \(w\)-tuple
\(\bar x\) a coordinate for every placement \(i\colon[\ell]\to[w]\).
It represents \((j,x_{i(1)},\ldots,x_{i(\ell)})\).
The formula for \(\mathrm{eq}_{i,i'}\) equates the coordinates for
\(j\) at placements \(i,i'\) of its two arguments. This identifies exactly
the copies of each name, including copies at different placements in
a tuple with repeated entries.

\emph{Where is an atom imposed?}
Identify the parameters that the instruction requires to be equal.
For each placement of the remaining parameters, impose the atom in
the formula for the unary relation \(R_i\) recording the required
constraint of \(\struct X\). If none is required, use the first
argument of the reflexive full overlap \(\mathrm{eq}_{\mathrm{id},\mathrm{id}}\).
Every assignment of parameters extends to a \(w\)-tuple as \(X\ne\varnothing\).
Conversely, every imposed atom is required. At fixed \(w\) there are
boundedly many placements per index or instruction.
\end{proof}

\begin{theorem}\label{thm:tuple-transitivity}
If \(\struct A\) pp-samples \(\struct B\) at level \(a\) and
\(\struct B\) pp-samples \(\struct C\) at level \(b\), then
\(\struct A\) pp-samples \(\struct C\) at some fixed level.
The composition is efficient if both samplings
are efficient, and uses a fixed pp-power if both samplings do.
\end{theorem}
\begin{proof}
The reductions act in the order
\(\CSP(\struct C)\to\CSP(\struct B)\to\CSP(\struct A)\), at levels
\(b\) and \(a\), respectively. Fix the order \(n\).

\emph{The intermediate instance.}
For a nonempty \(\struct X\), apply \(\Sigma_n(\struct B)\) to
\(\Gamma_b\struct X\). In the resulting instance \(\struct Y\)
of \(\CSP(\struct B)\), retain each equality as an explicit constraint.
\begin{itemize}
\item A coordinate is named by its index and the \(b\)-tuple receiving it.
\item A witness is named by the formula and witness position, together
with the one or two \(b\)-tuples indexing the unary constraint or
overlap. Reserve names even for absent constraints. Unused variables are isolated.
\end{itemize}
An assignment satisfies the equalities exactly when it factors through
the usual quotient. Isolated variables impose no restriction since
\(B\ne\varnothing\). Hence
\[
  \Gamma_b\struct X\to\Sigma_n(\struct B)
  \quad\Longleftrightarrow\quad \struct Y\to\struct B .
\]
Choose \(N\ge1\) bounding the number of names for \(|X|\le n\).
We can use \(n^b\) copies of each coordinate and unary witness position
and \(n^{2b}\) copies of each binary witness position to compute \(N\).
The second pp-power \(\Delta_N(\struct A)\) acts on \(\Gamma_a\struct Y\).

\emph{Expressing the constraints of \(\Gamma_a\struct Y\) on \(\struct X\).}
An element of \(\Gamma_a\struct Y\) is a tuple of \(a\) names, each
using at most \(2b\) parameters from \(X\).
\begin{itemize}
\item An overlap compares names literally. Once their indices agree,
we need only compare the corresponding parameters. An explicit
equality \(u=v\) in \(\struct Y\) does not make the names identical.
\item A unary constraint records a constraint of \(\struct Y\),
possibly an equality. Enumerate the first-stage atoms that
can impose it. Matching their argument names to the required entries
uses only parameter equalities. Each atom is imposed by an overlap
in \(\Gamma_b\struct X\) or by one constraint of \(\struct X\).
\end{itemize}
In either case impose the corresponding formula of \(\Delta_N\)
under the indicated conditions. If several first-stage atoms generate
the same constraint of \(\struct Y\), use the same witness names.
Repeating the atoms does not change satisfiability.
Pass through every occurrence of \(\bot\) in the first gadget.

\emph{Bounding the level.}
One formula of \(\Delta_N\) uses at most two \(a\)-tuples of names.
Describing them takes at most \(2\cdot a\cdot 2b=4ab\) parameters.
The first-stage atom needs at most \(2b\) further parameters and depends
on at most one constraint of \(\struct X\). Lemma~\ref{lem:local-atom-compilation} therefore
gives a pp-power \(\Theta_n(\struct A)\) at level \(w\coloneqq 4ab+2b\)
such that
\[
  \Gamma_w\struct X\to\Theta_n(\struct A)
  \quad\Longleftrightarrow\quad
  \Gamma_a\struct Y\to\Delta_N(\struct A).
\]
For \(|X|\le n\), completeness applies first at order \(n\) and then
at order \(N\). At any size, soundness first gives \(\struct Y\to\struct B\)
and then \(\struct X\to\struct C\). The empty instance without \(\bot\)
is accepted throughout. The lists of indices have bounded length, so
enumeration takes polynomial time in the two descriptions. For efficient
samplings \(N\) is polynomial in \(n\), and fixed descriptions make the
whole construction independent of \(n\).
\end{proof}

The following example shows that allowing equality constraints
in instances is essential for unrestricted transitivity of level
pp-sampling.

\begin{example}[Level pp-sampling without equalities]\label{ex:full-no-input-equalities}
We disallow equality constraints in instances but keep equalities
in pp-formulas and tuple overlaps.
Let \(\struct A\coloneqq(\{\ast\};P)\) with \(P\coloneqq\varnothing\),
\(\struct B\coloneqq(\Q;\ne)\), and
\(\struct U\coloneqq(\{0,1\};U_0,U_1)\) with \(U_i\coloneqq\{i\}\).

To reduce \(\CSP(\struct B)\) to \(\CSP(\struct A)\), it suffices to
detect loops. At level two, use one coordinate \(z\).
For \(i=1,2\), define the
unary relation corresponding to \(x_i\ne x_i\) by \(P(z)\) and make all
other relations full. A loop forces \(P(z)\), and every loop-free instance without
\(\bot\) maps injectively to \(\struct B\). Thus \(\struct A\) pp-samples
\(\struct B\) at level two with a fixed description.

In turn, \(\struct B\) pp-constructs \(\struct U\). On \(\Q^2\),
define \(U_0\) by \(s=t\) and \(U_1\) by \(s\ne t\). Decode equal
pairs as \(0\) and unequal pairs as \(1\), and choose one pair of
each kind for the encoder.

Yet \(\struct A\) cannot pp-sample \(\struct U\) at any level.
At order one, completeness forces the unique tuple over \(\struct A\)
to satisfy all constraints in the full power of \(U_i(x)\) for
each \(i=0,1\). Imposing both constraints on \(x\) takes the union
of the two sets of unary constraints and leaves the overlaps unchanged.
The same tuple therefore works for \(U_0(x)\land U_1(x)\), contradicting soundness.
\end{example}

\subsection{Cyclic polymorphisms and consistency reductions}\label{app:finite-cyclic}
\begin{proof}[Proof of Corollary~\ref{cor:finite-consistency-universality}]
\emph{\ref{item:finite-univ:prime} Why the size of the core suffices.}
Let \(\struct C\) be a core of \(\struct A\), put \(m\coloneqq |C|\),
and fix a prime \(p>m\). We first construct a cyclic \(p\)-ary
polymorphism of \(\struct C\). If \(m=1\), the only \(p\)-ary
operation works. If \(m>1\), the expansion of \(\struct C\) by all
unary singletons is
pp-constructible from \(\struct A\)~\cite{BOP}. Since \(\struct A\)
does not pp-construct \(\struct K_3\), neither does this expansion.
It therefore admits a Taylor operation~\cite[Cor.~6.7.13]{Bodirsky-book},
and the cyclic term theorem~\cite[Thm.~4.1]{BK12} gives the required
polymorphism.

Retracting each argument onto \(\struct C\) and including the result
back into \(\struct A\) gives a cyclic \(p\)-ary polymorphism of
\(\struct A\). Theorem~\ref{thm:cyclic-affine-obstruction}%
\ref{item:cyclic:promise} with \(E=A\) now excludes a
consistency reduction from \(\CSP(\struct Z_p)\) to \(\CSP(\struct A)\).

\emph{\ref{item:finite-univ:wnu} The WNU case.}
Suppose \(\struct A\) has a WNU polymorphism and let \(m\) be the size
of its core. A pp-construction of \(\struct K_3\) would transfer the
WNU identities to a polymorphism of \(\struct K_3\). But each such
polymorphism is a projection followed by a permutation~\cite[Prop.~6.1.43]{Bodirsky-book}
and fails these identities. For every prime \(p>m\),
part~\ref{item:finite-univ:prime} and
Proposition~\ref{prop:finite-consistency-fixed}\ref{item:fixed:finite}
therefore exclude a Datalog pp-sampling of \(\struct Z_p\) by
\(\struct A\). Each \(\struct Z_p\) has the \((p+1)\)-ary sum as a
WNU polymorphism, and Gaussian elimination decides its CSP in
polynomial time.
\end{proof}

\subsection{Horn-SAT and polynomial Datalog families}\label{app:horn-datalog}
\begin{proof}[Proof of Theorem~\ref{main:horn}]
\emph{From a Datalog family to Horn-SAT.}
Fix \(P_n\). It accepts \(\struct X\) exactly when some set of
atoms \(P(\bar x)\) over \(X\) contains all constraints of
\(\struct X\), is closed under the rules and omits the goal.
Indeed, the least closure is contained in every such set.
We represent membership in this set by Boolean variables.

Pass through explicit \(\bot\) and treat \(\mathrm{Eq}\) as
a binary relation of \(\struct X\). Identify rule variables
required to coincide by logical equality.

Choose \(k\ge2\) bounding all predicate arities and the number
of variables per rule at every order. For each \(\bar x\in X^k\),
each \(r\)-ary predicate \(P\) and each placement
\(i\colon[r]\to[k]\), introduce a Boolean variable \(b_{P,i}\)
for the atom \(P(x_{i(1)},\ldots,x_{i(r)})\). Each nullary
predicate, including the goal, contributes one variable per
tuple. The defining pp-formulas impose three requirements.
\begin{itemize}
\item \emph{Copies agree.} If an overlap matches the arguments
of two copies of an atom, equate their variables. For each
nullary predicate, equate its variables on tuples sharing
an entry. Any two tuples are linked by a tuple containing an
entry of each, since \(k\ge2\).
\item \emph{Constraints of \(\struct X\).} For each unary
constraint \(R_i(\bar x)\) of \(\Gamma_k\struct X\), impose
\(U_1(b_{R,i})\) at \(\bar x\).
\item \emph{Rules hold and the goal is false.} Place the
distinct variables of each rule in distinct tuple positions.
On the reflexive full overlap impose the corresponding Horn
implication and apply \(U_0\) to the goal variable. For example,
with \(x,y,z\) in positions \(1,2,3\), the rule
\(E(x,y)\land P(y,z)\Rightarrow P(x,z)\) gives
\(H(b_{E,12},b_{P,23},b_{P,13})\).
\end{itemize}

On nonempty instances every rule assignment extends to a
\(k\)-tuple, even if several variables receive the same value.
Thus the variables assigned \(1\) describe a closed set of
atoms containing all constraints and omitting the goal.
Conversely, if \(P_n\) accepts, its least closure supplies
a satisfying assignment. The empty instance without \(\bot\)
is accepted by completeness.

For a long rule body, introduce auxiliary variables for
successive conjunctions of premises. Use \(H\) to force the
next variable to \(1\) whenever both inputs are \(1\).
If the implication holds, choosing the actual conjunctions
supplies witnesses. For a single premise use \(H(s,s,t)\),
and for an empty body use \(U_1(t)\). There are at most
\(k^k\) placements per predicate or rule, so listing the
formulas takes polynomial time.

\emph{From Horn-SAT gadgets to a Datalog family.}
At level \(k\), simulate Horn forward chaining~\cite{DG84} on the
order-\(n\) gadget. Propagate only \(1\) and check for conflicts
with \(U_0\).

Let \(T_j(\bar x)\) mean that coordinate \(j\) at \(\bar x\) is
forced to \(1\). Give each witness position in each pp-formula
its own predicate, indexed by one \(k\)-tuple for a unary constraint
and by two for an overlap. Increasing the dimension adds predicates
without increasing their arities.

Include in each rule body the atom of \(\struct X\) or the coordinate
equalities that trigger the gadget. Under this condition, \(U_1\)
forces \(1\), \(H\) propagates \(1\) from both premises to its
conclusion, and equality propagates \(1\) in both directions.
Derive the goal if \(\bot\) occurs in \(\struct X\) or the gadget,
or if a variable constrained by \(U_0\) is forced to \(1\).

Every derived \(1\) is necessary in any solution. If the goal is absent,
assign \(1\) to precisely these variables and \(0\) to the rest.
This satisfies every gadget atom. The program therefore rejects
exactly when the gadget is unsatisfiable, as required at order \(n\).
The rules use at most \(2k\) variables each and can be listed in time
polynomial in the sampling description.

\emph{The temporal case.}
Suppose \(\CSP(\struct B)\) is in FP. With a constant polymorphism
it suffices to detect \(\bot\) or a constraint whose relation is empty in \(\struct B\).
Otherwise, up to order reversal, some \(\struct D\in\{\Dmin,\Dmi,\Dll\}\)
pp-constructs \(\struct B\)~\cite[Thm.~1.3]{BR}. We use the reductions
\[
  \CSP(\struct B)\longrightarrow \CSP(\struct D)
     \longrightarrow \CSP(\Doh)\longrightarrow \text{Horn-SAT}.
\]
The middle step is the efficient basic pp-sampling in
Appendix~\ref{app:temporal}. For the last step, use the same
Datalog rejection program for Ord--Horn~\cite[Sect.~6]{BR} at
every order and apply the first direction of this proof.
Proposition~\ref{prop:sampling-transitivity} gives an efficient level
pp-sampling for the composite, and the second direction gives the
polynomial Datalog family.
Conversely, a polynomial Datalog family gives the efficient level
pp-sampling by Horn-SAT just proved. Horn rejection is definable in
Datalog and hence in FPC. Theorem~\ref{thm:fpstar-reduction} puts
\(\CSP(\struct B)\) in FPC, which coincides with FP on temporal
CSPs~\cite[Thm.~1.3]{BR}.
\end{proof}

\subsection{The fixed-point transducer}\label{app:fpstar-reduction}
\begin{proof}[Proof of Theorem~\ref{thm:fpstar-reduction}]
\emph{\ref{item:logic:transducer} One transducer for all orders.}
Set \(n\coloneqq |X|\) and first suppose \(n\ge1\). We can recover
the rules and formulas from \(n\) alone. Only applying them requires
access to the constraints of \(\struct X\).

\emph{Reading the description.}
Let \(\sigma_n\) be the output signature of \(\mathcal I_n\) and
\(\varphi_R\) the pp-formula defining \(R^{\struct C_n}\) over
\(\struct A\) for \(R\in\sigma_n\). By efficiency, the rules and
formulas are computable in polynomial time and their total length
is at most \((n+1)^\ell\) for some fixed \(\ell\). Index their
positions by \(\ell\)-tuples from \(\{0,\ldots,n\}\). Given an
index, we can test in polynomial time which predicate and variables
occur in a head, premise or atom. By Immerman--Vardi~\cite{Imm86,Var82},
fixed FP formulas define these tests on the ordered number sort.

\emph{Running the program.}
Let \(d_n\) be the dimension of \(\mathcal I_n\). For each
\(R\in\sigma_n\) of arity \(r_R\), the Datalog predicate \(P_R\)
has arity \(r_Rd_n\), since each argument of \(R\) is a \(d_n\)-tuple.
The sampling bounds give a single \(k\) bounding all predicate arities
and the number of distinct element variables per rule.

One inflationary fixed point \(T(\bar p,\bar a)\), with
\(\bar p\in\{0,\ldots,n\}^{\ell}\) and \(\bar a\in X^k\),
defines all relations in the closure. If \(\bar p\) indexes
an \(r\)-ary predicate \(P\), only the first \(r\) entries
of \(\bar a\) matter. Start with \(T^0\coloneqq\varnothing\).
At each step retain all previous tuples and add
\((\bar p,\bar a)\) whenever \(P(a_1,\ldots,a_r)\) is a
constraint of \(\struct X\) or is the head of a rule under
an assignment satisfying all its premises in \(T^s\).

The number of premises may grow with \(n\). Once the at most
\(k\) rule variables have been assigned, a single formula
quantifies universally over the numerical indices of the
premises and checks each one against \(T^s\). At the fixed
point, \(T(\bar p,\bar a)\) holds exactly when the program
derives \(P(a_1,\ldots,a_r)\).

\emph{Defining the instance \(\struct Y\) of \(\CSP(\struct A)\).}
We need \(|Y|\) before we know which atoms the program derives.
Let \(d_n^{\mathrm{pp}}\) be the dimension of \(\struct C_n\) and
\(W_R\) the set of existential variables of \(\varphi_R\). Take the domain
\[
 V \coloneqq (X^{d_n}\times[d_n^{\mathrm{pp}}])\ \sqcup\
   \bigsqcup\nolimits_{R\in\sigma_n}\bigl((X^{d_n})^{r_R}\times W_R\bigr).
\]
The first summand gives each tuple in \(X^{d_n}\) a variable gadget
with one vertex per coordinate. The \(R\)-summand
gives each possible tuple of \(R\) one witness vertex for each
\(w\in W_R\). Its element entries specify the tuple, and its numerical
indices specify \(R\) and \(w\). Shorter element tuples are padded
to a fixed length by repeating their first entry.

For each relation symbol \(S\) of \(\struct A\), a fixed formula
defines the output tuples \(\bar v\). There must be a tuple
in some \(R^{\mathcal I_n(\struct X)}\) and an \(S\)-atom in
\(\varphi_R\) whose arguments become \(\bar v\) when its variables
are replaced by the corresponding coordinate and witness
vertices. In particular, for each instantiated equality \(u=v\)
we put \((u,v)\) in \(\mathrm{Eq}^{\struct Y}\). This keeps the vertex
set \(V\) fixed while forcing every homomorphism to \(\struct A\)
to give \(u\) and \(v\) the same value.
The output contains \(\bot\) if \(\struct X\) contains \(\bot\), the
program derives rejection, or \(\bot\) is a conjunct of \(\varphi_R\)
for some nonempty \(R^{\mathcal I_n(\struct X)}\).

Thus \(\struct Y\) differs from \((\mathcal I_n(\struct X))_{\struct C_n}\)
only by the isolated witnesses reserved for absent tuples. Since
\(A\ne\varnothing\), any solution extends to these witnesses. By
\eqref{eq:gadget} and the sampling conditions at \(n=|X|\), we have
\(\struct Y\to\struct A\) exactly when \(\struct X\to\struct B\).

\emph{Defining the output number sort.}
For example, when \(d_n=1\), a binary relation with one witness per
tuple contributes \(n^2\) vertices even if the relation is empty.
In general,
\(
 |Y|=n^{d_n}d_n^{\mathrm{pp}}
      +\sum_{R\in\sigma_n}n^{d_n r_R}|W_R|.
\)
This size is computable in polynomial time from \(n\). Hence FP can
define the first \(|Y|+1\) tuples in lexicographic order in a
sufficiently long fixed power of \(\{0,\ldots,n\}\). These form the
output number sort. For \(n=0\), the output has empty domain and
contains \(\bot\) exactly when \(\struct X\) contains \(\bot\).

\emph{\ref{item:logic:transfer} Translating formulas.}
Replace each relation atom by its defining formula, restrict quantifiers
to the interpreted sorts and represent fixed-point relations on the
corresponding tuples. This translates an \(\mathrm{FP}^{*}\) sentence
defining \(\CSP(\struct A)\) into one defining \(\CSP(\struct B)\).
For FPC, the decision to keep \(V\) also simplifies counting. Each
vertex has a unique representing tuple, so counting vertices satisfying
\(\psi\) amounts to counting tuples satisfying its translation. FPC
can count definable sets of tuples of any fixed
length~\cite[Lem.~2.4 and Thm.~2.7]{GrOt93}.
\end{proof}

\section{Temporal bases and pp-constructions}\label{app:temporal}\label{subsec:operations}
We first reduce the CSPs of the three FP bases to Ord--Horn by
efficient basic pp-sampling. We then prove that the four bases are
pairwise incomparable under pp-constructions. The three FP bases
from Section~\ref{sec:target} are as follows~\cite[Lemmas~3.4,
3.9 and~3.21]{BR}.
\[
\begin{array}{@{}l@{\qquad}r@{}l@{}}
 \Dmin \coloneqq (\Q;<,\Rmin)
   & \Rmin(x,y,z) & {}\iff \min(y,z)\le x,\\
 \Dmi \coloneqq (\Q;\ne,R^1_{\mi},R^2_{\mi})
   & R^1_{\mi}(x,y,z) & {}\iff y\le x\lor z<x,\\
   & R^2_{\mi}(x,y,z) & {}\iff (x=y\Rightarrow z\le x),\\
 \Dll \coloneqq (\Q;R_{\llop},\Sle,\ne)
   & R_{\llop}(x,y,z) & {}\iff y<x\lor z<x\lor x=y=z,\\
   & \Sle(x,y,u,v) & {}\iff (x=y\Rightarrow u\le v).
\end{array}
\]

\emph{Solving Ord--Horn.}
The Ord--Horn template \(\Doh\coloneqq(\Q;\ne,\Sle)\) is a reduct of
\(\Dll\). Its Datalog program~\cite{NB95,BR} starts with reflexivity
and both directions of each equality. Close the weak inequalities
under transitivity and the rule
\(\Sle(x,y,u,v)\land x\le y\land y\le x\Rightarrow u\le v\).
Put \(x\sim y\) if \(x\le y\) and \(y\le x\).
Reject on \(\bot\) or a disequality within a single class.
Otherwise assign distinct rationals to the classes along a linear
extension of the induced partial order. Whenever a premise \(x=y\)
holds, the program has already derived its conclusion.

\emph{Reducing Horn-SAT to Ord--Horn.}
We pp-construct \(\Hs\) over \(\Doh\), \(\Dmi\) and \(\Dll\) in the same way.
Besides disequality we need only \(u\le v\) and \(R^2_{\mi}(a,b,c)\),
the implication \(a=b\Rightarrow c\le a\). Over \(\Doh\) and \(\Dll\)
use \(\Sle(u,u,u,v)\) and \(\Sle(a,b,c,a)\), respectively. Over
\(\Dmi\), use \(R^1_{\mi}(v,u,u)\) for \(u\le v\).

A pair \((u,r)\) represents the truth value of \(u=r\). Thus equality
defines \(U_1\) and disequality defines \(U_0\). Encode \(1\) by
\((0,0)\) and \(0\) by \((1,0)\). For \(H\), identify the three
reference coordinates \(r\) and impose
\[
 \exists w\,\bigl(R^2_{\mi}(u_1,r,w)\land R^2_{\mi}(u_2,w,u_3)
                      \land r\le w\land r\le u_3\bigr).
\]
If \(u_1=u_2=r\), the first implication and \(r\le w\) force \(w=r\).
The second implication and \(r\le u_3\) then force \(u_3=r\), so
decoding preserves \(H\). Conversely, on an encoded Horn tuple take
\(w=0\) if \(u_1=0\), and \(w=2\) otherwise.

\subsection{Minimum via Horn-SAT}\label{app:horn-min}

\begin{example}\label{ex:horn-min-sampling}
The basic pp-sampling of \((\Q;<)\) by \(\Hs\) in the introduction
extends to \(\Dmin=(\Q;<,\Rmin)\), where \(\Rmin(x,y,z)\) means
\(y\le x\lor z\le x\).

At order \(n\), encode \(r\in[n]\) by the tuple \(\bar b_r\)
with entries \(b_r(j)\coloneqq[j<r]\) for \(0\le j\le n\).
The decoder sends \(\bar b\) to \(\sum_{j=0}^n b(j)\).
Write \(s\Rightarrow t\) for \(H(s,s,t)\). To restrict a tuple
\(\bar b\) to the tuples \(\bar b_r\), impose
\[
 U_1(b(0)),\qquad U_0(b(n)),\qquad
 b(j+1)\Rightarrow b(j)\quad (0\le j<n).
\]
For \(x<y\), restrict \(\bar b_x,\bar b_y\) to the tuples \(\bar b_r\) and impose
\(b_x(j)\Rightarrow b_y(j+1)\) for \(0\le j<n\)~\cite[Sect.~5]{PJ11}.
If \(\bar b_x=\bar b_r\), these implications require \(b_y(1)=\cdots=b_y(r)=1\).
For \(\bar b_y=\bar b_s\), this holds exactly when \(r<s\).

The condition \(\min(y,z)\le x\) says that whenever both \(y\) and
\(z\) exceed a threshold, so does \(x\). Restrict \(\bar b_x,\bar b_y,\bar b_z\) to the
tuples \(\bar b_r\) and impose
\begin{equation}\label{eq:min-window}
 H\bigl(b_y(j),b_z(j),b_x(j)\bigr)\qquad (0\le j<n).
\end{equation}
For decoded values \(r_x,r_y,r_z\), a clause fails precisely when
\(r_x\le j<\min(r_y,r_z)\). If the relation fails, \(j=r_x\)
witnesses this. Thus \(n+1\) coordinates and \(O(n)\) atoms per
formula suffice to realise the finite sample on \([n]\)
of~\cite[Thm.~3.16 in the arXiv version]{BMT13}.
\end{example}

\subsection{The mi basis}\label{subsec:mi-windows}
For the mi and ll bases the encoder still uses Boolean tuples as in
Example~\ref{ex:horn-min-sampling}, but the decoder must handle all rational tuples satisfying the
gadgets.

For \(F=\{v_1<\cdots<v_m\}\subseteq\Q\) with \(m\le n\), put
\(\rho(v_i)\coloneqq i\) and encode \(v\) by the tuple \(\bar u_v\) with entries
\(u_v(j)\coloneqq[j<\rho(v)]\). Use columns \(0,\ldots,n\) for the
mi basis and \(1,\ldots,n\) for the ll basis.

Both constructions need to impose \(u\le v\) only when several
equalities hold. In \(\Doh\) we can express this with a chain of
implications. For \(m\ge1\),
\begin{equation}\label{eq:guarded-comparison}
 \left(\bigwedge\nolimits_{i=1}^m a_i=b_i\right)\Rightarrow u\le v
 \quad\equiv\quad
 \exists w_1,\ldots,w_{m-1}\;
 \bigwedge\nolimits_{i=1}^m\Sle(a_i,b_i,w_{i-1},w_i),
\end{equation}
where \(w_0\coloneqq u\) and \(w_m\coloneqq v\). If all equalities
hold, the chain gives \(u\le v\). If \(a_i\ne b_i\), set \(w_j=u\)
for \(j<i\) and \(w_j=v\) for \(j\ge i\). The missing comparison is
exactly where we switch values. For an empty premise use
\(\Sle(u,u,u,v)\), and for an equality conclusion use both inequalities.

\begin{proposition}\label{prop:temp-mi}
There are efficient basic pp-samplings of \(\Dmi\) by \(\Doh\)
and by \(\Dll\). In both constructions, the encoders use only
\(0,1\), and witnesses for encoded tuples can also be chosen
from \(\{0,1\}\).
\end{proposition}
\begin{proof}
On an encoded tuple, the first entry below \(u_v(0)\) occurs in
column \(\rho(v)\). We will compare tuples at the transition from
the preceding column to this one.

In each formula for \(R\ne\mathrm{Eq}\), identify the initial entries
\(u_v(0)\) of the argument tuples and call their common value \(r\). Require all
entries to be at most \(r\) and \(u_v(n)\ne r\). For \(0\le j<n\)
write \(a_v\coloneqq u_v(j)\) and \(a'_v\coloneqq u_v(j+1)\).
Impose \(a'_v=r\Rightarrow a_v=r\), so the entries equal to \(r\)
form a nonempty proper initial segment. At every \(j\) impose the
check in the row for the relation being defined.
\begin{equation}\label{eq:mi-window}
\begin{array}{@{}l@{\quad}|l@{\qquad}l@{}}
 &\text{on values}&\text{on columns }j,j+1\\ \hline
 R^1_{\mi} & z\ge x\Rightarrow y\le x &
 a_x=r\land a_z=r\ \Rightarrow\ a'_y\le a'_x\\
 R^2_{\mi} & y=x\Rightarrow z\le x &
 a_x=r\land a_y=r\land a'_y=a'_x\ \Rightarrow\ a'_z\le a'_x\\
 {\ne} & x\ne y &
 a_x=r\land a_y=r\land a'_y=a'_x\ \Rightarrow\ a'_x=r
\end{array}
\end{equation}
Use~\eqref{eq:guarded-comparison} with fresh witnesses for each check.

\emph{Encoding.} On the tuples \(\bar u_v\), \(r=1\). Before
\(j=\rho(x)-1\), we have \(a'_x=1\), so every conclusion holds.
Afterwards \(a_x=0\), so every premise fails. At the transition,
\(a_z=1\) means \(z\ge x\) and \(a'_y\le a'_x=0\) means \(y\le x\).
This gives the first row. In the last two rows the premise says that
\(y\) makes the same transition as \(x\), hence \(y=x\).
The checks thus express the middle column. All chain witnesses in
\eqref{eq:guarded-comparison} can be chosen from \(\{0,1\}\), and
there are only \(O(n)\) checks.

\emph{Decoding.} The tuples \((1,0)\) and \((1,-1)\) satisfy the
order-one disequality formula although both first drop at index \(1\).
We must therefore also remember the value at the first drop.
Let \(\tau_v\) be its index and decode \(\bar u_v\) as
\(\lex(\tau_v,u_v(\tau_v))\), where \(\lex\) embeds the lexicographic
order on \(\Q^2\) into \(\Q\). Send isolated tuples anywhere.

Read the checks at \(j=\tau_x-1\). If \(a_z<r\), then \(z\) drops
earlier than \(x\). Otherwise the first row gives \(a'_y\le a'_x<r\).
Thus \(y\) drops earlier than \(x\) or drops at the same index to a
value no larger than \(a'_x\). In either case the decoded triple
satisfies \(R^1_{\mi}\). The premise of the last two rows says that
\(x,y\) agree in both the first drop index and the value there.
The second row then gives \(z\le x\) by the same comparison, and the
third row forbids this tie for disequality.
\end{proof}

\subsection{The ll basis}
Decode \(n\)-tuples by a lexicographic embedding into \(\Q\).
To verify \(R_{\llop}(x,y,z)\) we need \(y<x\), \(z<x\), or
\(x=y=z\). It suffices to inspect the first column where the three
tuples differ. Later columns may give the opposite comparison.

We use \(s_{j-1}=r\) to require a check at column \(j\). In the
formula for \(R_{\llop}(\bar x,\bar y,\bar z)\),
introduce \(r,s_0,\ldots,s_n\), require \(s_0=r\), and impose for
\(j\in[n]\) the implications
\begin{equation}\label{eq:oh-ll-columns}
\begin{aligned}
 s_{j-1}=r &\ \Longrightarrow\ y_j\le x_j\land z_j\le x_j,\\
 s_{j-1}=r\land y_j=x_j\land z_j=x_j
     &\ \Longrightarrow\ s_j=r.
\end{aligned}
\end{equation}
For \(\Sle(\bar u,\bar v,\bar x,\bar y)\), require
\(\bar u=\bar v\Rightarrow s_0=r\) and impose
\[
 s_{j-1}=r\ \Longrightarrow\ x_j\le y_j,\qquad
 s_{j-1}=r\land x_j=y_j\ \Longrightarrow\ s_j=r
 \qquad(j\in[n]).
\]
For the disequality relation \(\bar u\ne\bar v\), use fresh witnesses \(p\ne q\) and
require \(\bar u=\bar v\Rightarrow p=q\).
In these implications, equality of tuples expands to \(n\)
coordinate equalities. Equation~\eqref{eq:guarded-comparison}
expresses the checks over \(\Doh\) using \(O(n)\) atoms per relation.

\emph{Decoding.} As long as the three tuples agree, the second implication
in~\eqref{eq:oh-ll-columns} propagates \(s_j=r\). At the first
difference the first implication makes \(x_j\) maximal, with at least
one of \(y_j,z_j\) strictly smaller. This gives the required strict
comparison in lexicographic order. If the tuples agree throughout,
we obtain the diagonal case. The formula for \(\Sle\) similarly gives
\(\bar x\le_{\rm lex}\bar y\) whenever \(\bar u=\bar v\), and the
disequality formula forces distinct tuples.

\emph{Encoding.} Set \(r=0\) and keep \(s_j=0\) as long as the first
\(j\) columns agree. For a nonconstant triple satisfying
\(R_{\llop}(x,y,z)\), write \(\bar x=\bar u_x\), \(\bar y=\bar u_y\) and
\(\bar z=\bar u_z\). These tuples first differ at
\(j\coloneqq\min\{\rho(x),\rho(y),\rho(z)\}\). Since \(y<x\) or
\(z<x\), we have \(j<\rho(x)\). Hence \(x_j=1\), so the comparison
succeeds. Set \(s_j=1\) from this first difference onwards.

For example, take \(n=3\), \(F=[3]\) and \((x,y,z)=(2,1,3)\).
The tuples \(\bar x,\bar y,\bar z\) are \((1,0,0)\), \((0,0,0)\) and \((1,1,0)\).
The first column \((1,0,1)\) already witnesses \(y<x\).
The second column \((0,0,1)\) would fail the comparison \(z_2\le x_2\).
Setting \(s_1=1\) after the first difference makes that check unnecessary.

For \(\Sle\), compare the two consequent tuples in the same way when
\(\bar u=\bar v\), and take all \(s_j=1\) otherwise. For disequality
use \(p=0,q=1\). The chain witnesses in~\eqref{eq:guarded-comparison}
again come from the endpoints. This completes the efficient basic
pp-sampling of \(\Dll\) by \(\Doh\).

\subsection{Why pp-constructions need all four bases}\label{app:four-bases}

Each entry explains why the row template cannot pp-construct the
column template. The corresponding CSP reduction goes from column
to row. For example, \(\Dmi\) pp-samples \(\Dmin\) in the basic sense, but
the Ramsey argument rules out a pp-construction of \(\Dmin\) from
\(\Dmi\).

\begin{center}
\small
\renewcommand{\arraystretch}{1.2}
\begin{tabular}{@{}lcccc@{}}
\hline
 & \(\Dmin\) & \(\Dmi\) & \(\Dll\) & \(\Dmx\)\\ \hline
\(\Dmin\) & --- & Commutativity & Commutativity & FPC inexpressibility\\
\(\Dmi\) & Ramsey & --- & Six-ary identities & FPC inexpressibility\\
\(\Dll\) & Ramsey & Ramsey & --- & FPC inexpressibility\\
\(\Dmx\) & Horn-SAT & Horn-SAT & Horn-SAT & ---\\ \hline
\end{tabular}
\end{center}

\begin{lemma}\label{lem:four-bases}
\leavevmode
\begin{resultitems}
\item\label{item:bases:dimension}
\(\Dmi\) efficiently pp-samples \(\Dmin\) in the basic sense.
In any such basic sampling the dimension is unbounded, even without
an efficiency requirement.
\item\label{item:bases:antichain}
No one of \(\Dmin,\Dmi,\Dll,\Dmx\) pp-constructs another.
\end{resultitems}
\end{lemma}

\begin{proof}
\emph{\ref{item:bases:dimension} Sampling the minimum basis.}
For the upper bound, reduce \(\CSP(\Dmin)\) to Horn-SAT by
Example~\ref{ex:horn-min-sampling}, then use the pp-construction of
\(\Hs\) over \(\Dmi\) from the start of Appendix~\ref{app:temporal}.

For the lower bound we show that distinct values in \(\Dmin\) must be
encoded by tuples of distinct order types over either \(\Dmi\) or \(\Dll\).
We set up the argument for any two temporal structures \(\struct A\)
and \(\struct B\), as we will use it again for \(\Dmi\).

Suppose an encoder maps \(x\in F\subseteq B\) to \(\bar a_x\) in a
\(d\)-dimensional pp-power of \(\struct A\) with decoder
\(b\colon\Q^d\to B\). Every \(r\)-ary \(f\in\Pol(\struct A)\)
induces a homomorphism
\[
 (\struct B|_F)^r\longrightarrow\struct B,\qquad
 (x_1,\ldots,x_r)\longmapsto b(f^{(d)}(\bar a_{x_1},\ldots,\bar a_{x_r})).
\]

\emph{What determines a decoded comparison?}
Let \(\delta(\bar u,\bar v)\in\{<,=,>\}^d\) record the comparisons of \(u_i\)
with \(v_i\). We show that on any finite set of tuples we may choose \(b\) so that,
when \(\bar u,\bar v\) have the same order type, the comparison of \(b(\bar u)\)
with \(b(\bar v)\) depends only on that type and \(\delta(\bar u,\bar v)\).
Ramsey's theorem directly gives dependence on the \emph{joint} order
type of \((\bar u,\bar v)\). This contains more information. Even if \(u_1<u_2\),
\(v_1<v_2\) and \(u_i<v_i\) for both \(i\), the order of \(u_2,v_1\)
can vary. We remove this ambiguity by comparing nearby tuples first.

For each pair \(\bar u,\bar v\) of the same order type in the finite set, consider
the segment from \(\bar u\) to \(\bar v\). Whenever \(u_i<u_j\), we also have
\(v_i<v_j\). Along the segment, the gap between coordinates \(i\) and
\(j\) varies linearly and hence never falls below
$
  \min\{u_j-u_i,v_j-v_i\}>0.
$
We may therefore subdivide the segment into equal rational steps so
short that, for any two consecutive points \(\bar s,\bar t\),
\[
  u_i<u_j\quad\Longrightarrow\quad
  \max\{s_i,t_i\}<\min\{s_j,t_j\}.
\]
If \(u_i=u_j\), the two coordinates coincide throughout the segment,
so the comparison of \(s_i\) with \(t_j\) is given by the comparison
of \(u_i\) with \(v_i\). Hence the common order type and
\(\delta(\bar u,\bar v)\) determine the joint order type of any two consecutive
points.

For example, every tuple on the segment from \((0,1)\) to \((2,3)\)
is strictly increasing. Subdividing the segment into two equal steps gives
\[
  (0,1)\longrightarrow(1,2)\longrightarrow(2,3).
\]
At each step from \(\bar s\) to \(\bar t\), the first entry of \(\bar t\)
equals the second entry of \(\bar s\), so \(t_1=s_2\).
With four equal steps we get
\[
  (0,1)\to(0.5,1.5)\to(1,2)\to(1.5,2.5)\to(2,3).
\]
Now each coordinate moves by \(1/2\), less than the gap of \(1\)
between the two entries. Thus \(s_1<t_1<s_2<t_2\) at every step.
Both subdivisions give \(\delta(\bar s,\bar t)=(<,<)\), yet only the
shorter steps keep the two coordinates separated \emph{across} consecutive tuples.

For each joint order type of a pair of tuples, colour the increasing
lists of their distinct entries by the comparison of the decoded
values. Ramsey's theorem gives an infinite set homogeneous for all
these finitely many colourings (cf.~\cite[Lem.~19]{BP11}).
An order automorphism sends the entries of all tuples in the
finite set and all subdivision points into this homogeneous set.
Precompose \(b\) coordinatewise with that automorphism.
This preserves the decoder property because
the pp-power is order-invariant. Steps with the same data now give
the same decoded comparison. By transitivity, so do their endpoints.

\emph{Distinct values are encoded by tuples of distinct order types.}
Take \(\struct B=\Dmin\) and \(\struct A\in\{\Dmi,\Dll\}\).
We use a binary polymorphism \(f\) of \(\struct A\).
For \(\Dmi\) take \(\mi\), which orders its outputs first by
\(\min(x,y)\). At a fixed minimum the three outputs, from least to
greatest, correspond to \(x=y,\ x<y,\ x>y\) in the convention
of~\cite[Sect.~2.7]{BR}.
Bodirsky and K\'ara~\cite[Sect.~4.3]{BK10} reverse the last two cases.
For the comparison below we only need the diagonal case to come first.
For \(\Dll\) take the lexicographic embedding
\(\lex\colon\Q^2\to\Q\)~\cite[Sect.~6.1]{BK10}, a polymorphism of
\(\Dll\)~\cite[Sect.~2.7]{BR}.

Suppose \(p<q\) are encoded by tuples \(\bar a,\bar a'\) of the same order type. Set
\[
 \bar u \coloneqq f^{(d)}(\bar a,\bar a),\qquad \bar v \coloneqq f^{(d)}(\bar a,\bar a'),\qquad \bar w \coloneqq f^{(d)}(\bar a',\bar a).
\]
All five tuples have the same order type, since both operations are
strictly increasing when both inputs increase. We claim that
\(\delta(\bar u,\bar v)=\delta(\bar u,\bar w)=\delta(\bar a,\bar a')\). For \(\lex\) this follows
from lexicographic comparison. For \(\mi\), when \(a_i<a'_i\), the
diagonal pair \((a_i,a_i)\) precedes both mixed pairs with this minimum.
When \(a_i>a'_i\), both mixed pairs have smaller minimum than the
diagonal pair. Equality gives the remaining case.

Choose \(b\) with the comparison property on these five tuples.
The pair \((\bar a,\bar a')\) belongs to the strict-order relation of the
pp-power, so \(b(\bar a)<b(\bar a')\).
The two equalities of comparison patterns therefore give
\(b(\bar u)<b(\bar v)\) and \(b(\bar u)<b(\bar w)\).
Now apply the induced binary operation to \((p,p,q)\) and \((p,q,p)\).
Both triples satisfy \(\Rmin\), but their image
\((b(\bar u),b(\bar v),b(\bar w))\) has a strictly smallest first entry. This
contradicts \(\min(b(\bar v),b(\bar w))\le b(\bar u)\).

Thus the \(n\) values in \(F=[n]\) require \(n\) different order types.
Every order type of a \(d\)-tuple has a representative in \([d]^d\),
obtained by numbering its distinct entries in increasing order.
Hence \(n\le d^d\). In particular, neither \(\Dmi\) nor \(\Dll\)
pp-constructs \(\Dmin\).

\emph{\ref{item:bases:antichain} The six comparisons involving \(\Dmx\).}
The other three bases have CSPs in FP. By
Corollary~\ref{cor:temporal-consistency-degrees} below, none of them
can even Datalog pp-sample \(\Dmx\). For the reverse direction, if
\(\Dmx\) pp-constructed one of these bases, it would pp-construct
\(\Hs\), contradicting Theorem~\ref{thm:mx-horn-separation}.

Indeed, we have already pp-constructed \(\Hs\) over \(\Dmi\) and
\(\Dll\). Over \(\Dmin\), encode \(0,1\) by \((0,1),(1,1)\) and decode
\((u,r)\) as \([u\ge r]\). Define \(U_0\) by \(u<r\) and \(U_1\) by
\(u=r\). With a common \(r\), the relation
\(\Rmin(u_3,u_1,u_2)\) induces \(H\) on the chosen pairs and ensures
that \(u_1,u_2\ge r\) implies \(u_3\ge r\) on all pairs.

\emph{Why \(\Dmin\) cannot pp-construct \(\Dmi\) or \(\Dll\).}
Either construction would turn \(\min\) into a commutative binary
polymorphism of a template containing disequality. For distinct
\(x,y\), preservation of \(\ne\) forces the outputs on \((x,y)\)
and \((y,x)\) to differ. This contradicts commutativity.
The argument in part~\ref{item:bases:dimension} already rules out
both reverse constructions.

\emph{Why \(\Dll\) cannot pp-construct \(\Dmi\).}
Suppose such a construction exists in dimension \(d\).
Among the tuples \(\bar a_1,\bar a_2,\ldots\) encoding the positive integers choose
an infinite subsequence of one order type. Colour each pair \(x<y\)
by \(\delta(\bar a_x,\bar a_y)\). Ramsey's theorem gives \(p<q<r\) whose three
pairs have one colour.

Put \(\bar v_{xy}\coloneqq\lex^{(d)}(\bar a_x,\bar a_y)\) for
\(x,y\in\{p,q,r\}\). Choose the decoder with the comparison property
on \(\bar a_p,\bar a_q,\bar a_r\) and these nine tuples, all of the same order type.
We have
\[
 \delta(\bar v_{qq},\bar v_{qr})=\delta(\bar v_{qq},\bar v_{rp})=\delta(\bar a_p,\bar a_q).
\]
In the first comparison the second argument of \(\lex\) decides.
In the second comparison the first argument decides at every changing
coordinate. At all other coordinates \(\bar a_p,\bar a_q,\bar a_r\) agree.

Since \(x<y\) is pp-defined in \(\Dmi\) by
\(R^1_{\mi}(y,x,x)\land x\ne y\), we have \(b(\bar a_p)<b(\bar a_q)\).
Hence \(b(\bar v_{qq})\) is strictly smaller than both \(b(\bar v_{qr})\)
and \(b(\bar v_{rp})\). But \((q,q,r)\) and \((q,r,p)\) both satisfy
\(R^1_{\mi}\), whereas their image
\((b(\bar v_{qq}),b(\bar v_{qr}),b(\bar v_{rp}))\) satisfies neither \(y\le x\)
nor \(z<x\).

\emph{Why \(\Dmi\) cannot pp-construct \(\Dll\).}
If a polymorphism \(g\) of \(\Dll\) satisfies \(g(\bar a)=g(\bar b)\) with
\(a_i\ne b_i\), then coordinate \(i\) is inessential. Indeed, for
\(\bar u,\bar v\) differing only there, each column satisfies
\(\Sle(a_j,b_j,u_j,v_j)\). Preservation gives \(g(\bar u)\le g(\bar v)\)
and interchanging \(\bar u,\bar v\) gives equality
(cf.~\cite[proof of Prop.~7.2]{BR}).

We construct a six-ary polymorphism of \(\Dmi\) with identities that
would make every coordinate of its image on \(\Dll\) inessential.
Set
\[
 t(a,b,c) \coloneqq \mi\bigl(\mi(a,b),\mi(c,c)\bigr),\qquad
 s(x_1,\ldots,x_6)
   \coloneqq t\bigl(\mi(x_1,x_2),\mi(x_3,x_4),\mi(x_5,x_6)\bigr).
\]
If \(a,b,c\) have a unique minimum, its value and position determine
\(t(a,b,c)\). At each comparison with a larger input, \(\mi\) depends
only on the smaller input and its position. For \(x\ne y\),
put the pairs \((x,y),(x,x),(y,y)\), in any order, into \(s\). The
constant pair at \(\min(x,y)\) gives the unique least argument of \(t\).
Swapping the mixed pair therefore preserves the output. For example,
\(s(x,y,x,x,y,y)=s(y,x,x,x,y,y)\). The analogous identity holds with
the mixed pair in either other position, and all hold trivially for
\(x=y\).

A pp-construction of \(\Dll\) from \(\Dmi\) would transfer these
identities to a polymorphism \(g\) of \(\Dll\). Swapping the mixed
pair changes both coordinates without changing the output, so neither
is essential. Placing the pair in each of the three positions makes
\(g\) constant, contradicting preservation of disequality.
\end{proof}

\emph{Why minion homomorphisms do not suffice.}
All three pairs marked \emph{Ramsey} admit uniformly continuous
minion homomorphisms from row to column. Indeed, \(\Dmi\) and
\(\Dll\) both pp-construct \(\Hs\). Composing the induced maps into
\(\Pol(\Hs)\) with the map sending conjunction on \(S\) to minimum
on \(S\) gives the two maps into \(\Pol(\Dmin)\) from the proof
sketch of Theorem~\ref{thm:temporal-cover}.

For the map \(\Pol(\Dll)\to\Pol(\Dmi)\), put \(W\coloneqq\{0,1\}\) and
\(\mathcal M\coloneqq\Pol(\Dll|_W,\Dll)\). At every order the encoder
of Proposition~\ref{prop:temp-mi} uses only \(W\), and its witnesses can
also be chosen in \(W\). For each finite nonempty \(F\subseteq\Q\),
applying operations of \(\mathcal M\) coordinatewise to the encoded tuples and
decoding thus gives a minion homomorphism
\(\mathcal M\to\Pol(\Dmi|_F,\Dmi)\).
These maps for different \(F\) need not agree. To obtain a single
map, introduce one variable for each value of each image operation
on rational arguments. Impose relation preservation and the minor
identities of \(\mathcal M\). There are countably many variables,
since \(W\) is finite and \(\Q\) is countable. Each finite subsystem
uses arguments from a single finite \(F\), so the corresponding local
map solves it. By compactness, the full system has a solution in a
model of the first-order theory of \(\Dmi\). We may take this model
to be countable, hence isomorphic to \(\Dmi\) by
\(\omega\)-categoricity. Precomposing with restriction to \(W\)
gives the desired map. Its value on any \(r\)-ary operation
depends only on the restriction to \(W^r\), proving uniform continuity.

\subsection{Temporal degrees under Datalog pp-sampling}\label{app:temporal-degrees}
Write \(\struct B\le_{\mathrm D}\struct A\) if \(\CSP(\struct B)\)
reduces to \(\CSP(\struct A)\) by Datalog pp-sampling. Two templates
have the same degree if each reduces to the other in this sense.
For a temporal \(\struct B\), Lemma~\ref{lem:uniform-family} shows
that in Theorem~\ref{main:horn} we may drop the efficiency requirement
on the Datalog family while keeping the common width bound.

\begin{corollary}\label{cor:temporal-consistency-degrees}
Finite-signature temporal structures represent exactly three degrees
under Datalog pp-sampling, listed below in increasing order. The
classification holds with and without the efficiency requirement.
\begin{resultitems}
\item\label{item:degrees:fp}
The structures whose CSP is in FP form the degree of \(\Dmin\).
\item\label{item:degrees:mx}
The tractable temporal templates whose CSPs are outside FP form the
degree of \(\Dmx\). A tractable temporal template Datalog pp-samples
all tractable temporal templates exactly when it belongs to this
degree. In that case it does so efficiently.
\item\label{item:degrees:hard}
A temporal structure lies in the degree of \(\struct K_3\) exactly when
it pp-constructs \(\struct K_3\).
\end{resultitems}
\end{corollary}
\begin{proof}
\emph{\ref{item:degrees:fp} The degree of \(\Dmin\).}
Every temporal CSP in FP reduces efficiently to the CSP of any
nonempty template. Run the polynomial Datalog family from
Theorem~\ref{main:horn} and impose \(\bot\) on rejection, with no
constraints otherwise. This applies in particular to \(\CSP(\Dmin)\).

\emph{\ref{item:degrees:mx} The degree of \(\Dmx\).}
Let \(\struct B\) be a tractable temporal template with
\(\CSP(\struct B)\) outside FP. Then \(\Dmx\)
pp-constructs \(\struct B\). Conversely, since \(\struct B\) does not
pp-construct \(\struct K_3\), it must pp-construct \(\Dmx\)
by~\cite[Thm.~1.3]{BR}. Thus \(\struct B\) and \(\Dmx\) have the
same degree. Together with part~\ref{item:degrees:fp}, this shows that
both efficiently Datalog pp-sample all tractable temporal templates.
A reduction from \(\CSP(\Dmx)\) to a temporal CSP in FP would give
\(\Dmx\le_{\mathrm D}\struct Z_2\) by part~\ref{item:degrees:fp},
contrary to Theorem~\ref{thm:boolean-consistency}.

\emph{\ref{item:degrees:hard} The degree of \(\struct K_3\).}
Every remaining temporal structure pp-constructs
\(\struct K_3\)~\cite{BK10,BR}. Conversely, every temporal CSP is in
\(\mathrm{NP}\). Guess values in \([n]\) for the \(n\) variables and
check the order type of each constraint tuple~\cite{BK10}.
Theorem~\ref{thm:triangle-np} gives the reverse reduction.
For a temporal representative, take \((\mathbb Q;R)\), where \(R(x,y,u,v)\)
holds when \((x,y)\) and \((u,v)\) have different order types. The
two-dimensional pp-power with edge relation \(R\) is a complete tripartite
graph, with parts given by \(<\), \(=\), and \(>\). Its core is \(\struct K_3\).
If \(\struct K_3\le_{\mathrm D}\Dmx\), then also
\(\struct Z_2\le_{\mathrm D}\Dmx\) since \(\struct K_3\) pp-constructs
\(\struct Z_2\). The commutative polymorphism \(\mx\) rules this out by
Theorem~\ref{thm:cyclic-affine-obstruction}\ref{item:cyclic:sampling}
with \(p=2\).
\end{proof}

\emph{Reading Figure~\ref{fig:degrees}.}
Horn-SAT represents the bottom degree. Indeed, \(\Dmin\) pp-constructs
\(\Hs\) (Appendix~\ref{app:four-bases}) and \(\Hs\) efficiently
pp-samples \(\Dmin\) in the basic sense (Example~\ref{ex:horn-min-sampling}).
Both \(\Dmx\) and \(\struct Z_2\) lie above this degree and reduce
efficiently to \(\Ztemplate\), by
Theorem~\ref{main:temporal}\ref{item:main:temporal:finite} and by
restricting Zhuk's ternary parity relations to \(\{0,1\}\), respectively.

Why are all four arrows strict? Theorem~\ref{thm:boolean-consistency}
excludes \(\Dmx\le_{\mathrm D}\struct Z_2\), and
Theorem~\ref{thm:cyclic-affine-obstruction} at \(p=2\) excludes
\(\struct Z_2\le_{\mathrm D}\Dmx\). Reversing any one of the four
arrows would make the two degrees comparable. Finally,
\(\struct K_3\) pp-constructs \(\Ztemplate\), and the WNU polymorphism of
\(\Ztemplate\) excludes the reverse reduction by
Proposition~\ref{prop:finite-consistency-fixed}\ref{item:fixed:finite}
and Theorem~\ref{main:three-colouring}.
Thus neither \(\struct Z_2\) nor \(\Ztemplate\) has a temporal
representative.

\subsection{Optimal covers for tractable temporal CSPs}\label{app:temporal-covers}
\begin{proof}[Proof of Theorem~\ref{thm:temporal-cover}]
\emph{\ref{item:cover:four} Four bases for pp-constructions.}
By Section~\ref{sec:target}, each tractable temporal template \(\struct B\)
is pp-constructed by one of the four bases. Use \(x\mapsto -x\)
for order reversal. In the case of a constant polymorphism, define
each \(R\ne\mathrm{Eq}\) by \(\top\) if \(R^{\struct B}\ne\varnothing\)
and by \(\bot\) otherwise, and decode to the constant value.

In a smaller cover some \(\struct A\) would pp-construct two distinct
bases. The basis that pp-constructs \(\struct A\) would then pp-construct
both, contrary to Lemma~\ref{lem:four-bases}\ref{item:bases:antichain}.

\emph{\ref{item:cover:two} Two bases for basic and level pp-sampling.}
The basic pp-samplings over \(\Doh\) in Appendix~\ref{app:temporal}
also work over \(\Dll\), which contains both relations of \(\Doh\).
Thus \(\Dll\) covers the FP cases, and \(\Dmx\) pp-constructs all
other tractable temporal templates.

Suppose a single tractable temporal template \(\struct A\) suffices
for level pp-sampling. Since it must sample \(\Dmx\),
Corollary~\ref{cor:temporal-consistency-degrees} puts \(\CSP(\struct A)\)
outside FP. Hence \(\Dmx\) pp-constructs \(\struct A\). Since
\(\struct A\) must also sample \(\Dll\), the reductions would compose as
\[
  \text{Horn-SAT}\longrightarrow\CSP(\Dll)
   \longrightarrow\CSP(\struct A)\longrightarrow\CSP(\Dmx).
\]
The outer steps are pp-constructions. Proposition~\ref{prop:sampling-transitivity}
would give a level pp-sampling of \(\Hs\) by \(\Dmx\), contradicting
Theorem~\ref{thm:mx-horn-separation}.

\emph{\ref{item:cover:one} One basis for Datalog pp-sampling.}
Corollary~\ref{cor:temporal-consistency-degrees}\ref{item:degrees:mx}
shows that \(\Dmx\) efficiently Datalog pp-samples every tractable
temporal template.
\end{proof}

\section{Monotone span programs for level pp-sampling}
\label{app:span-programs}
For an affine template, the rows encode the gadget equations.
For \(\Dmx\), they implement one round of the algorithm for finding
free sets. We show why a constant number of rounds suffices.

\subsection{Affine structures}\label{app:affine-span}

\begin{lemma}\label{lem:affine-span}
If an affine structure over a finite field \(K\) pp-samples
\(\struct B\) at level \(w\) with polynomially bounded dimensions
and formula lengths, then unsatisfiability of \(\CSP(\struct B)\)-instances
on \([n]\) has polynomial-size monotone span programs over \(K\).
\end{lemma}
\begin{proof}
The span program must work for every instance on \([n]\), so we
allocate rows for all possible constraints before reading the input bits.

\emph{Which rows are available?}
In the gadget of order \(n\), reserve coordinates for each tuple
in \([n]^w\) and fresh witnesses for each possible formula occurrence.
Keep equalities as equations so the list of unknowns is fixed.

Overlaps depend only on the tuple indices, so the rows for every
prescribed overlap are unconditional. For a unary constraint \(R_i(\bar u)\),
label each row of its formula by the bit for
\(R(u_{i(1)},\ldots,u_{i(r)})\). This includes equalities.
A zero bit disables the formula and leaves its witnesses free.

There are \(n^w\) tuples and \(O(n^{2w})\) formula occurrences of
polynomial size. Each variable over \(K^d\) contributes \(d\) scalar
unknowns and each atom a bounded number of equations.

\emph{How do we detect inconsistency?}
Represent \(a\cdot x=b\) by the row \((a,b)\). We test for the row
\(t\coloneqq(0,\ldots,0,1)\) encoding \(0=1\). Use this row also for
each occurrence of \(\bot\), including the explicit input bit.
For the available equations \(Ax=b\),
\[
 Ax=b\ \text{is inconsistent}
 \quad\Longleftrightarrow\quad
 \exists y\ (y^{\mathsf T}A=0,\ y^{\mathsf T}b=1)
 \quad\Longleftrightarrow\quad t\in\operatorname{rowspan}(A\mid b).
\]
Indeed, a linear functional vanishing on the column space of \(A\)
can take value \(1\) on \(b\) exactly when \(b\) lies outside that space.
Quotient by the span of the unconditional rows. The remaining available
rows span the image of \(t\) exactly when the gadget is unsatisfiable,
which by the sampling property is equivalent to unsatisfiability of the original instance.
\end{proof}

\subsection{The temporal parity structure}\label{app:mx-span}
In Proposition~\ref{prop:mx-finite-span} every satisfiable gadget has
a solution using at most \(q\) values for a fixed \(q\). To simulate
\(q\) rounds, we let one span program use the answers of others.

\begin{lemma}\label{lem:span-row-substitution}
If the label of each row \(i\) of an \(r\)-row monotone span program is
computed by a monotone span program of \(s_i\) rows over the same
field, the resulting function has a monotone span program of at most
\(r+\sum_{i=1}^r s_i\) rows.
\end{lemma}
\begin{proof}
Let the outer program test for \(t\) and inner program \(i\) for \(t_i\).
Give each inner program a private coordinate block and test for
\((t,0,\ldots,0)\).

For each outer row \(a_i\), add an unconditional row with \(a_i\)
in the outer coordinates, \(-t_i\) in block \(i\), and zeros elsewhere.
Place the inner rows entirely in block \(i\). Using the unconditional
row with coefficient \(\lambda\ne0\) leaves \(-\lambda t_i\) in that
block. The available inner rows can cancel it exactly when they span
\(t_i\). Disjoint blocks make these choices independent. This uses
\(1+s_i\) rows per \(i\) before quotienting by the unconditional rows
as in Lemma~\ref{lem:affine-span}.
\end{proof}

\begin{lemma}\label{lem:mx-bounded-values-span}
Fix \(q\ge1\). There is a monotone span program over \(\mathbb Z_2\)
of size \(N^{O_q(1)}\) on the bits encoding the constraints of an
\(N\)-variable \(\Dmx\)-instance, including equalities.
It accepts every unsatisfiable instance and rejects every instance
with a solution using at most \(q\) distinct values.
\end{lemma}
\begin{proof}
\emph{One round.}
Set aside the bit for \(\bot\). Start with all \(N\) variables in
\(V_0\). At round \(i\) keep only constraints on \(V_i\). Over \(\mathbb Z_2\),
form \(M_i\) with row \(e_x+e_y+e_z\) for each remaining triple
and \(e_x+e_y\) for each remaining equality. Retain the variables in
\[
 V_{i+1}\coloneqq\{v\in V_i:e_v\in\operatorname{rowspan}M_i\}.
\]
Since the row space equals \((\ker M_i)^\perp\), \(v\) disappears exactly when some kernel vector has a
\(1\) at \(v\). We remove the union of the free sets.

\emph{Why \(q\) rounds suffice.}
In any solution on nonempty \(V_i\), the indicator of the minimum
class lies in \(\ker M_i\). Removing at least this class leaves a
solution with fewer values. Thus \(q\) values imply \(V_q=\varnothing\).

The union of free sets need not be free. On a triple of distinct variables,
\(110\) and \(101\) cover all positions, yet a constant assignment fails.

To extend a solution from \(V_{i+1}\) to \(V_i\), order a basis of
\(\ker M_i\). Give each removed variable the index of the first basis
vector nonzero there, interpreting the indices as increasing rationals
below all values already assigned. The first basis vector meeting a
triple hits exactly two positions, giving its repeated minimum.
Equated variables agree in every basis vector. Working backwards,
\(V_q=\varnothing\) thus implies satisfiability, possibly with more
than \(q\) values.

\emph{Implementing the rounds.}
Keep all \(N\) columns. A row is available if its constraint is present
and all its arguments survive. Even for \(\Rmx(x,x,y)\), whose row is
\(e_y\), we must check that \(x\) survives. The rows span \(e_v\) exactly for
\(v\in V_{i+1}\) since columns outside \(V_i\) are zero.

For conjunction, give bit \(j\) row \(e_j\) and test for \(\sum_j e_j\).
For disjunction, give all bits the same nonzero row and test for it.
Combine these tests with the survival tests by
Lemma~\ref{lem:span-row-substitution}. Accept if \(\bot\) is present or \(V_q\ne\varnothing\).
Each of the \(q\) rounds costs a polynomial factor in \(N\).
\end{proof}

\begin{proof}[Proof of Proposition~\ref{prop:mx-finite-span}]
\emph{Bounding the number of values.}
Fix the pp-power of order \(|B|\)
(Proposition~\ref{prop:finite-consistency-fixed}\ref{item:fixed:description}).
As in the proof sketch, write \(G(\struct X)\) for the gadget,
retaining equalities as constraints. Equip \(\struct B\) with the
constraints \(b=b\) for all \(b\in B\). By completeness, fix a solution
of \(G(\struct B)\) and let \(q\) count its distinct values, including
those of witnesses.

Each \(h\colon\struct X\to\struct B\) induces
\(G(\struct X)\to G(\struct B)\) by sending coordinates and witnesses
to their counterparts over the image tuples and constraints.
Composition gives a solution with at most \(q\) values. If \(\struct X\not\to\struct B\),
soundness excludes any solution. Lemma~\ref{lem:mx-bounded-values-span}
distinguishes the cases.

\emph{Returning to the input bits.}
Reserve witnesses as in Lemma~\ref{lem:affine-span}. Isolated ones
can take any of the \(q\) values. Each gadget constraint is unconditional
or activated by the disjunction of its triggering input bits. Express
\(\bot\) by \(\Rmx(w,w,w)\). Lemma~\ref{lem:span-row-substitution}
now yields a polynomial-size span program on the input bits.
\end{proof}

\subsection{Minion homomorphisms from temporal parity}\label{app:mx-minion}
\begin{proof}[Proof of Proposition~\ref{prop:mx-minion}]
Since \(\Pol(\Hs)\) consists of nonempty conjunctions, we must choose
a nonempty \(S_f\subseteq[m]\) for each \(m\)-ary \(f\in\Pol(\Dmx)\)
compatibly with minors.

Put \(c\coloneqq f(0,\ldots,0)\) and let \(\bar u_I(a,b)\) have value \(a\)
on \(I\subseteq[m]\) and \(b\) elsewhere. Which coordinates can be
negative together while the output exceeds \(c\)? Consider
\[
 \mathcal I_f \coloneqq \{I\subseteq[m]\mid f(\bar u_I(a,b))>c
                             \text{ for some }a<0<b\}.
\]
We use two pp-definitions over \(\Dmx\)~\cite[Lem.~4.2]{BR}.
We have \(x>y\) iff \(\Rmx(y,y,x)\), and
\[
 x>\min(y,z)\quad\Longleftrightarrow\quad
 \exists w\,\bigl(\Rmx(y,z,w)\land\Rmx(w,w,x)\bigr).
\]
If \(y\ne z\), the first atom forces \(w=\min(y,z)\). If \(y=z\), the
two atoms require \(y<w<x\), which is possible exactly when \(y<x\).

Preservation of \(>\) gives \(\varnothing\in\mathcal I_f\) and
\([m]\notin\mathcal I_f\). It also gives downward closure. When
shrinking \(I\), increase \(a,b\) with \(a<0<b\) so every coordinate
strictly increases.

For \(I,J\in\mathcal I_f\), choose \(a<0\) and \(b>0\) strictly above
the respective witnesses for both sets. The tuple \(\bar u_{I\cup J}(a,b)\)
is strictly above the coordinatewise minimum of the two witness tuples.
Preservation of \(x>\min(y,z)\) now gives \(I\cup J\in\mathcal I_f\).
Let \(S_f\) be the complement of \(\bigcup\mathcal I_f\) in \([m]\).
The union belongs to \(\mathcal I_f\), so \(S_f\) is nonempty.
Downward closure gives
\[
 I\in\mathcal I_f\quad\Longleftrightarrow\quad I\cap S_f=\varnothing .
\]

For \(\sigma\colon[m]\to[\ell]\), substituting the arguments of
\(\bar u_J(a,b)\) according to \(\sigma\) gives \(\bar u_{\sigma^{-1}(J)}(a,b)\).
Hence \(J\in\mathcal I_{f^\sigma}\) exactly when
\(\sigma^{-1}(J)\cap S_f=\varnothing\), or equivalently when
\(J\cap\sigma(S_f)=\varnothing\). This proves \(S_{f^\sigma}=\sigma(S_f)\).
Sending \(f\) to conjunction on \(S_f\) therefore commutes with minors.

By \(\omega\)-categoricity of \(\Dmx\) and finiteness of \(\Hs\),
a uniformly continuous minion homomorphism would give a pp-construction of
\(\Hs\) over \(\Dmx\)~\cite[Thm.~1.8]{BOP}, contrary to
Theorem~\ref{thm:mx-horn-separation}.
\end{proof}

Taking minima on \(S_f\) gives a minion homomorphism into \(\Pol(\Dmin)\)
since minimum preserves \(<\) and \(\Rmin\). A uniformly continuous
one would compose with the uniformly continuous map
\(\Pol(\Dmin)\to\Pol(\Hs)\) from Appendix~\ref{app:four-bases}
and~\cite[Thm.~1.8]{BOP}, contradicting Proposition~\ref{prop:mx-minion}.

\section{Boolean affine consistency on finite chains}\label{app:affine-width}

The proof of Theorem~\ref{thm:mx-affine-width} uses restriction twice.
At width \(m+1\) we construct assignments whose multiplicities agree
under restriction. At width \(m+2\) the restriction equations rule out
every label in turn. All sums are over \(\mathbb Z_2\).

\subsection{Why edges leaving a set matter inside it}\label{app:affine-edges}
Put \(k\coloneqq m+1\). For \(T\subseteq U\) with \(|U|\le k\),
the vertices of \(T\) must satisfy the same linear relations in
\(L_T\) as in \(L_U\). Otherwise labelling \(T\) directly and
restricting from \(U\) could give different multiplicities.
Write \(r_e\coloneqq\sum_{v\in e}e_v\) for the incidence vector of \(e\).

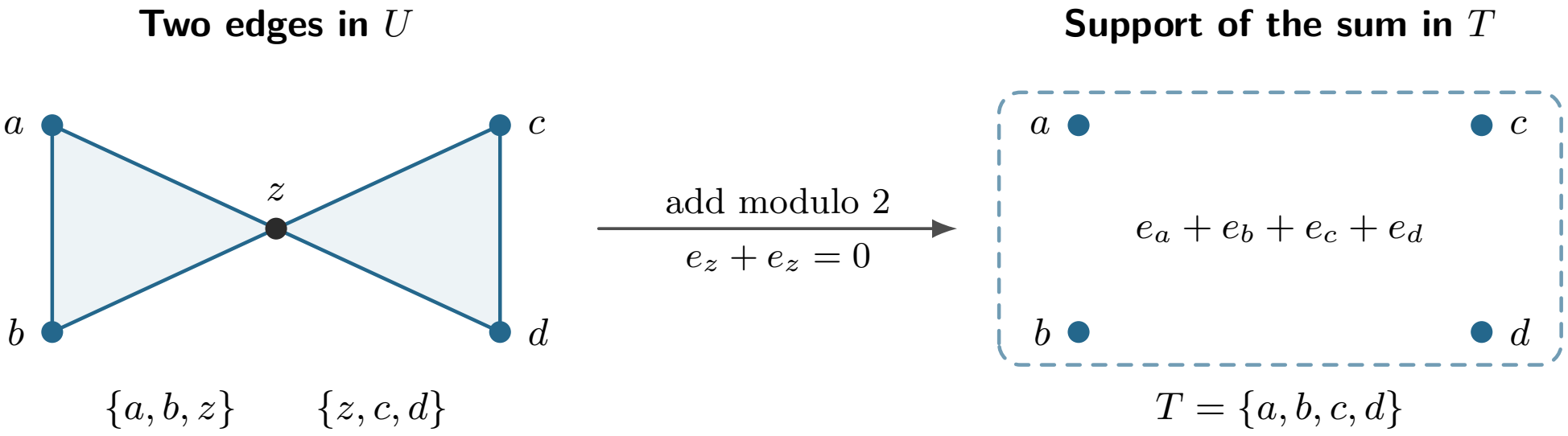
\begin{figure}[htbp]
\centering
\begin{tikzpicture}[sampling figure,x=1cm,y=1cm,line cap=round,
 thickline/.style={line width=.85pt},
 pt/.style={circle,fill=sampleBlue,inner sep=0pt,minimum size=5.1pt},
 subheading/.style={font=\small\sffamily\bfseries},
 arr/.style={-{Latex[length=2.1mm]},draw=black!70,line width=.7pt}]
\node[subheading] at (0,1.66) {Two edges in \(U\)};
\node[subheading] at (8.25,1.66) {Support of the sum in \(T\)};
\draw[thickline,draw=sampleBlue,fill=sampleBlue!8,rounded corners=1pt]
 (-1.84,.85)--(-1.84,-.85)--(0,0)--cycle;
\draw[thickline,draw=sampleBlue,fill=sampleBlue!8,rounded corners=1pt]
 (1.84,.85)--(1.84,-.85)--(0,0)--cycle;
\foreach \x/\y/\n/\pos in {-1.84/.85/a/left,-1.84/-.85/b/left,1.84/.85/c/right,1.84/-.85/d/right}{
 \node[pt,label=\pos:{$\n$}] at (\x,\y){};
 \node[pt,label=\pos:{$\n$}] at ({8.25+.90*\x},\y){};
}
\node[pt,fill=black!83,label=above:{$z$}] at (0,0){};
\draw[arr] (2.65,0)--node[above,font=\footnotesize]{add modulo \(2\)} node[below,font=\footnotesize]{\(e_z+e_z=0\)} (5.6,0);
\draw[thickline,draw=sampleBlue!65,dashed,rounded corners=5pt]
 (5.94,-1.12) rectangle (10.56,1.12);
\node[align=center] at (8.25,0) {\(e_a+e_b+e_c+e_d\)};
\node at (0,-1.49) {\(\{a,b,z\}\qquad \{z,c,d\}\)};
\node at (8.25,-1.49) {\(T=\{a,b,c,d\}\)};
\end{tikzpicture}
\caption{Two edge rows can sum to a vector supported on a set containing
neither edge. The dashed outline marks the support of the sum.}
\label{fig:mx-edge-sum}
\end{figure}

For \(k\ge5\), take the two edges in Figure~\ref{fig:mx-edge-sum}.
Put \(U\coloneqq\{a,b,c,d,z\}\) and \(T\coloneqq U\setminus\{z\}\).
By property~\ref{item:hypergraph:edge-bound}, \(U\) spans only these
edges and \(T\) spans none. Yet
\[
  r_{\{a,b,z\}}+r_{\{z,c,d\}}=e_a+e_b+e_c+e_d .
\]
Both edge vectors vanish in \(L_U\), so the four vectors for
\(a,b,c,d\) sum to zero. Using only edges inside \(T\) would make
their sum nonzero in \(L_T\), destroying injectivity of \(L_T\to L_U\).

Hence \(N_T\) allows sums of at most \(k\) edge vectors from the
whole hypergraph. Only the \emph{sum} must be supported on \(T\).
The same bound for \(U\) gives \(N_T=N_U\cap(\mathbb Z_2)^T\).
If \(|U|=k\) and \(N_U=\{0\}\), the extra all-ones vector has full
support and creates no relation on a proper subset.

Identify \(L_T\) with its image in \(L_U\). The embeddings \(j_T\)
and \(j_U|_{L_T}\) send a basis of \(L_T\) to independent lists in
\(W\coloneqq(\mathbb Z_2)^m\). Extend both to bases of \(W\). The
automorphism \(g\) matching them satisfies \(gj_T=j_U|_{L_T}\).
Since vectors enter \(\Phi\) at the same step as their images enter
\(g\Phi\), the bijection \(\Phi\mapsto g\Phi\) matches the direct and
restricted labellings even before reduction modulo two.

\subsection{Eliminating a label by taking marginals}\label{app:affine-marginals}
Put \(k\coloneqq m+2\). By~\eqref{eq:mx-affine-weights} the weight
\(\lambda[P]\) of assignments satisfying \(P\) can be computed on
any set of at most \(k\) variables containing those in \(P\).
We use this to pass from triples to pairs. For a legal triple
\((a_1,a_2,a_3)\), put \(a_4\coloneqq a_1\). Then
\[
  \sum\nolimits_{j=1}^3 [a_j=i]
    = \sum\nolimits_{j=1}^3 [a_j=i,\ a_{j+1}<i] \quad\text{in }\mathbb Z_2 .
\]
The unique maximum occurs once and is followed cyclically by a
smaller label. The minimum occurs twice and is never followed by a
smaller label. For an absent label both sides vanish. Each term on
the right involves just two positions and one label below \(i\).

Fix labels \(\alpha\) on \(T\), where \(|T|\le m-i\), and set
\(q_v\coloneqq\lambda[h|_T=\alpha,\ h(v)=i]\).
Apply the identity to each \(\Rmx(v_1,v_2,v_3)\) of the minimal
unsatisfiable subinstance, writing \(v_4\coloneqq v_1\). Summing on
\(T\cup\{v_1,v_2,v_3\}\) gives
\[
 q_{v_1}+q_{v_2}+q_{v_3}
 =\sum\nolimits_{j=1}^3\sum\nolimits_{r<i}
 \lambda[h|_T=\alpha,\ h(v_j)=i,\ h(v_{j+1})=r].
\]
For \(i=1\) the sum is empty. For \(r<i\), add \(h(v_j)=i\) to
the prescriptions on \(T\). This fixes at most \(m-i+1\le m-r\)
variables, so induction at \(r\) gives weight zero. Conflicting
prescriptions also have weight zero. Counting positions handles
repeated variables.

Thus \(q\) satisfies every homogeneous triple equation. An equality
\(x=y\) also gives \(q_x=q_y\). By minimality the homogeneous system
has only the zero solution, so each \(q_v\) vanishes. At \(T=\varnothing\)
this contradicts total weight \(1\) once all labels have been eliminated.

For \(m=3\), the number of variables needed drops at each step.
\begin{center}
\small
\begin{tabular}{@{}cccc@{}}
\hline
Label \(i\) & Maximum \(|T|\) & With the triple & With a pair\\ \hline
1 & 2 & 5 & no pair needed\\
2 & 1 & 4 & at most 3\\
3 & 0 & 3 & at most 2\\ \hline
\end{tabular}
\end{center}
At label \(2\), for example, the only smaller label is \(1\).
Each pair term fixes the variable labelled \(2\) and at most one
other variable, exactly what the first step allows.

\subsection{Why surviving assignments preserve Datalog derivations}\label{app:affine-transfer}
In Theorem~\ref{thm:boolean-consistency}, put
\(\struct T_m\coloneqq\Dmx|_{[m]}\) with equality interpreted by the
diagonal. Suppose \(\mathcal I_m\) derives \(P(\bar x)\) on \(\struct X\).
Let \(U\) consist of all entries of \(\bar x\) after expanding tuples.
We claim that \(\mathcal I_m\) derives \(P(f(\bar x))\) on \(\struct T_m\)
for each \(f\in S_U\).

Partial homomorphisms preserve all constraints on their domains. For a rule
application, let \(V\) contain all elements used, including those
occurring only in premises. Since \(|V|\le k\), extend \(f\) to
\(f'\in S_V\). Its restriction to the arguments of each premise
survives. By induction on derivation height, all premises therefore
hold on \(\struct T_m\) under this \emph{same} \(f'\). The rule gives
\(P(f(\bar x))\), even for a nullary head (\(U=\varnothing\)).

For an output constraint, applying \(h\) gives a tuple in the corresponding
relation of \(\struct C_m\) for each \(f\in S_U\). The restriction
equations let us use the same weights \(\lambda_U\) for all arguments.
Thus \(k\) bounds the number of variables of \(\struct X\) used
together, regardless of the dimension of \(\struct C_m\).